\documentclass{article}
\usepackage{PRIMEarxiv}
\usepackage[T1]{fontenc}
\usepackage{microtype}
\usepackage{graphicx}
\graphicspath{{ArXiv/}} 

\usepackage[table]{xcolor}
\usepackage{soul}
\soulregister\cite7
\soulregister\ref7
\soulregister\pageref7

\usepackage{amsmath}
\usepackage{amssymb}
\usepackage{dsfont}
\usepackage{pifont}
\usepackage{wasysym}

\usepackage{multirow}
\usepackage{booktabs}
\usepackage{tabularx}
\usepackage{array}
\usepackage{ragged2e}
\usepackage{comment}

\usepackage{algorithm}
\usepackage{algorithmic}

\newcolumntype{C}{>{\centering\arraybackslash}X}
\newcommand{\cmark}{\ding{51}}
\newcommand{\xmark}{\ding{55}}

\usepackage{tikz}
\usetikzlibrary{shapes.geometric, arrows, patterns}
\tikzstyle{box} = [rectangle, rounded corners, minimum width=0.2\linewidth, minimum height=1cm, text centered, text width=0.2\linewidth, draw=black, fill=white!30]
\tikzstyle{arrow} = [thick,->,>=stealth]

\title{An Empirical Study of Machine Unlearning in Visual Malware Family Classification}

\author{
Muhammed Shafi K. P. \\
Department of Computer Applications, \\
Cochin University of Science \\
and Technology, India \\
\texttt{shafikp@cusat.ac.in} \\
\And
Hadeel Ismail \\
Department of Computer Applications, \\
Cochin University of Science \\
and Technology, India \\
\texttt{hadeelismail@cusat.ac.in} \\
\And
Rasha Ubaid \\
Department of Computer Applications, \\
Cochin University of Science \\
and Technology, India \\
\texttt{rashaubaid@pg.cusat.ac.in} \\
\And
Vinod P. \\
Department of Computer Applications, \\
Cochin University of Science \\
and Technology, India \\
\texttt{vinod.p@cusat.ac.in} \\
\And
Serena Nicolazzo \\
Department of Electrical, Computer \\
and Biomedical Engineering, \\
University of Pavia, \\
A. Ferrata, 5, Pavia, Italy \\
\texttt{serena.nicolazzo@unipv.it} \\
\And
Antonino Nocera \\
Department of Electrical, Computer \\
and Biomedical Engineering, \\
University of Pavia, \\
A. Ferrata, 5, Pavia, Italy \\
\texttt{antonino.nocera@unipv.it} \\
}

\begin{document}

\maketitle

\date{March 2025}

\begin{abstract}
Deep learning-based visual malware analysis has improved significantly by leveraging image representations of executable binaries. However, the growing demand for privacy-preserving and trustworthy Machine Learning (ML) has necessitated the requirement for models that can selectively forget previously learned information without needing complete retraining. Although Machine Unlearning (MU) has achieved considerable attention in recent years, its application to the visual malware analysis domain remains mostly unexplored, specifically in adversarial settings involving poisoned training samples. This paper investigates the applicability and effectiveness of Machine Unlearning in deep learning-based visual malware classification using the NegGrad and NegGrad+ algorithms. We first evaluate class-wise unlearning to understand the ability of these methods to selectively remove knowledge associated with the targeted malware class without adversely affecting the utility of retained classes. We further extend the study to adversarial environments by injecting noise into high-confidence training samples from each malware family to assess whether the influence of poisoned data can be eliminated via machine unlearning. We analyze classification performance, confusion matrices, prediction confidence distributions, and layer-wise weight variations to evaluate the effectiveness of the approach. Experimental results reveal that both NegGrad and NegGrad+ substantially suppress the model's predictive performance on the targeted poisoned forget set by reducing forget accuracy. However, NegGrad+  preserves higher model utility by improving test accuracy from $68.35\%$ to $87.99\%$ and retaining accuracy from $68.90\%$ to $87.65\%$ while the forgetting level is slightly better than NegGrad. Despite this improvement, model utility remains considerably lower than that of the pre-unlearning model. Furthermore, the analysis indicates that NegGrad+ achieves a better trade-off between forgetting effectiveness and knowledge retention, with less degradation in model utility. 
\end{abstract}


\section{Introduction}

The integration of Artificial Intelligence (AI) into cybersecurity has strengthened the ability of organizations to identify threats, prevent attacks, and respond to security incidents efficiently~\cite{gaber2024malware}. As cyberattacks continue to rise in frequency, scale, and sophistication, conventional security mechanisms face many challenges in identifying evolving threats. Among these mechanisms, signature-based malware detection remains a widely adopted defense strategy. By matching incoming files against a database of known malware signatures, these systems provide more accurate detection of previously identified threats with relatively low false-positive rates~\cite{brosolo2026security}. However, dependence on predefined signatures reduces the effectiveness of these systems in detecting modern malware variants that employ evasion techniques such as polymorphism, obfuscation, code mutation, and metamorphism~\cite{xuan2024bitcn}.

These limitations have motivated the applicability of Machine Learning (ML) techniques for malware detection. Rather than relying on exact matches to known signatures, these techniques identify patterns that distinguish benign programs from malicious ones based on examples observed during training. Their ability to learn from various features, including code structure, API call sequences, and program behaviour, can facilitate the identification of malware variants that differ from previously observed samples~\cite{brosolo2026security}.

ML-based malware detection methods generally fall into three categories: approaches that use manually engineered features~\cite{shabtai2009detection}, methods that analyze raw binary byte sequences directly~\cite{catanzaro2018malware}, and image-based techniques that convert executable binaries into two-dimensional images for visual analysis~\cite{sl2019windows}. Among these, image-based malware analysis has gained considerable attention due to its adaptability to computer vision and deep learning. By converting malware binaries into grayscale or color images, models can capture the spatial and structural characteristics of malware, thereby classifying samples based on distinctive visual textures and patterns. This visualization-based approach provides an effective alternative for detecting complex malware families and revealing latent similarities among variants that may not be identified using conventional analysis methods.

Although deep learning-based visual malware detection has shown promising results, its deployment in practical settings raises concerns about security, privacy, and the reliability of model predictions. These concerns include the protection of sensitive data, the trustworthiness of model decisions, and susceptibility to adversarial attacks. 

Growing concerns about data privacy and regulatory compliance have increased interest in Machine Unlearning (MU), which aims to remove the influence of selected training samples from a trained model without requiring complete retraining. This capability is particularly relevant when previously used training samples are subsequently identified as mislabeled, corrupted, or obtained from unreliable sources. For instance, if a set of training samples is found to contain deliberately manipulated or incorrectly labeled malware instances, machine unlearning could be employed to reduce their influence while preserving the knowledge acquired from the remaining training data. Such requirements are related to the broader principles underlying the Right To Be Forgotten (RTBF), associated with the General Data Protection Regulation (GDPR) in the European Union, and the deletion rights established under the California Consumer Privacy Act (CCPA), subject to applicable exceptions. However, deleting raw data from storage does not necessarily eliminate its influence on a model's learned parameters. Machine unlearning therefore offers a potential means of reducing or removing the contribution of selected training samples without retraining the model from scratch~\cite{bourtoule2021machine,rosen2011right}.

In the context of visual malware classification, selectively forgetting an entire malware family provides a controlled experimental setting for investigating the ability of unlearning algorithms to eliminate class-specific knowledge while preserving the classification performance of the remaining classes. Although deliberately disabling the recognition of an entire malware family is not a typical objective in practical malware defense, this setting serves as a controlled stress test for evaluating the forgetting effectiveness and knowledge retention capabilities of machine unlearning methods. Furthermore, the adversarial experiments in this study investigate the suppression of poisoned training samples rather than a specific personal-data deletion scenario. Therefore, the privacy legislation discussed above provides general motivation for machine unlearning, while this study focuses on its behavior in visual malware classification under class-wise and adversarial unlearning settings. 

Beyond privacy requirements, Machine Unlearning (MU) has become a critical need to maintain the integrity and trustworthiness of machine learning systems~\cite{sai2024machine}. This is particularly relevant to malware detection, where models may be exposed to adversarial training conditions. For example, data poisoning attacks, mislabeled samples, and maliciously crafted training data can compromise detection performance~\cite{wang2022threats}. Machine unlearning offers a potential means of reducing the influence of harmful or outdated training data on learned models. However, an important question remains: to what extent does unlearning remove the representations associated with the targeted data? This question is particularly relevant to visual malware detection, where residual information about poisoned samples may persist in a model after unlearning. Examining these residual effects helps assess the effectiveness of unlearning mechanisms and determine whether the resulting models maintain reliable detection performance while meeting data-removal requirements.

Motivated by these challenges, this work investigates the applicability and effectiveness of machine unlearning in deep learning-based visual malware analysis. In particular, we seek to answer the following research questions:

\begin{itemize}
\item \textbf{RQ1:} Can Machine Unlearning techniques be effectively applied to visual malware classification models to selectively remove knowledge associated with a specific malware class?
\item \textbf{RQ2:} How do NegGrad and NegGrad+ compare in terms of achieving the trade-off between forgetting effectiveness and retention of useful knowledge?
\item \textbf{RQ3:} Can Machine Unlearning successfully remove known, synthetically corrupted training samples introduced into malware image datasets?
\item \textbf{RQ4:} 
How do unlearning operations change prediction behavior, layer-wise weight magnitudes, and class activation maps?
\end{itemize}
To answer these research questions, we first investigate class-wise unlearning in malware image classification using the NegGrad and NegGrad+ algorithms~\cite{kurmanji2023towards}. We then extend our analysis to adversarial environments by introducing noisy samples into selected malware classes and evaluating the ability of the unlearning algorithms to remove their influence. Furthermore, we analyze model behavior through performance metrics, confidence distributions, confusion matrices, and layer-wise characteristics to assess the degree of knowledge eradication achieved after unlearning.

The main contributions of this work are summarized as follows:
\begin{enumerate}

\item \textbf{Investigation of Machine Unlearning in Visual Malware Analysis}:
We provide systematic investigations of machine unlearning in deep learning-based visual malware classification and analyze the feasibility of selective knowledge removal in malware image classifiers.

\item \textbf{Comparative Analysis of NegGrad and NegGrad+}:
We present an empirical comparison of existing NegGrad and NegGrad+ algorithms~\cite{kurmanji2023towards} on opcode-transition images in class-level and sample-level removal settings.

\item \textbf{Assessment of Unlearning under Adversarial Conditions}:
We introduce adversarial noise into confidential malware samples and investigate whether machine unlearning techniques can successfully eliminate the influence of poisoned data from trained models.
\item \textbf{Behavioral and Representation Analysis}:
We study the extent to which learned visual representations are removed after unlearning by comparing original, unlearned, and retrained models using performance metrics, confidence distributions, confusion matrices, and layer-wise behavioral analysis.
\end{enumerate}

\section{Related Work}

The existing literature relevant to this study is organized into three major research directions: {\em((i)} Machine Unlearning (Section~\ref{sec:mu_lr}), which focuses on effectively removing the influence of designated training samples from trained models; {\em((ii)} Visual Malware Analysis (Section~\ref{lr_vma}), which explores the representation and classification of malware through visual representations of binary executables; and {\em(iii)} Manifold Learning (Section~\ref{lr_manifold}), which investigates nonlinear representations of high-dimensional feature spaces and their applications in data analysis, anomaly identification, and model interpretability. These research directions provide the methodological foundations for the proposed framework by connecting efficient model unlearning, deep learning-based visual malware analysis, and local structural analysis of learned feature representations using manifold learning. The studies reviewed in this section are summarized in Table~\ref{tab:related_work_compact}.

\begin{table*}
\centering
\scriptsize
\caption{Comparative assessment of related studies across machine unlearning,
visual malware analysis, and manifold learning. The columns indicate the use
of visual malware analysis (VMA), deep learning (DL), machine unlearning (MU),
manifold learning (Manifold), anomaly/outlier/poisoned detection (Anomaly), and explainable artificial intelligence
(XAI); \cmark\ and \xmark\ denote the presence and absence, respectively.}
\label{tab:related_work_compact}

\renewcommand{\arraystretch}{1.25}
\setlength{\tabcolsep}{4pt}

\begin{tabularx}{\textwidth}{
    l
    l
    c c c c c c
    >{\RaggedRight\arraybackslash}X
}

\toprule

{\textbf{Ref.}} &
{\textbf{Method}} &
{\textbf{VMA}} &
{\textbf{DL}} &
{\textbf{MU}} &
{\textbf{Manifold}} &
{\textbf{Anomaly}} &
{\textbf{XAI}} &
{\textbf{Main focus / result}}
\\

\midrule


\rowcolor{gray!15}
\multicolumn{9}{l}{\textbf{Machine Unlearning}}\\
\midrule

\cite{cao2015towards}
& Exact MU
& \xmark & \xmark & \cmark
& \xmark & \xmark & \xmark
& Foundation of machine unlearning
\\

\cite{kurmanji2023towards}
& NegGrad+ / SCRUB
& \xmark & \cmark & \cmark
& \xmark & \xmark & \xmark
& Gradient-based selective forgetting
\\

\cite{zhang2022prompt}
& Certified MU
& \xmark & \xmark & \cmark
& \xmark & \xmark & \xmark
& Certified removal; 903\,s vs.\ 1591\,s retraining
\\

\cite{fan2024salun}
& SalUn
& \xmark & \cmark & \cmark
& \xmark & \xmark & \xmark
& Saliency-guided parameter updates; 99.82\%
\\

\cite{chien2024certified}
& PNSGD
& \xmark & \cmark & \cmark
& \xmark & \xmark & \xmark
& Certified MU with reduced gradient computation
\\

\cite{pan2025federated}
& Federated MU
& \xmark & \cmark & \cmark
& \xmark & \xmark & \xmark
& Client-level forgetting; 0 ASR
\\

\cite{huangmachine}
& Mini-Unlearning
& \xmark & \cmark & \cmark
& \xmark & \xmark & \xmark
& Efficient high-ratio unlearning
\\

\toprule
\rowcolor{gray!15}
\multicolumn{9}{l}{\textbf{Visual Malware Analysis}}\\
\midrule

\cite{nataraj2011malware}
& GIST + KNN
& \cmark & \xmark & \xmark
& \xmark & \xmark & \xmark
& Foundational malware-to-image representation
\\

\cite{naeem2019identification}
& LGMP + SVM/KNN
& \cmark & \xmark & \xmark
& \xmark & \xmark & \xmark
& 98.40\% accuracy on Malimg
\\

\cite{vasan2024broad}
& IMCBL
& \cmark & \xmark & \xmark
& \xmark & \xmark & \xmark
& Lightweight GPU-independent classification
\\

\cite{xuan2024bitcn}
& BiTCN--EfficientNet
& \cmark & \cmark & \xmark
& \xmark & \xmark & \xmark
& 99.461\% on Kaggle; multimodal features
\\

\cite{yu2025semantic}
& CNN--SPP--Transformer
& \cmark & \cmark & \xmark
& \xmark & \xmark & \xmark
& Semantic-preserving variable-size classification
\\

\cite{xu2026vimar}
& VIMAR
& \cmark & \cmark & \xmark
& \xmark & \xmark & \cmark
& Vision--language malware reasoning
\\

\cite{shah2026hybrid}
& CAE + LBP + XGBoost
& \cmark & \cmark & \xmark
& \xmark & \xmark & \xmark
& 99.90\%; robustness and cross-dataset analysis
\\

\toprule
\rowcolor{gray!15}
\multicolumn{9}{l}{\textbf{Manifold Learning}}\\
\midrule

\cite{lin2008riemannian}
& RML
& \xmark & \xmark & \xmark
& \cmark & \xmark & \xmark
& Geometric nonlinear representation
\\

\cite{zhang2012adaptive}
& Adaptive ML
& \xmark & \xmark & \xmark
& \cmark & \xmark & \xmark
& Adaptive local-neighborhood modelling
\\

\cite{zhang2019manifold}
& Manifold
& \xmark & \xmark & \xmark
& \cmark & \xmark & \cmark
& Model diagnosis and visual analytics
\\

\cite{yousefpour2024unsupervised}
& Nonlinear ML
& \xmark & \cmark & \xmark
& \cmark & \cmark & \xmark
& Manifold-based unsupervised anomaly detection
\\

\cite{leticio2024manifold}
& t-SNE / UMAP
& \xmark & \xmark & \xmark
& \cmark & \xmark & \xmark
& Embedding-based similarity and retrieval
\\

\cite{allaoui2025exploring}
& Modified t-SNE
& \xmark & \xmark & \xmark
& \cmark & \xmark & \cmark
& Embedding quality and interpretability
\\

\midrule


\rowcolor{blue!8}
\multicolumn{2}{l}{\textbf{Present work}}
&
\cmark & \cmark & \cmark
& \cmark & \cmark & \cmark
&
\textbf{Unlearning poisoned samples in DL based visual malware classifier through manifold analysis}
\\

\bottomrule

\end{tabularx}
\end{table*}

\subsection{Machine Unlearning}
\label{sec:mu_lr}
Cao et al. introduced the concept of machine unlearning~\cite{cao2015towards}, which aims to remove the influence of designated training data (the forget set) from a trained model, ideally producing a model that closely approximates one retrained from scratch on the remaining data, without incurring the computational cost of full retraining. Machine Unlearning techniques can broadly be categorized as Exact or Approximate. Exact Unlearning aims to produce a model that is equivalent to one obtained by training exclusively on the retained data, thereby providing a stronger guarantee of complete removal. In contrast, Approximate Unlearning modifies the existing model to induce the desired forgetting effect while preserving its performance and fidelity on the retained data~\cite{li2025machine, sai2024machine}. Approximate unlearning offers a computationally efficient alternative, particularly for complex and adaptive machine learning models, where achieving exact unlearning can be prohibitively expensive~\cite{kp2026secure}. Approximate Unlearning approaches can be broadly categorized into three main types: gradient-based approaches, influence-function-based approaches, and knowledge-distillation-based approaches~\cite{li2025machine}. Here, we focus on reviewing gradient-based machine unlearning approaches, as our study employs Negative Gradient (NegGrad) and its variant NegGrad+, which achieve unlearning by updating model parameters using gradients.

Gradient-based unlearning has evolved from simple gradient modification techniques toward more sophisticated approaches that incorporate saliency awareness, geometric considerations, certification, utility preservation, and scalability. Kurmanji et al.~\cite{kurmanji2023towards} propose NegGrad+, a gradient-based machine unlearning approach that updates the model using the retain set while reversing the gradient contribution from the forget set to reduce the influence of forgotten samples. The method provides a simple and computationally efficient alternative to retraining from scratch. The study proposes SCRUB (SCalable Remembering and Unlearning unBound), a gradient-based teacher–student unlearning approach that selectively forgets the forget set while preserving knowledge from the retain set. Experiments on CIFAR-10 and Lacuna-10 indicate that NegGrad+ achieves a notable balance between efficient forgetting and model utility across several settings. However, its forgetting performance is less consistent than that of SCRUB across different unlearning scenarios. In short, the study identifies NegGrad+ as a competitive gradient-based baseline, whereas SCRUB demonstrates better forgetting and utility preservation. Zhang et al.~\cite{zhang2022prompt} introduce a certified machine unlearning method that combines randomized gradient smoothing with gradient quantization. Their approach enables verifiable removal of training data. Randomized smoothing incorporates controlled randomness into gradient updates, while quantization facilitates formal unlearning guarantees.  In experiments involving 10\% data removal on CIFAR-10 using LeNet, the method achieves an accuracy of 64.33\%. Its total runtime is 903 seconds, compared with $1,591$ seconds for complete retraining. These results suggest that the method can reduce computational costs relative to retraining while providing certified unlearning guarantees.

The researchers of~\cite{fan2024salun} propose SalUn, a machine unlearning approach that exploits weight saliency. Their work identifies the most influential model parameters and selectively updates them to the forgetting data. This enables the unlearning process to focus on important parameters while reducing unnecessary modifications to the rest of the model. On CIFAR-10, the method achieves an average unlearning accuracy of $99.82\%$ when randomly selected data are targeted for forgetting. The reported performance gap relative to exact unlearning is only 0.2\%, suggesting that its results closely approximate those obtained through retraining from scratch. Overall, SalUn provides an effective and efficient approach for selective parameter updates during machine unlearning. Chien et al.~\cite{chien2024certified} propose a certified machine unlearning framework based on Projected Noisy Stochastic Gradient Descent (PNSGD), providing formal guarantees for approximate unlearning under convexity assumptions. The method incorporates noise into stochastic gradient updates and uses projection to control the model parameters during unlearning. It achieves utility comparable to existing methods while satisfying the same privacy constraint. Notably, PNSGD requires only 2\% of the gradient computations of existing methods in the mini-batch setting and 10\% in the full-batch setting. Overall, the approach substantially improves the computational efficiency of certified unlearning while maintaining comparable model utility.

Pan et al.~\cite{pan2025federated} propose a federated unlearning framework that introduces Unlearning Cross-Entropy (UCE) and an orthogonal steepest descent direction to address gradient conflicts between target and retained clients. The approach further employs gradient projection during post-training to preserve the unlearning effect and prevent model reversion. Experiments on FMNIST, CIFAR-10, and CIFAR-100 achieve 0 ASR during unlearning, indicating effective removal of the target clients' influence. At the same time, the method maintains Retain-Accuracy of 80.6\%, 60.2\%, and 39.9\%. Huang et al.~\cite{huangmachine}introduce Mini-Unlearning, an approach that removes data from trained models without full retraining. The technique computes unlearned weights by combining contraction mapping with a small fraction of historical gradients. This design targets higher unlearning ratios, between 5\% and 10\%, where conventional gradient-based methods become computationally heavy. By selectively reusing past gradients, the framework cuts both storage and computation overhead. Their experiments show that Mini-Unlearning preserves standard test accuracy while strengthening defenses against membership inference attacks. Consequently, it offers a practical alternative for large-scale unlearning when saving complete gradient histories or retraining from scratch is unfeasible.

\subsection{Visual Malware Analysis}
\label{lr_vma}
Nataraj et al.~\cite{nataraj2011malware} introduced a visual approach to malware classification by converting binary files into grayscale images. They characterized the resulting images using GIST-based global texture descriptors and applied the k-Nearest Neighbors (KNN) algorithm to classify malware into different families. This work demonstrated that the inherent structural patterns of binary files can be effectively captured through image representations. By transforming malware binaries into visual formats, the approach enabled conventional computer-vision techniques to be applied to malware analysis. Naeem et al.~\cite{naeem2019identification} proposed an image-based malware classification framework that combines local and global textual/visual features extracted from malware images, using SVM and KNN for classification. Their proposed Local and Global Malicious Patterns (LGMP) representation integrates edge-based local features with texture-based global features to improve discrimination among malware families. On the Malimg dataset containing $9,339$ samples from 25 families, LGMP achieved a classification accuracy of $98.40\%$, with a $97.1\%$ F-measure, $98.2\%$ TPR, and only $0.07\%$ FPR. Vasan et al.~\cite{vasan2024broad}
 introduced IMCBL, an image-based malware classification framework that leverages Broad Learning (BL) to provide a lightweight, GPU-independent alternative to deep learning approaches. The method converts raw malware binaries into images and employs truncated SVD to reduce feature dimensionality, thereby minimizing manual feature engineering, accelerating training, and reducing overfitting. IMCBL incorporates a Random Vector Functional Neural Network (RVFLNN) within the BL framework to support dynamic and incremental learning. Experiments on five benchmark datasets demonstrate its effectiveness and robustness, including resilience to obfuscation, with an accuracy of 97.64\% on the Malimg dataset.

 Recently, with the transition from traditional machine learning to deep learning, numerous studies have explored visual malware analysis. Xuan et al.~\cite{xuan2024bitcn} proposed BiTCN-TAEfficientNet, a malware classification framework that performs sequence and RGB image fusion to exploit complementary information from malware binaries. The approach combines EfficientNet to extract discriminative spatial features from RGB malware images with a bidirectional temporal convolutional network (BiTCN) to capture sequential characteristics of malware bytecode. Evaluated using five-fold cross-validation, the approach achieves $99.461\%$ accuracy on the Kaggle dataset and 97.92\% on DataCon. Yu et al.~\cite{yu2025semantic} addressed the information loss and variable-size input problems in image-based malware classification by introducing a semantic lossless encoding scheme that preserves the complete bytecode structure during image conversion. Their multi-scale feature extraction module employs convolutional operations with different receptive fields, followed by spatial pyramid pooling (SPP), to generate consistent-dimensional feature representations from malware images of varying sizes. A row-patch Transformer subsequently captures global contextual information while accommodating variable-length feature representations. The proposed CNN+SPP+Transformer framework achieved $96.7\%$ accuracy and $95.2\%$ F1-score on the Malimg dataset. Xu et al.~\cite{xu2026vimar} proposed VIMAR, a unified vision–language model for malware analysis that extends conventional image-based classification toward multi-task, interpretable malware reasoning. The framework operates on grayscale malware images and supports five tasks, including family classification, similarity classification, similarity preference, zero-shot classification, and few-shot classification. It employs explanation-augmented supervision and a two-stage SFT+GRPO training strategy to improve both task adaptability and interpretability. On the Malimg dataset, VIMAR achieves $94.2\%$ accuracy for family classification, while obtaining $85.2\%$ and $88.5\%$ for zero-shot and few-shot classification, respectively. Shah et al.~\cite{shah2026hybrid} proposed a hybrid malware visualization framework that combines Convolutional Autoencoder (CAE)-based latent representations with Local Binary Pattern (LBP) texture descriptors to capture complementary global and local characteristics of malware images. The approach is designed to improve classification of visually similar malware families and enhance robustness against noise and perturbations. The extracted hybrid features are evaluated using multiple classifiers, with XGBoost achieving 99.90\% accuracy, $99.79\%$ precision, $99.92\%$ recall, and $99.85\%$ F1-score. The evaluation additionally considers the large-scale BODMAS dataset containing $134,435$ PE malware samples across 581 families, together with cross-validation, ablation, robustness, and cross-dataset analyses.

\subsection{Manifold Learning}
\label{lr_manifold}

Manifold learning refers to a family of nonlinear dimensionality-reduction techniques that represent high-dimensional data in a lower-dimensional space while preserving relevant relationships among samples. Such representations are useful for visualizing feature distributions, examining local neighbourhood structures, and identifying samples that deviate from dominant patterns. Beyond visualization, manifold-based representations have also been explored for anomaly detection and model analysis.

Lin and Zha~\cite{lin2008riemannian} introduced Riemannian Manifold Learning (RML), which formulates nonlinear dimensionality reduction through the construction of coordinate charts on an underlying Riemannian manifold. Their approach estimates the local neighbourhood size and intrinsic dimensionality to obtain geometrically meaningful low-dimensional representations. Zhang et al.~\cite{zhang2012adaptive} subsequently proposed Adaptive Manifold Learning to address the limitations of fixed neighbourhood sizes, particularly under variations in manifold curvature and sampling density. These studies highlight the importance of accurately capturing local geometric relationships when constructing low-dimensional representations.

Manifold representations have also been applied to model analysis and anomaly identification. Zhang et al.~\cite{zhang2019manifold} introduced Manifold, a model-agnostic visual analytics framework for interpreting and diagnosing machine-learning models. By examining model inputs and prediction outputs, the framework identifies subsets of erroneous or suspicious samples and investigates their feature-level characteristics. Similarly, Yousefpour et al.~\cite{yousefpour2024unsupervised} proposed an unsupervised anomaly-detection approach based on nonlinear manifold learning, in which anomalous samples are identified through their deviations from a learned low-dimensional representation of normal data. These studies establish the relevance of manifold representations for examining anomalous samples and investigating model behaviour.

Among nonlinear embedding techniques, t-distributed Stochastic Neighbor Embedding (t-SNE) is widely used to visualize high-dimensional feature spaces while emphasizing local neighbourhood relationships. Leticio et al.~\cite{leticio2024manifold} demonstrated that the spatial relationships established by t-SNE and UMAP projections can be exploited for image retrieval, showing that neighbourhood relationships in low-dimensional embeddings can provide useful information beyond conventional visualization. Allaoui et al.~\cite{allaoui2025exploring} examined the characteristics and limitations of t-SNE, highlighting its ability to preserve local relationships and reveal cluster structures while identifying challenges associated with global structure preservation, scalability, and interpretability. These observations are important when interpreting the spatial organization of samples in a t-SNE embedding, as visual separation does not necessarily imply the preservation of all relationships in the original feature space.

Motivated by these studies, the present work employs t-SNE as an existing manifold-learning technique to visualize and investigate the organization of learned feature representations. Rather than proposing a new dimensionality-reduction method, the study uses the resulting embedding as an empirical analysis tool to examine local class structures and identify samples that deviate from their corresponding class distributions. Such deviations are subsequently investigated in relation to potential outliers and misclassified samples. This application provides a visual and interpretable means of examining feature-space behaviour in the context of the present study.

\section{Background}
This section provides the theoretical and technical foundation necessary to contextualize the present study. 

\subsection{Machine Unlearning}

Machine Unlearning is the process of enabling a trained machine learning model to forget the contribution of certain training samples that were incorporated during the original learning phase \cite{cao2015towards}. Ideally, an unlearned model should behave like a specified reference model trained without the designated training examples, under the evaluation or distributional criterion adopted. However, this does not necessarily imply that the model must misclassify previously observed samples or eliminate all semantic knowledge associated with them. A model trained without a particular example may still correctly classify it because relevant features and patterns can be shared with other retained training examples.

Formally, let $D = \{(x_1, y_1),\ldots, (x_n, y_n)\}$ denote the training dataset, where each pair comprises an input vector $x_i$ and its ground-truth label $y_i$ on which a base model $M$ is optimized. In a typical machine unlearning setup, we designate a cohort of instances $D_u \subset D$ for deletion, leaving a retained set $D' = D \setminus D_u$. The objective is to obtain an updated model $M'$ whose behaviour approximates that of a reference model trained exclusively on $D'$. The extent to which this objective is achieved depends on the unlearning guarantee and the evaluation criterion adopted. Importantly, removing designated examples from the training procedure does not necessarily eliminate all related semantic knowledge, as overlapping information may remain available through retained examples.

Depending on the strictness of the theoretical guarantees provided, existing MU frameworks fall into two distinct paradigms \cite{li2025machine}: \emph{exact unlearning}, which demands identical model distributions, and \emph{approximate unlearning}, which balances bounded divergence against computational tractability.

\textbf{Exact unlearning} requires complete erasure of target samples such that the resulting parameter distribution matches that of a counterfactual model trained purely on retained data. Retraining from scratch remains the theoretical gold standard, providing rigorous unlearning guarantees; however, its prohibitive computational cost renders it infeasible for large-scale architectures and streaming settings. To mitigate this overhead, work in this domain frequently leverages partition-based or modular designs (e.g., SISA frameworks), isolating subsets of the training corpus across independent sub-models.

\textbf{Approximate unlearning} trades strict distribution matching for computational tractability. Because tracing and subtracting individual sample trajectories through non-convex optimization paths is generally intractable, these formulations aim to reduce the residual influence of designated training examples while preserving generalization across the retained domain. Some approaches employ mechanisms such as differential privacy or gradient perturbations to control the extent of information retained by the updated model.

Complementing fidelity-based divisions, methods can also be taxonomy-stratified by data granularity~\cite{sai2024machine}: \emph{instance-level} (excising specific data points), \emph{class-level} (purging entire semantic categories), and \emph{feature-level} (scrubbing specific attributes while preserving overall instances).

\textbf{Instance-level unlearning} focuses on eliminating the effect of individual data samples from a trained model and represents the most widely studied form of unlearning~\cite{sai2024machine}. In contrast, \textbf{class-level unlearning} addresses scenarios in which all samples belonging to a particular category need to be forgotten. \textbf{Feature-level unlearning} seeks to remove the contribution of specific features while preserving the remaining learned knowledge. In this research, we focus on a class-level unlearning strategy to eliminate the influence of an entire target class from the trained malware classification model.

In particular, the NegGrad and NegGrad+ methods investigated in this work are treated as empirical approximate unlearning approaches. Their effectiveness is evaluated through experimental measurements of forgetting and retained-class performance. We do not claim a certified unlearning bound or a formal proof that the resulting models are indistinguishable from reference models retrained without the designated classes.

\section{Methodology}
\begin{figure*}
    \centering
    \includegraphics[width=0.86\linewidth]{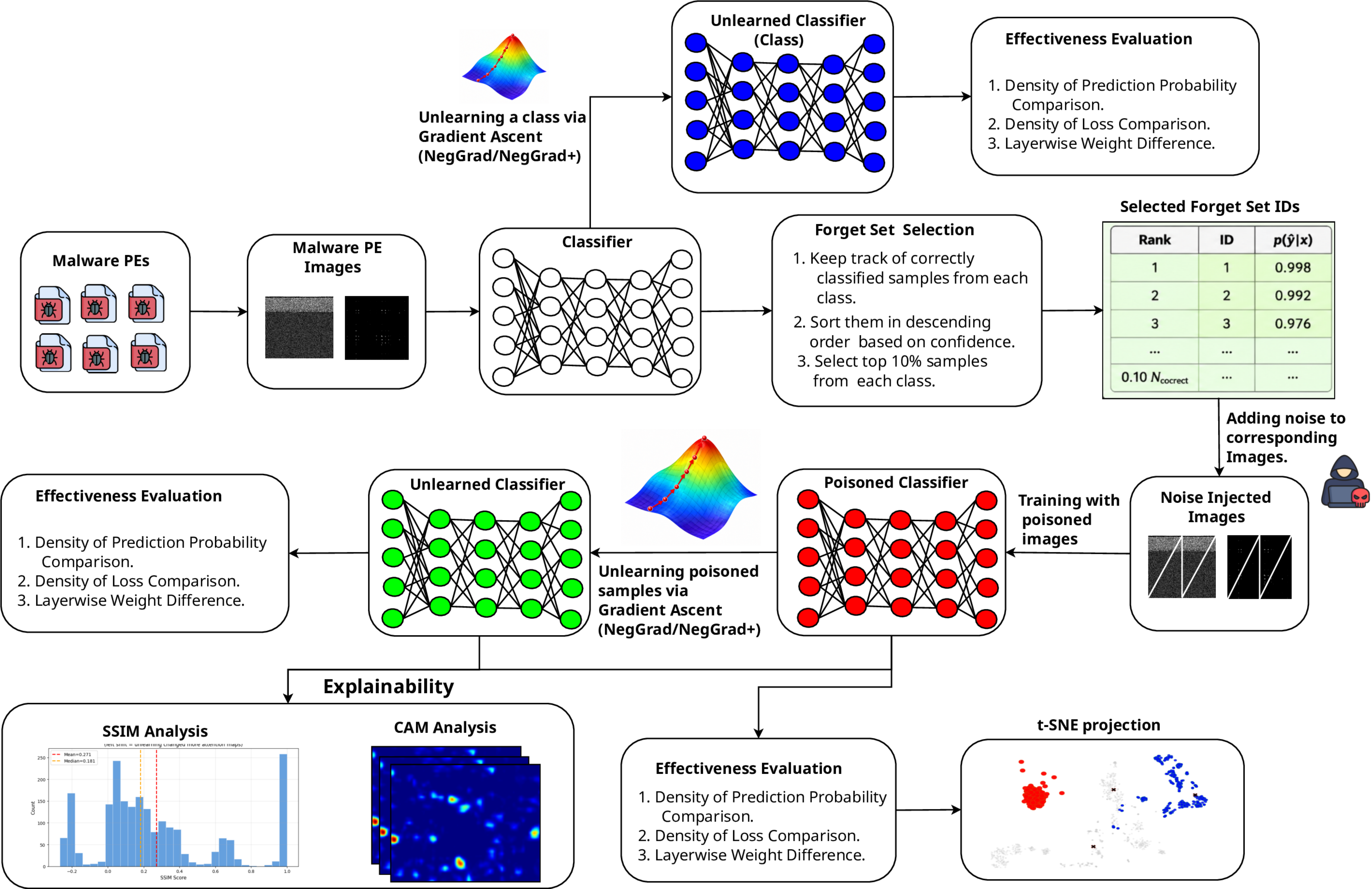}
    \caption{Overall architecture of the proposed methodology. The first three blocks illustrate the malware classification pipeline, where Windows Portable Executable (PE) files are converted into images and then classified. Subsequently, 10\% of the high-confidence samples from each class are selected for poisoning, and the resulting dataset is used to train a poisoned classifier. Gradient-ascent-based unlearning is then applied to mitigate the influence of the poisoned samples. Finally, the poisoned and unlearned classifiers are analyzed to evaluate the effectiveness of the unlearning process and examine their explainability.}
    \label{fig:architecture}
\end{figure*}

This section outlines the methodology adopted in this study. The overall architecture of the study is depicted in Figure~\ref{fig:architecture}. The proposed framework consists of two interconnected stages depicted in Table~\ref{tab:experimental_protocol}: {\em(i)} Malware classification and class-level unlearning, {\em(ii)} Adversarial unlearning and manifold learning. In the first stage, malware Portable Executable (PE) files are collected and transformed into images (Sections~\ref{sec:data_collection} and~\ref{sec:maltoimg} respectively), which are subsequently used to train a deep learning-based classifier (Section~\ref{sec:classification}). Subsequently, from the learned classifier, we perform a class-level unlearning using gradient ascent approaches (NegGrad/NegGrad+) to forget a class and observe the results (see Sections~\ref{sec:neggrad} and~\ref{sec:neggrad+}). 

In the second phase, from the correctly classified samples, the 10\% most confidently classified samples from each class are selected as target samples for the poisoning process (see Section~\ref{sec:high_conf_samples}). Noise is then introduced into the selected samples to generate poisoned malware images, which are used to retrain the classifier and obtain a poisoned model (Section~\ref{sec:adv_samples}). Subsequently, we unlearn the poisoned samples from the poisoned classifier via gradient ascent techniques, specifically negative-gradient (NegGrad/NegGrad+) approaches, with the objective of removing the influence of the poisoned samples from the trained model (see Section~\ref{sec:poisoned_ul} for details). The resulting unlearned classifier is then evaluated against the original and poisoned classifiers to assess the effectiveness of the unlearning process, followed by explainability analysis.

\begin{table}[t]
\centering
\caption{Overview of the experimental protocol}
\label{tab:experimental_protocol}
\small
\begin{tabular}{p{0.18\columnwidth} p{0.75\columnwidth}}
\hline
\textbf{Stage} & \textbf{Experimental procedure} \\
\hline
Stage I & \textbf{Malware classification and class-level unlearning:}
PE collection, image conversion, classifier training, and class-wise unlearning using NegGrad \& NegGrad+ and subsequent evaluation \\[3pt]
\hline
Stage II & \textbf{Adversarial unlearning and manifold learning}: ~~Selection of the top 10\% high-confidence correctly classified samples from each class, noise injection, poisoned model training, sample-level unlearning, and subsequent evaluation and explainability analysis. \\
\hline
\end{tabular}
\end{table}

\subsection{Malware Classification and Class-level Unlearning}
The malware classification phase focuses on learning discriminative representations from malicious executables to accurately identify their corresponding malware families. This phase involves a systematic pipeline that transforms raw malware binaries into structured representations suitable for deep learning–based analysis. By transforming binary artifacts into visual representations, our framework enables Convolutional Neural Networks (CNNs) to extract both spatial-structural invariants and localized opcode semantics from malware samples. The end-to-end pipeline encompasses sample ingestion, byte-to-image encoding, and CNN-driven feature extraction and classification, as detailed in the subsequent subsections. To address post-deployment privacy and compliance mandates, we introduce a class-level machine unlearning phase designed to selectively scrub the parameter space of an entire target family without degrading discriminative utility on retained classes. We instantiate this removal using two gradient ascent formulations, NegGrad and its regularized counterpart, NegGrad+, and empirically evaluate the balance between deletion efficacy and retained-class generalization.

\subsubsection{Data Collection}
\label{sec:data_collection}
\begin{figure}
    \centering
    \includegraphics[width=0.6\linewidth]{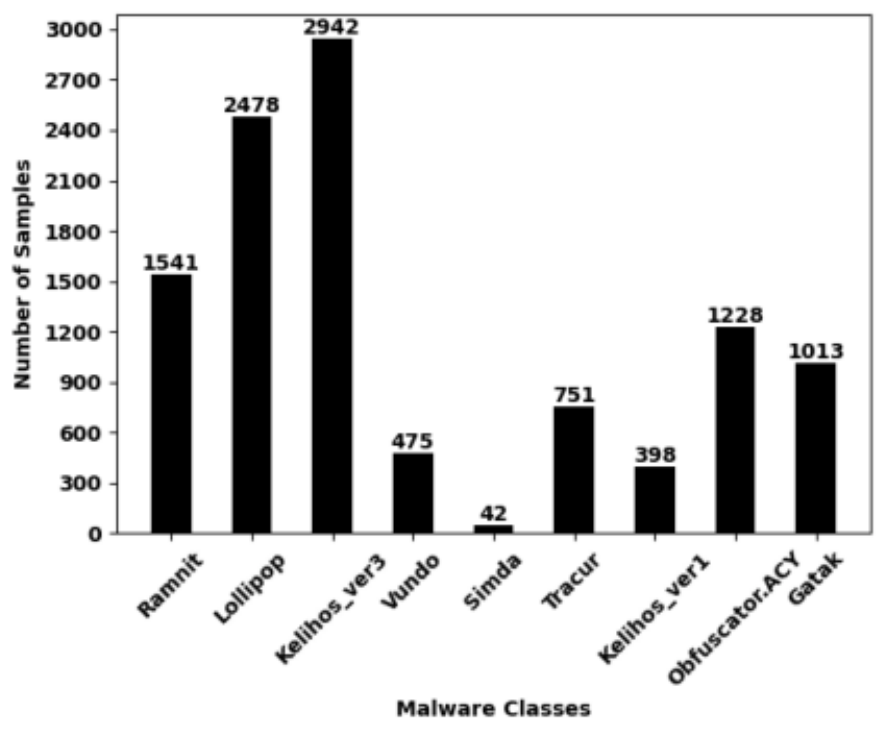}
    \caption{Statistical distribution of malware samples across different classes in the BIG 2015 dataset.}
    \label{fig:big2015_distro}
\end{figure}

We benchmark our framework against the Microsoft Malware Classification Challenge (BIG 2015) corpus~\cite{ronen2018microsoft}, which serves as a widely recognized reference standard for deep-learning-based malware detection~\cite{panconesi2015microsoft}. The dataset comprises 10,868 labeled Windows malware samples belonging to nine distinct malware families, with their class-wise distribution illustrated in Figure~\ref{fig:big2015_distro}. Each malware sample is provided in the form of raw hexadecimal byte sequences along with corresponding metadata extracted from the binary, including assembly instructions, function calls, strings, and opcodes. For this analysis, every malware instance is transformed into assembly(ASM) images formed by the frequency mapping of adjacent instructions detailed in Section \ref{sec:maltoimg}.

\subsubsection{Malware to Image Conversion}
\label{sec:maltoimg}
The next stage is the conversion of Malware PEs to images. Different features are considered in the literature for image generation, like assembly/opcode, raw binary programs, metadata-based structures, and runtime information~\cite{brosolo2026security}. In this study, we constructed the ASM image representation from the opcode sequences extracted from assembly instructions. Prior studies \cite{xuan2024bitcn, yewale2016malware} have shown that malware samples belonging to the same family tend to exhibit highly similar opcode patterns. Unlike bytecode, which encodes machine instructions in a hexadecimal, machine-readable format, assembly instructions consist of two main components: the mnemonic and the operand. The mnemonic denotes the specific operation to be executed, while the operand specifies the data involved in the operation, such as registers, memory locations, or immediate values. Operationally, opcodes dictate low-level processor execution, encompassing arithmetic routines, memory transfers, and control-flow branches. Much like raw machine code, the sequential distribution and structural ordering of assembly mnemonics encode invariant execution logic intrinsic to specific malware lineages. Because these syntactic patterns reflect common algorithmic objectives shared across family variants, they provide robust semantic signals for binary attribution and classification via deep learning architectures~\cite{xuan2024bitcn}.

To translate disassembled executables into structural visual tensors, we implement an opcode Markovian transition pipeline:

\begin{enumerate}
    \item \textbf{Trace Extraction}: For each PE sample in the dataset, we extract a sequence of assembly mnemonics from its assembly code, discarding operands and runtime parameters to focus exclusively on the operational patterns represented by the opcodes.

    \item \textbf{Transition Frequency Mapping}: A global vocabulary of unique instruction mnemonics is constructed by traversing the extracted instruction sequences across all malware classes. Let $\mathcal{V}$ denote this vocabulary, where $n=|\mathcal{V}|$ represents the total number of unique mnemonics. Each mnemonic is assigned a unique integer index, establishing a consistent correspondence between mnemonic pairs and matrix coordinates. For each PE sample, a zero-initialized matrix $\mathbf{I} \in \mathbb{R}^{n \times n}$ is independently constructed. The extracted mnemonic sequence is traversed to identify consecutive instruction pairs, and the corresponding matrix entry is incremented for each occurrence of a pair. Formally, the frequency of a mnemonic pair $(v_a,v_b)$ in sample $s$ is defined as:
    \begin{equation}
    I_{a,b}^{(s)} =
    \sum_{i=1}^{L_s-1}
    \mathbb{1}[m_i=v_a \land m_{i+1}=v_b],
    \end{equation}
    
    where $L_s$ denotes the length of the mnemonic sequence of sample $s$, and $m_i$ represents the mnemonic at position $i$. Consequently, each PE sample is represented by an individual bigram frequency matrix using the same global vocabulary.
    
    \item \textbf{Grayscale Quantization}: To encode the bigram frequencies into 8-bit single-channel grayscale images, the matrix entries are converted into unsigned 8-bit integer values using modulo-256 quantization. Specifically, each matrix entry is transformed as follows:
    \begin{equation}
    P_{a,b}^{(s)} = I_{a,b}^{(s)} \bmod 256,
    \end{equation}
    where $P_{a,b}^{(s)} \in [0,255]$ represents the resulting pixel intensity. This operation produces a grayscale image of dimensions $n \times n$ for each PE sample, with pixel intensities representing the corresponding quantized bigram frequencies.
    The global mnemonic vocabulary consists of 427 unique instruction mnemonics extracted across all malware classes. Accordingly, each PE sample is represented by an individual bigram frequency matrix of dimensions $427 \times 427$, which is subsequently converted into an 8-bit single-channel grayscale image.
\end{enumerate}

\begin{figure}
    \centering
    \includegraphics[width=0.75\linewidth]{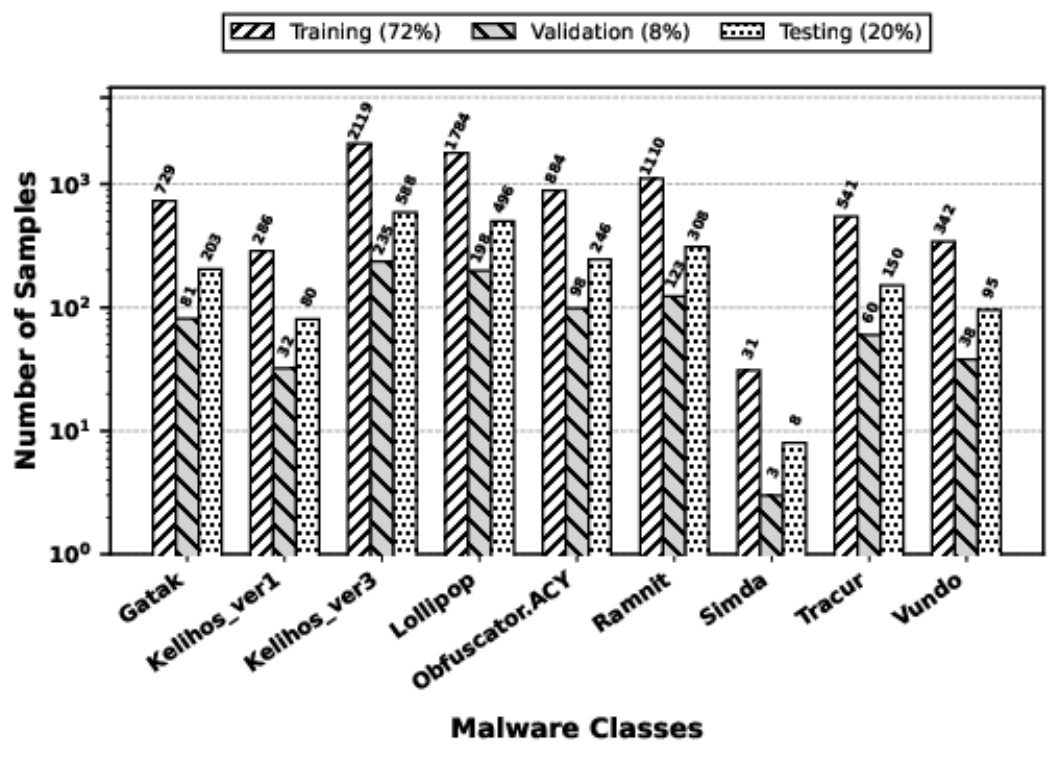}
    \caption{Class-wise distribution of the malware image dataset across the training, validation, and testing subsets. Different black-and-white hatch patterns distinguish the three subsets. The sample counts are annotated above the corresponding bars. A symmetric logarithmic scale is used on the y-axis to improve the visibility of classes with substantially smaller sample counts, particularly Simda, while accommodating the large variation in class sizes.}
    \label{fig:distro_trainvaltest}
\end{figure}

The resulting assembly-image dataset is partitioned into an 80:20 split for model optimization and final evaluation. The initial 80\% cohort is further segmented to reserve 8\% of the aggregate corpus for validation, establishing an effective 72:8:20 train-validation-test distribution across malware classes. The initial dataset division was performed using an 80:20 training-test split with a fixed random seed of 42. Stratified sampling based on the target labels was employed to preserve the class distribution across the two subsets. The class-wise train-validation-test distribution is depicted in Fig~\ref{fig:distro_trainvaltest}. 

\subsubsection{Classification Using CNN}
\label{sec:classification}
To optimize classification across the generated representations, we develop a dedicated convolutional neural network architecture. CNNs derive discriminative representations by convolving learnable filter kernels across spatial manifolds, yielding translation-invariant feature maps. Non-linear activation functions coupled with downsampling pooling layers progressively compress spatial dimensions while preserving salient structural transitions encoded in the opcode images.

Following established empirical guidelines for structural feature extraction, convolutional blocks are organized into sequential stages containing $N$ consecutive convolutional layers $(1 \le N \le 3)$ prior to activation and spatial pooling~\cite{li2021survey}. We instantiate a dedicated architecture tailored to the input modality. Structural hyperparameters, including filter counts, kernel dimensions, and dense-layer topologies, are optimized using the \textsc{KerasTuner} framework\footnote{https://keras.io/keras\_tuner/}. Specifically, we implement a \textsc{RandomSearch} strategy, which offers superior sample efficiency and broader coverage across high-dimensional parameter spaces compared to exhaustive grid searches. The specific ranges of values explored for each layer-wise hyperparameter and the learning rate are detailed in Table~\ref{tab:hyperparam_space}.

\begin{table}[ht]
\centering
\scriptsize
\caption{Search space considered for hyperparameter optimization}
\label{tab:hyperparam_space}
\begin{tabular}{lll}
\hline
\textbf{Component} & \textbf{Tunable Parameter} & \textbf{Candidate Values} \\
\hline
Convolutional block & Number of filters & \{32, 48, 64, \ldots, 240, 256\} \\
                    & Kernel dimensions & \{$(3 \times 3)$, $(5 \times 5)$\} \\[2pt]
Fully connected block & Neuron count & \{32, 48, 64, \ldots, 240, 256\} \\[2pt]
Regularization       & Dropout fraction & \{0.00, 0.05, 0.10, \ldots, 0.45, 0.50 \}\\[2pt]
Optimization          & Learning rate    & \{$1\times10^{-4}$ \ldots $1\times10^{-2}$ \} \\
\hline
\end{tabular}
\end{table}

Following hyperparameter optimization, the CNN configuration summarized in Table~\ref{tab:best_cnn} was identified as the most effective architecture for ASM image classification. The network consists of multiple convolutional stages with progressively increasing filter depth, enabling the model to capture both low-level structural patterns and higher-level semantic representations inherent in assembly images. The CNN model was trained using the Adam optimizer with a batch size of 60 for a maximum of 50 epochs. Early stopping was employed by monitoring validation accuracy, with a patience of 5 epochs, to prevent overfitting and avoid unnecessary training. Thus, training was terminated if the validation accuracy failed to improve over five consecutive epochs.

\begin{table}[!t]
\centering
\scriptsize
\caption{Optimal CNN architecture selected for classification after hyperparameter tuning.}
\label{tab:best_cnn}
\begin{tabular}{clp{5cm}}
\hline
\textbf{Stage} & \textbf{Layer Type} & \textbf{Configuration} \\
\hline
Input & Input Layer &
$128 \times 128 \times 1$ (grayscale image) \\

1 & Convolution + ReLU &
96 filters, $3 \times 3$ kernel, same padding,
stride $(1,1)$ \\

2 & Convolution + ReLU &
80 filters, $5 \times 5$ kernel, same padding,
stride $(1,1)$ \\

3 & Convolution + ReLU &
80 filters, $5 \times 5$ kernel, same padding,
stride $(1,1)$ \\

4 & Max Pooling &
$2 \times 2$ pooling window, stride $(2,2)$ \\

5 & Convolution + ReLU &
128 filters, $3 \times 3$ kernel, same padding,
stride $(1,1)$ \\

6 & Convolution + ReLU &
128 filters, $5 \times 5$ kernel, same padding,
stride $(1,1)$ \\

7 & Max Pooling &
$2 \times 2$ pooling window, stride $(2,2)$ \\

8 & Flatten &
$32 \times 32 \times 128$ 
$\rightarrow$ 131,072-D feature vector \\

9 & Fully Connected + ReLU &
224 neurons \\

10 & Output Layer &
9 neurons with Softmax activation \\
\hline
\end{tabular}
\end{table}

\subsubsection{Machine Unlearning through Negative Gradient (NegGrad)}
\label{sec:neggrad}
Prior studies have demonstrated that machine unlearning can be realized by deliberately maximizing the training loss associated with the forget set, denoted as $D_u$~\cite{nguyen2020variational}. This objective is achieved by reversing the gradient updates computed for samples in $D_u$. Such a training mechanism effectively drives the model parameters away from representations influenced by the data to be forgotten. This approach is commonly referred to as Gradient Ascent (GA) or Negative Gradient (NegGrad) in the machine unlearning literature~\cite{choi2024towards, golatkar2020eternal}. Under the NegGrad framework, the influence of samples belonging to the forget set, denoted as $x_{\text{u}} \in D_{\text{u}}$, is attenuated by intentionally updating the model parameters in a direction that increases their associated loss. Specifically, this is achieved through gradient ascent on the expected loss over the forget dataset, as expressed by:
\begin{equation}
\max_{\theta} \; \mathbb{E}_{(x,y)\sim D_{\text{u}}} \, \ell(x, y; \theta)
\end{equation}

The NegGrad training algorithm is illustrated in Algorithm~\ref{alg:neggrad}.

\begin{algorithm}
\caption{Negative Gradient Ascent (NegGrad) Training}
\label{alg:neggrad}
\begin{algorithmic}[1]

\REQUIRE
Forget dataset $D_{\text{forget}}$,
Number of epochs $N$,
Pre-trained model $M$,
Learning rate $\alpha$,
Batch size $B$

\ENSURE
Unlearned model $\theta_{\text{unlearned}}$

\STATE Initialize $\theta_{\text{unlearned}} \leftarrow \theta_M$
\STATE Define categorical cross-entropy loss $L_{\text{cls}}$
\STATE Initialize optimizer (Adam) with learning rate $\alpha$

\FOR{epoch $=1$ to $N$}
    \FOR{each batch $(x_{\text{forget}}, y_{\text{forget}})$ in $D_{\text{forget}}$}
        \STATE Compute predictions:
        $\hat{y}_{\text{forget}} = M(x_{\text{forget}})$
        \STATE Compute forget loss:
        $L_{\text{forget}} = L_{\text{cls}}(y_{\text{forget}}, \hat{y}_{\text{forget}})$
        \STATE Compute gradients:
        $g = \nabla_{\theta} L_{\text{forget}}$
        \STATE Reverse gradients: $g \leftarrow -g$
        \STATE Update model parameters:\\
        $\theta_{\text{unlearned}} \leftarrow
        \operatorname{AdamUpdate}(\theta_{\text{unlearned}}, g)$
    \ENDFOR
\ENDFOR

\STATE Evaluate $\theta_{\text{unlearned}}$

\end{algorithmic}
\end{algorithm}

However, as reported in prior studies~\cite{choi2024towards, pan2025federated}, although NegGrad can be effective in improving the forgetting score, it can unexpectedly degrade the utility of the original model. This adverse effect is commonly referred to as \emph{catastrophic model utility drop}.In this work, we apply the NegGrad+  algorithm proposed in the study \cite{kurmanji2023towards}, a modified unlearning strategy aimed at improving model utility. NegGrad+ jointly maximizes the loss over the forget set while simultaneously minimizing the loss on the retain set, thereby achieving a better balance between effective unlearning and preservation of the model’s original performance.

\subsubsection{NegGrad+ Algorithm}
\label{sec:neggrad+}
Formally, the NegGrad+ unlearning objective is defined as a joint optimization problem that balances forgetting and retention \cite{kurmanji2023towards}. Let $D_{\text{u}}$ and $D_{\text{r}}$ denote the forget and retain datasets, respectively. The NegGrad+ objective combines standard loss minimization on the retain set with loss maximization on the forget set through a weighted formulation. Specifically, the overall training objective is defined as
\begin{equation}
\small
\mathcal{L}(\mathbf{w}) =
\beta \; \frac{1}{|D_{\text{r}}|} \sum_{(x_i,y_i)\in D_{\text{r}}}
\ell\big(f(x_i;\mathbf{w}), y_i\big)
\;-\;
(1-\beta)\; \frac{1}{|D_{\text{u}}|} \sum_{(x_j,y_j)\in D_{\text{u}}}
\ell\big(f(x_j;\mathbf{w}), y_j\big),
\end{equation}

At each training step, the parameter update is given by
\begin{equation}
\mathbf{w}_{t+1} = \mathbf{w}_t - \eta \nabla \mathcal{L}(\mathbf{w}_t),
\end{equation}
where $\eta$ is the learning rate. Substituting the NegGrad+ objective, the update becomes

\begin{equation}
\small
\mathbf{w}_{t+1} = \mathbf{w}_t
- \eta \left(
\beta \, \mathbb{E}_{(x,y)\sim D_r}\!\left[\nabla_{\mathbf{w}} \ell(x,y;\mathbf{w}_t)\right]
-
(1-\beta)\, \mathbb{E}_{(x,y)\sim D_u}\!\left[\nabla_{\mathbf{w}} \ell(x,y;\mathbf{w}_t)\right]
\right)
\end{equation}

The first term corresponds to standard loss minimization on the retain set, while the second term induces gradient ascent on the forget set. Consequently, the model parameters are iteratively pushed toward configurations that preserve performance on retained data while reducing sensitivity to forgotten samples.

By adjusting $\beta$, the NegGrad+ framework is expected to provide flexible control over the extent of unlearning while potentially alleviating the catastrophic utility degradation observed in standard NegGrad approaches as per prior experiments conducted in studies \cite{cadet2025deep, kurmanji2023towards}. The complete NegGrad+ training procedure is summarized in Algorithm~\ref{alg:neggradplus}. The algorithm begins by loading the original model parameters and defining the classification loss function and optimizer. During each training epoch, mini-batches are obtained from both the retain and forget datasets. The corresponding classification losses are computed independently and combined into a joint objective, where the retain loss is weighted by $\beta$ and the forget loss is assigned a negative weight of $(1-\beta)$. A single gradient-descent update is then performed using this joint objective. Consequently, the update simultaneously minimizes the classification loss on retained samples and maximizes the classification loss on samples designated for forgetting. The running losses are accumulated to monitor the optimization process, and their mean values are computed at the end of each epoch. This joint optimization procedure is repeated for a fixed number of epochs, after which the updated model is evaluated using retain, forget, and validation performance metrics.

\begin{algorithm}[t]
\caption{NegGrad+ Unlearning}
\label{alg:neggradplus}
\begin{algorithmic}[1]

\REQUIRE
Retain dataset $D_{\mathrm{r}}$,
Forget dataset $D_{\mathrm{u}}$,
Number of epochs $N$,
Learning rate $\eta$,
Trade-off parameter $\beta$

\ENSURE
The unlearned model $\theta_{\mathrm{u}}$

\STATE Load the original model parameters $\theta_{\mathrm{u}}$
\STATE Define classification loss $L_{\mathrm{cls}}$
\STATE Initialize optimizer $O$ with learning rate $\eta$
\STATE Determine the number of retain and forget batches
       per epoch, $B_{\mathrm{r}}$ and $B_{\mathrm{u}}$
\STATE $B \gets \max(B_{\mathrm{r}},B_{\mathrm{u}})$

\FOR{epoch $=1,\ldots,N$}

    \STATE $S_{\mathrm{r}} \gets 0$
    \STATE $S_{\mathrm{u}} \gets 0$

    \FOR{step $=1,\ldots,B$}

        \STATE Obtain retain batch $(x_{\mathrm{r}},y_{\mathrm{r}})$
        \STATE Obtain forget batch $(x_{\mathrm{u}},y_{\mathrm{u}})$

        \STATE Compute retain loss: $L_{\mathrm{r}} = L_{\mathrm{cls}}(\theta_{\mathrm{u}}(x_{\mathrm{r}}),y_{\mathrm{r}})$

        \STATE Compute forget loss:$ L_{\mathrm{u}} = L_{\mathrm{cls}}(\theta_{\mathrm{u}}(x_{\mathrm{u}}),y_{\mathrm{u}})$
        
        \STATE Compute joint objective: $L = \beta L_{\mathrm{r}}
        -(1-\beta)L_{\mathrm{u}}$

        \STATE Update model parameters: $\theta_{\mathrm{u}} \gets \theta_{\mathrm{u}}-\eta\nabla_{\theta_{\mathrm{u}}}L$

        \STATE $S_{\mathrm{r}} \gets S_{\mathrm{r}}+L_{\mathrm{r}}$
        \STATE $S_{\mathrm{u}} \gets S_{\mathrm{u}}+L_{\mathrm{u}}$

    \ENDFOR

    \STATE Compute mean retain loss: $ \overline{L}_{\mathrm{r}} =
    \frac{S_{\mathrm{r}}}{B}$

    \STATE Compute mean forget loss: $ \overline{L}_{\mathrm{u}} =
    \frac{S_{\mathrm{u}}}{B}$

    \STATE Compute epoch objective: $L_{\mathrm{epoch}} = \beta\overline{L}_{\mathrm{r}} -(1-\beta)\overline{L}_{\mathrm{u}}$

\ENDFOR

\STATE Evaluate $\theta_{\mathrm{u}}$ using retain,
forget, and validation performance metrics

\RETURN $\theta_{\mathrm{u}}$

\end{algorithmic}
\end{algorithm}
\subsection{Adversarial unlearning and manifold learning}
\label{sec:adv_unlearn}
As we have discussed, malware detection and classification approaches are largely vulnerable to adversarial perturbations and manipulations.  We aim to apply the 2 gradient ascent approaches discussed so far (NegGrad and NegGrad+) in such a scenario to unlearn adversarial noisy samples from the model. In order to distinguish clean samples from noisy or adversarially manipulated ones, we employ a manifold learning-based strategy.
During feature-space analysis, high-dimensional feature representations of all training samples are projected onto the intrinsic low-dimensional manifold that characterizes the underlying data distribution. Under the assumption that uncorrupted data concentrates along this underlying manifold, poisoned samples are expected to occupy regions that are separated from the correctly classified clean samples in the projected feature space. This visual separation provides qualitative evidence that the poisoned samples exhibit feature representations distinct from the clean samples. In the present study, however, the poisoned samples are known by construction, and their indices are used directly during the unlearning process. Therefore, the manifold analysis is employed to qualitatively validate the separation between clean and poisoned samples rather than to identify the samples for unlearning.

\subsubsection{Selection of high-confidence samples}
\label{sec:high_conf_samples}

To model an adversarial poisoning attack with maximum representational impact, we select candidate samples conditioned on model confidence rather than uniform random sampling. Specifically, we target training instances predicted with the highest certainty, as corrupting these anchor points induces substantial distortion within the latent feature space. Following baseline convergence, the trained CNN conducts a full-corpus inference pass, extracting the softmax probability vector $\mathbf{p}_i = \sigma(f(\mathbf{x}_i))$ for each training instance $(\mathbf{x}_i, y_i) \in \mathcal{D}$. The predicted class corresponds to the class with the highest probability score. Only correctly classified samples are retained for further processing, ensuring that the selected samples genuinely represent patterns that the model has learned accurately.

To identify high-confidence samples, the confidence score associated with the predicted class is computed for each correctly classified sample. Within each class, the samples are ranked in descending order according to their confidence scores. The top 10\% of samples from each class are then selected as high-confidence samples. Performing the selection independently for each class maintains approximately the same class proportions as in the original training dataset and prevents the selection process from being dominated by classes containing a larger number of samples. The use of high-confidence samples serves as a heuristic for selecting training samples for targeted corruption based on the model's prediction confidence. Although high softmax confidence does not necessarily indicate greater training influence or sensitivity to perturbations, this criterion provides a consistent and reproducible strategy for sample selection. The selected samples are subsequently used as anchor training samples for introducing targeted corruptions. This experimental setup provides a controlled benchmark for evaluating the effectiveness of unlearning mechanisms in removing the effects of targeted corruptions.

\subsubsection{Adversarial Sample Generation}
\label{sec:adv_samples}
To establish an effective data poisoning baseline, perturbations are injected into an influential cohort of high-confidence training instances. Rather than corrupting the dataset uniformly at random, targeting instances that strongly anchor the model's internal feature representations ensures that the injected noise exerts maximal empirical leverage on the optimization trajectory.

We instantiate this perturbation via salt-and-pepper noise~\cite{gonzalez2009digital}. This corruption models random impulse interference by mapping selected pixel coordinates to extreme dynamic bounds (i.e., minimum or maximum intensity). The resulting high-contrast artifacts disrupt localized pixel dependencies and opcode transition patterns while preserving global topological coherence~\cite{sulaiman2010denoising}.

Formally, for an input image $x$, each pixel $x_{ij}$ is modified according to Eq.~(\ref{eq:sp_noise}):

\begin{equation}
x'_{ij} =
\begin{cases}
0 & \text{with probability } \frac{p}{2}, \\
1 & \text{with probability } \frac{p}{2}, \\
x_{ij} & \text{with probability } 1-p,
\end{cases}
\label{eq:sp_noise}
\end{equation}

where $x_{ij}$ denotes the original pixel value at location $(i,j)$, $x'_{ij}$ represents the corresponding corrupted pixel value, and $p$ is the noise intensity parameter that controls the proportion of affected pixels.

We set the corruption density to $p=0.4$, corresponding to the corruption of approximately 40\% of the spatial domain in each selected target sample. The experiment evaluates label-preserving, representation-space salt-and-pepper corruption applied to approximately 10\% of the training samples, selected from the correctly classified high-confidence samples of each malware family. This perturbation introduces substantial distributional changes into the learned feature representations while retaining the original class labels. The corrupted instances subsequently replace their uncorrupted counterparts in the training corpus. This experimental setting is designed to investigate whether machine unlearning can suppress the influence of deliberately corrupted training samples while preserving knowledge acquired from the remaining data. The scope of this experiment is limited to the specified representation-space corruption setting. It does not evaluate an optimized attacker, a backdoor attack, or functionality-preserving modifications to executable files. Similarly, the experiment does not simulate an attacker with unrestricted control over the training pipeline or access to the model's internal parameters. The findings should therefore be interpreted within the defined corruption and sample-selection protocol rather than as evidence of robustness against all forms of adversarial poisoning.

This controlled poisoning process is a complex experiment that is useful for assessing the effectiveness of machine unlearning techniques like NegGrad and NegGrad+ in identifying and removing the influence of contaminated data from trained models.

\subsubsection{Poisoned model generation}

After the noise injection phase, the corrupted dataset is utilized to simulate the data poisoning impact on the learning behavior of the model. In particular, 10\% of the training samples per class that are selected using the high-confidence sampling strategy described in Section~\ref{sec:high_conf_samples} are replaced with their adversarially corrupted equivalent. 

While most adversarial attacks are based on a carefully designed perturbation, the proposed attack uses random noise to attack the intrinsic structure of the data.

This corrupted data is used to train the model, exposing it to conflicting and incorrect feature representations. Because noise is added to high-confidence samples, which are naturally significant in the model's decision boundaries, its corrupted copies add a high degree of ambiguity during learning.

This results in several notable effects:

\begin{itemize}
    \item \textbf{Performance Degradation:} The overall classification accuracy and macro F1-score obtained in training decrease due to distorted patterns in the training data.
    
    \item \textbf{Increased Misclassifications:} The model becomes more likely to predict incorrectly, especially for samples from classes affected by noise injection.
    
    \item \textbf{Decision Boundary Distortion:} The learned decision regions move when the samples are corrupted, which leads to poor generalization.
    
    \item \textbf{Feature Misalignment:} The model might start using irrelevant or noisy features, resulting in unstable and less interpretable predictions.
\end{itemize}
The original and poisoned models are evaluated using the same held-out clean test set to ensure a consistent basis for performance comparison.
This poisoning setup provides a controlled experimental environment for investigating the effects of targeted training-data corruption and evaluating the extent to which different unlearning mechanisms can mitigate its effects while preserving the model's predictive utility.

\subsubsection{Poisoned model analysis}

Once the model is trained on the corrupted dataset, it is crucial to study the impact of the added noise on feature representations learned by the model. Since a portion of high-confidence samples is replaced with adversarially corrupted versions, the model is expected to learn distorted patterns. This may cause a decrease in the classification performance and an alteration of the internal representation of the features in the model. A visualization-based analysis is carried out to gain insight into these changes, employing dimensionality reduction methods.

\textbf{t-SNE Visualization:}
t-Distributed Stochastic Neighbor Embedding (t-SNE) is a non-linear dimensionality reduction technique commonly used for visualization of high-dimensional data in a low-dimensional (usually 2D or 3D) space. It is based on preserving local neighborhood relationships, grouping together similar data points in high-dimensional space into the projected space~\cite{van2008visualizing}.

In this paper, the feature representations obtained by the trained model are used to apply t-SNE. These features are similar to latent embeddings that are learned by the network before the last classification layer.

t-SNE can map these high-dimensional features into a 2D space that allows for the visualization of the distribution of the data over the different classes. The samples tend to cluster together in a fairly distinct fashion, with each class having a specific cluster. Corrupted samples, in contrast, tend to fall outside of these clusters, or to be scattered or fuzzy with other clusters.

This behavior provides an intuitive way to identify the impact of noise on the feature space. Samples that lie far from their expected clusters can be interpreted as anomalous or corrupted. Thus, t-SNE serves as an effective tool for analyzing how adversarial corruption affects the learned representations and for supporting the need for subsequent unlearning techniques.

\subsubsection{Unlearning poisoned samples}
\label{sec:poisoned_ul}

In this phase, the influence of the poisoned samples is removed from the trained classifier using two gradient-based machine unlearning approaches, namely NegGrad (Section~\ref{sec:neggrad}) and NegGrad+ (Section~\ref{sec:neggrad+}). The objective is to effectively forget the selected poisoned samples while retaining the knowledge acquired from the non-poisoned training data. The resulting unlearned models are compared with the original and poisoned models to assess the effectiveness of the unlearning process. A comprehensive evaluation is conducted through both quantitative and qualitative analyses. The evaluation considers prediction-probability density, loss density, and layer-wise weight magnitudes. In addition, explainability-based analyses, including Structural Similarity Index (SSIM) and Class Activation Mapping (CAM), are employed to analyze changes in the model's visual representations and decision behavior. In addition to this, t-SNE projections are used to visualize the feature-space distribution of samples and examine the effect of poisoning and unlearning on the learned representations.

\section{Experiments and Results}
In this section, we present the experimental setup and evaluate the performance of our proposed method.

\subsection{Experimental setup}

The experiments were conducted on systems running Windows 11 Professional. The proposed solution was implemented in Python 3.12.13 using machine learning and deep learning libraries, including Scikit-learn 1.6.1, Keras 3.13.2, and PyTorch 2.10.0+cu128. Matplotlib 3.10.0 and Seaborn 0.13.2 were used for result visualization. All experiments were performed using an NVIDIA T4 GPU.

The random seed was set to 42 for dataset splitting. The initial model training was performed using PyTorch, with categorical cross-entropy as the optimization objective and  using Adam as the optimizer, with a learning rate of $1 \times 10^{-4}$. The model was trained for 60 epochs with a batch size of 32, with an early stopping mechanism by monitoring validation accuracy with a patience of 15 epochs and restoring the best weights. Keras is used for hyperparameter tuning, model plotting, model saving, and loading. Particularly, KerasTuner was used for hyperparameter tuning. The reported results represent single-run results.
Both machine unlearning methods were initialized from the best-performing poisoned model checkpoint and implemented using PyTorch. The Adam optimizer was employed with a batch size of 32 for both methods. During each epoch, every retain batch was paired with one forget batch, with the forget batches cycled through the forget set as necessary.

For NegGrad, the learning rate was set to $5 \times 10^{-7}$, and the unlearning procedure was performed for 16 epochs. The retain set was used exclusively to monitor classification accuracy and did not contribute to the optimization objective.
For NegGrad+, the retain-set loss and forget-set loss are jointly optimized. The weighting parameter $\beta$ was set to 0.9 for sample-wise unlearning and 0.8 for class-wise unlearning. The learning rate was set to $1 \times 10^{-6}$, and the model was optimized for 12 epochs. Global gradient-norm clipping with a maximum norm of 1.0 was applied to stabilize the optimization process.

\subsection{Performance Metrics}

We evaluated the classification performance of the malware classification model using standard evaluation metrics, including accuracy, precision, recall, and F1-score. Since the task involves nine-way single-label classification, precision and recall are computed for each malware family using a one-versus-rest (OvR) strategy, where the target family is treated as the positive class, and all remaining families are treated as the negative class.

\begin{itemize}

\item \textbf{Accuracy (A)}: Accuracy measures the proportion of correctly classified samples among the total number of evaluated samples. For a multiclass single-label classification problem, it is defined as:

\begin{equation}
A = \frac{1}{N}\sum_{i=1}^{N}
\mathbb{I}(\hat{y}_i = y_i)
\end{equation}

where $N$ denotes the total number of samples, $\hat{y}_i$ is the predicted label, and $y_i$ is the corresponding ground-truth label.

\item \textbf{Precision (P):} Precision for a malware family $i$ represents the proportion of samples correctly predicted as belonging to that family among all samples predicted as belonging to it. Using the one-versus-rest formulation, it is computed as:

\begin{equation}
P_i = \frac{TP_i}{TP_i + FP_i}
\end{equation}

\item \textbf{Recall (R):} Recall for a malware family $i$ represents the proportion of correctly identified samples belonging to that family among all actual samples of that family. It is calculated as:

\begin{equation}
R_i = \frac{TP_i}{TP_i + FN_i}
\end{equation}

\item \textbf{F1-Score ($F_1$):} The class-wise F1-score is the harmonic mean of precision and recall, providing a balanced measure of both metrics. It is defined as:

\begin{equation}
F_{1,i} = 2 \times
\frac{P_i \times R_i}{P_i + R_i}
\end{equation}

To obtain an overall F1-score across all malware families, we consider both macro-averaged and support-weighted F1-scores. Macro-F1 assigns equal importance to every class, irrespective of its sample count, and is calculated as:

\begin{equation}
F_{1}^{macro} = \frac{1}{C}
\sum_{i=1}^{C} F_{1,i}
\end{equation}

where $C$ denotes the total number of classes. In contrast, support-weighted F1 calculates the average of class-wise F1-scores by assigning weights proportional to the number of actual samples in each class. It is defined as:

\begin{equation}
F_{1}^{weighted} =
\frac{\sum_{i=1}^{C} n_i F_{1,i}}{N}
\end{equation}

where $n_i$ denotes the number of actual samples belonging to class $i$, and $N$ is the total number of samples. Thus, macro-F1 treats all classes equally, whereas support-weighted F1 accounts for differences in class support.

\end{itemize}

In addition to the above metrics, we evaluated the effectiveness of the unlearning process and the preservation of model utility using forget accuracy, retain accuracy, and overall test accuracy.

\begin{itemize}

\item \textbf{Forget Accuracy ($A_f$):} Forget accuracy measures prediction behavior
on deleted training examples $D_u$; its interpretation depends on the removal scenario and
the retain-only retrained reference. It is computed as:

\begin{equation}
A_f =
\frac{1}{|D_u|}
\sum_{(x_i,y_i)\in D_u}
\mathbb{I}
\left(
\hat{y}_i = y_i
\right)
\end{equation}

\item \textbf{Retain Accuracy ($A_r$):} Retain accuracy evaluates the classification performance of the unlearned model on the retain dataset $D_r$. A higher retain accuracy indicates better preservation of useful knowledge associated with the retained samples. It is defined as:

\begin{equation}
A_r =
\frac{1}{|D_r|}
\sum_{(x_i,y_i)\in D_r}
\mathbb{I}
\left(
\hat{y}_i = y_i
\right)
\end{equation}

\end{itemize}

Here, $\hat{y}_i$ denotes the predicted label of sample $x_i$, $y_i$ represents the corresponding ground-truth label, and $\mathbb{I}(\cdot)$ is the indicator function that returns 1 when the condition is true and 0 otherwise. $TP_i$, $FP_i$, and $FN_i$ denote the true positives, false positives, and false negatives, respectively, for malware family $i$ under the one-versus-rest formulation.

\subsection{Building a DL-based Malware Classifier}

\begin{figure}
    \centering
    \includegraphics[width=0.7\linewidth]{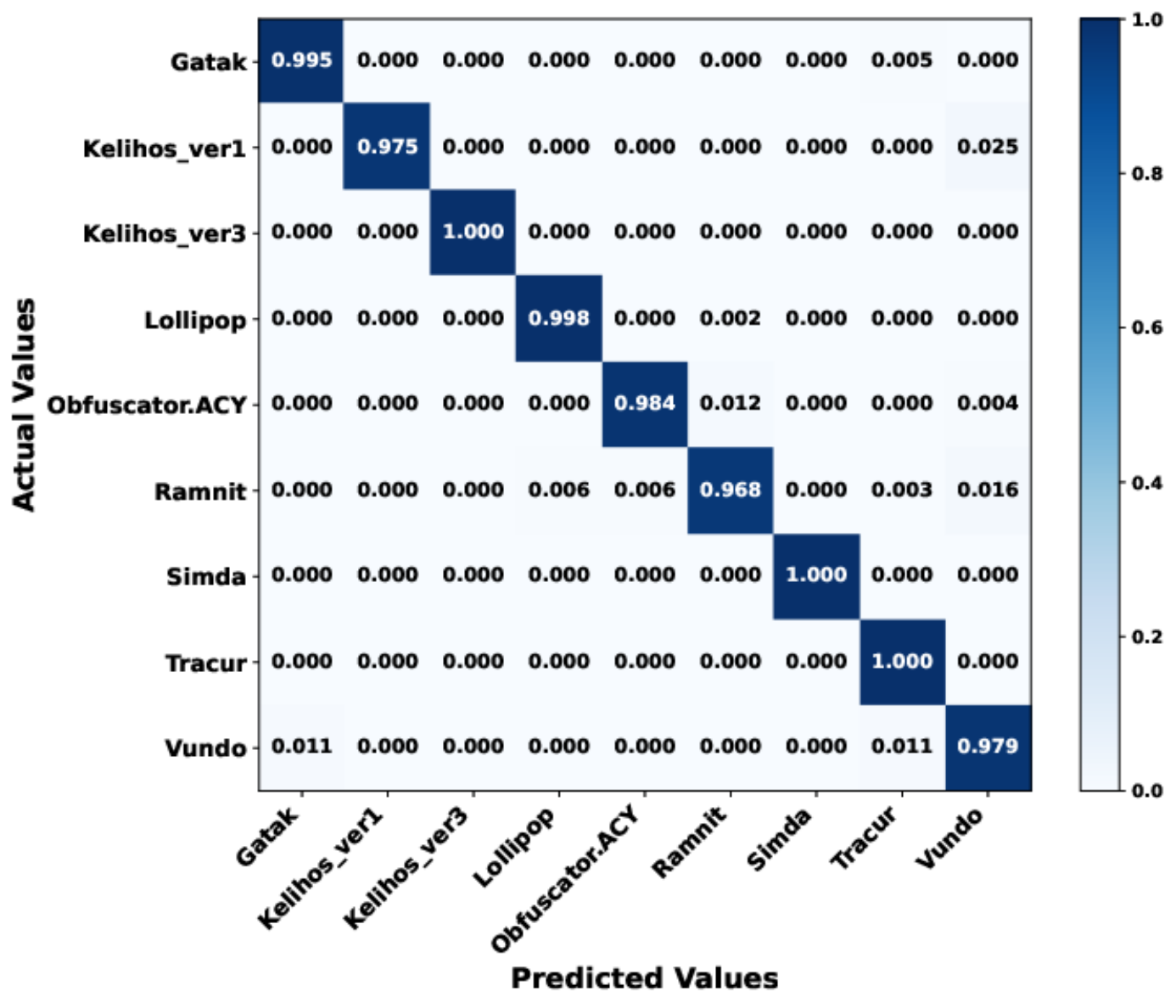}
    \caption{Confusion matrix of the original model}
    \label{fig:cm_original}
\end{figure}

Initially, we trained the optimal CNN model obtained through hyperparameter tuning in Table~\ref{tab:best_cnn} on the ASM image representation of the Microsoft Big 2015 dataset. The trained model achieved a test accuracy of $0.9921$ and an F1-score of $0.9811$. The class-wise detection performance is illustrated in Figure~\ref{fig:cm_original} through the confusion matrix. 

It can be observed that three malware classes achieved a perfect detection rate of 100\%, whereas five other classes attained detection accuracies exceeding 97\%.

\subsection{Unlearning a Class via NegGrad Algorithm}

\begin{figure}
    \centering
    \includegraphics[width=0.7\linewidth]{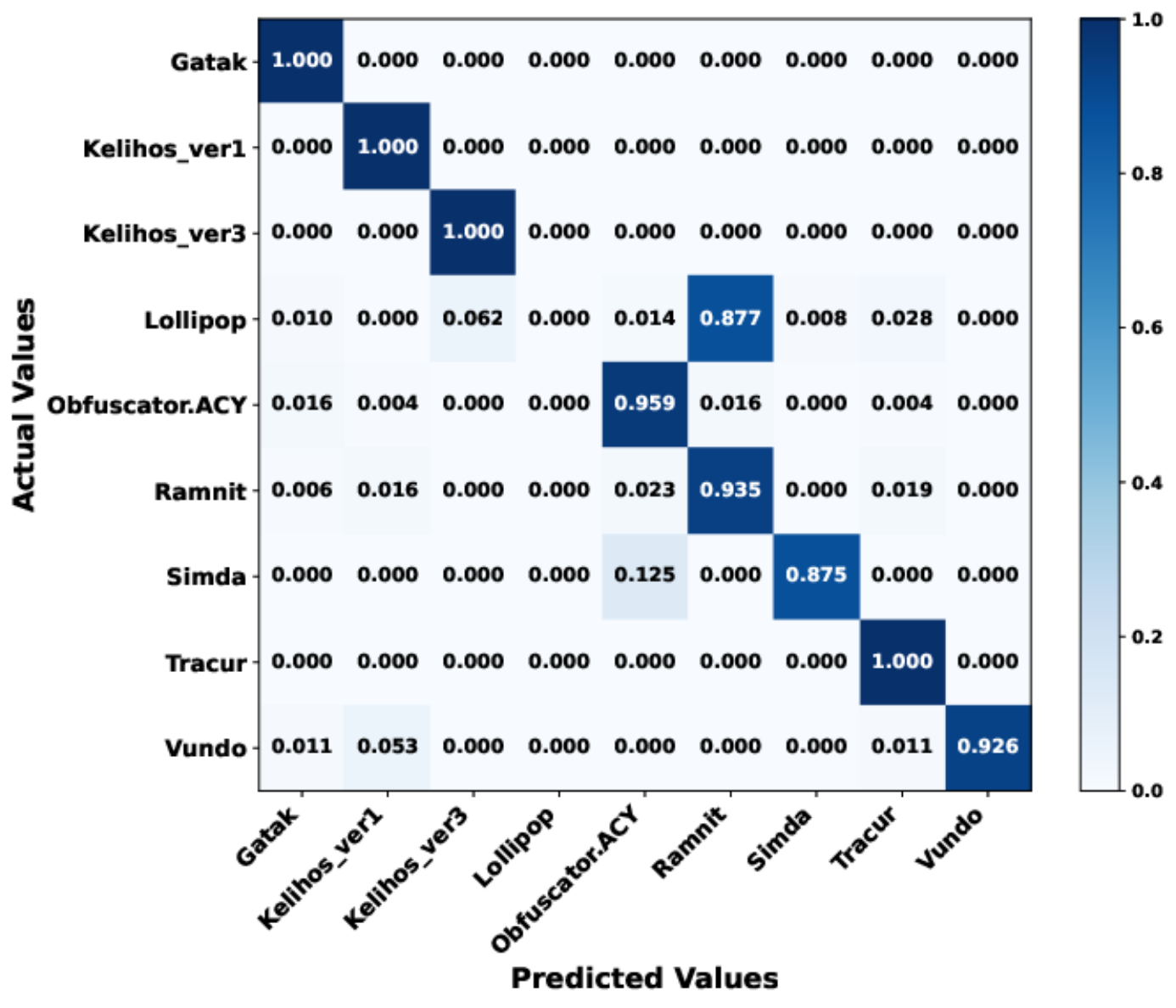}
    \caption{Confusion matrix of the unlearned model obtained using the NegGrad algorithm}
    \label{fig:cm_unlearned}
\end{figure}

Now, we apply the NegGrad algorithm discussed in Section~\ref{sec:neggrad} to the malware classifier developed in the previous stage. The unlearning procedure exclusively utilizes the designated forget dataset, which is processed sequentially in mini-batches of 32 samples without shuffling. For each batch, the categorical cross-entropy loss is computed, and gradient ascent is performed by reversing the loss gradients before applying the Adam optimizer. The learning rate is set to 0.001, and the unlearning procedure is executed for 5 epochs. The forget dataset, comprising $2,478$ samples, is processed sequentially in mini-batches of 32 samples without shuffling. This results in 78 optimizer updates per epoch, including the final incomplete batch of 14 samples. The unlearning procedure is performed for 5 epochs, resulting in a total of 390 optimizer updates. In this experiment, the objective is to forget the class Lollipop from the Microsoft Big 2015 dataset. Accordingly, all samples belonging to the Lollipop class in the training set are treated as the forget set, while samples from the remaining classes constitute the retain set. Following the NegGrad approach, negative gradient ascent is performed by reversing the gradients corresponding to the forget set during training. As a result, the classifier successfully forgets the target class, reducing its classification accuracy for the Lollipop class to 0\%. The confusion matrix corresponding to the unlearned model is illustrated in Figure~\ref{fig:cm_unlearned}. 

The confusion matrix indicates a noticeable decline in the classification performance of certain malware families following the unlearning process. Specifically, the Lollipop class exhibits a detection rate of 0\%, suggesting that the model has successfully forgotten the target class, with 87.7\% of its samples being misclassified as Ramnit. The unlearning process also affects the recognition of other malware families, particularly Simda, Vundo, and Ramnit, whose detection accuracies decrease to $87.5\%$, $92.6\%$, and $93.5\%$, respectively. In contrast, Gatak, Kelihos\_ver1, Kelihos\_ver3, and Tracur maintain relatively high detection accuracies, indicating that the impact of unlearning is not uniform across all retained classes.

To evaluate the effectiveness of the proposed method, its performance was compared with a baseline model retrained from scratch using only the retain set. The retrained model successfully reduced the accuracy on the forget set to 0\%, while preserving the overall utility more effectively, achieving a test F1-score of $80.40\%$, compared to $74.02\%$ obtained by the NegGrad approach. However, this improvement comes at the cost of significantly higher computational time, as retraining from scratch is considerably more time-consuming than NegGrad.

\subsection{Comparison between NegGrad and retraining}

To better understand the behavior of the NegGrad unlearning approach, we compared the density prediction probability distributions (Section~\ref{sec:density_pred_prob}) and loss values (Section~\ref{sec:density_loss}) and layer-wise overall weight comparison of the original model, the NegGrad model, and the retrained model. 

\subsubsection{Density of prediction probability}
\label{sec:density_pred_prob}
\begin{figure}
    \centering
    \includegraphics[width=0.7\linewidth]{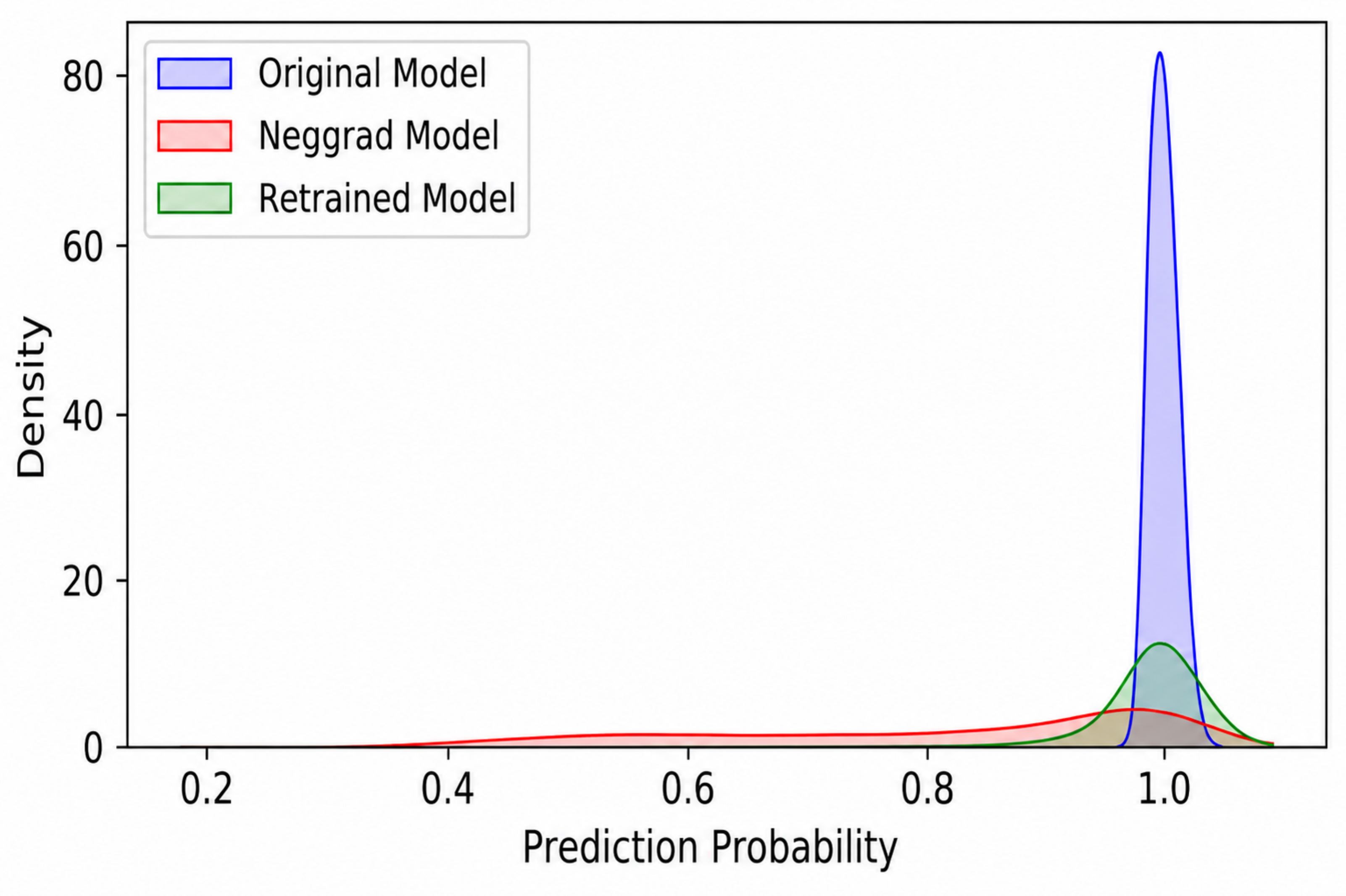}
    \caption{Density distribution of prediction probabilities for the original model, NegGrad model, and retrained model on the forget set (1,784 samples from the Lollipop class). The original model exhibits a sharp peak near a prediction probability of 1.0, indicating highly confident predictions, whereas the NegGrad and retrained models show comparatively broader distributions, reflecting changes in prediction confidence following unlearning. These distributions serve as descriptive behavioral diagnostics of the models' prediction confidence and do not establish equivalence between the NegGrad model and the retrained model.}
    \label{fig:density_pred_neggrad}
\end{figure}

The density plot of prediction probability as shown in Figure~\ref{fig:density_pred_neggrad} shows that the original model exhibits a sharp density peak near the prediction probability of 1.0, indicating highly confident predictions.

Following unlearning, both the NegGrad and retrained models exhibit broader prediction-probability distributions with comparatively reduced confidence on the forget set. Although the two distributions show some degree of similarity, differences in their distributional patterns indicate that NegGrad does not fully reproduce the predictive behavior of retraining. These observations suggest that NegGrad alters the model's confidence in its predictions on the targeted forget set, providing a descriptive indication of its forgetting behavior. However, the distributional overlap alone does not establish equivalence between the two approaches or confirm complete removal of the forget-set influence. While retraining achieves slightly higher utility on the retained data, NegGrad offers a computationally less expensive alternative to full retraining, with its effectiveness requiring consideration alongside both forgetting and retention performance.

\subsubsection{Density of loss 
}
\label{sec:density_loss}
\begin{figure}
    \centering
    \includegraphics[width=0.7\linewidth]{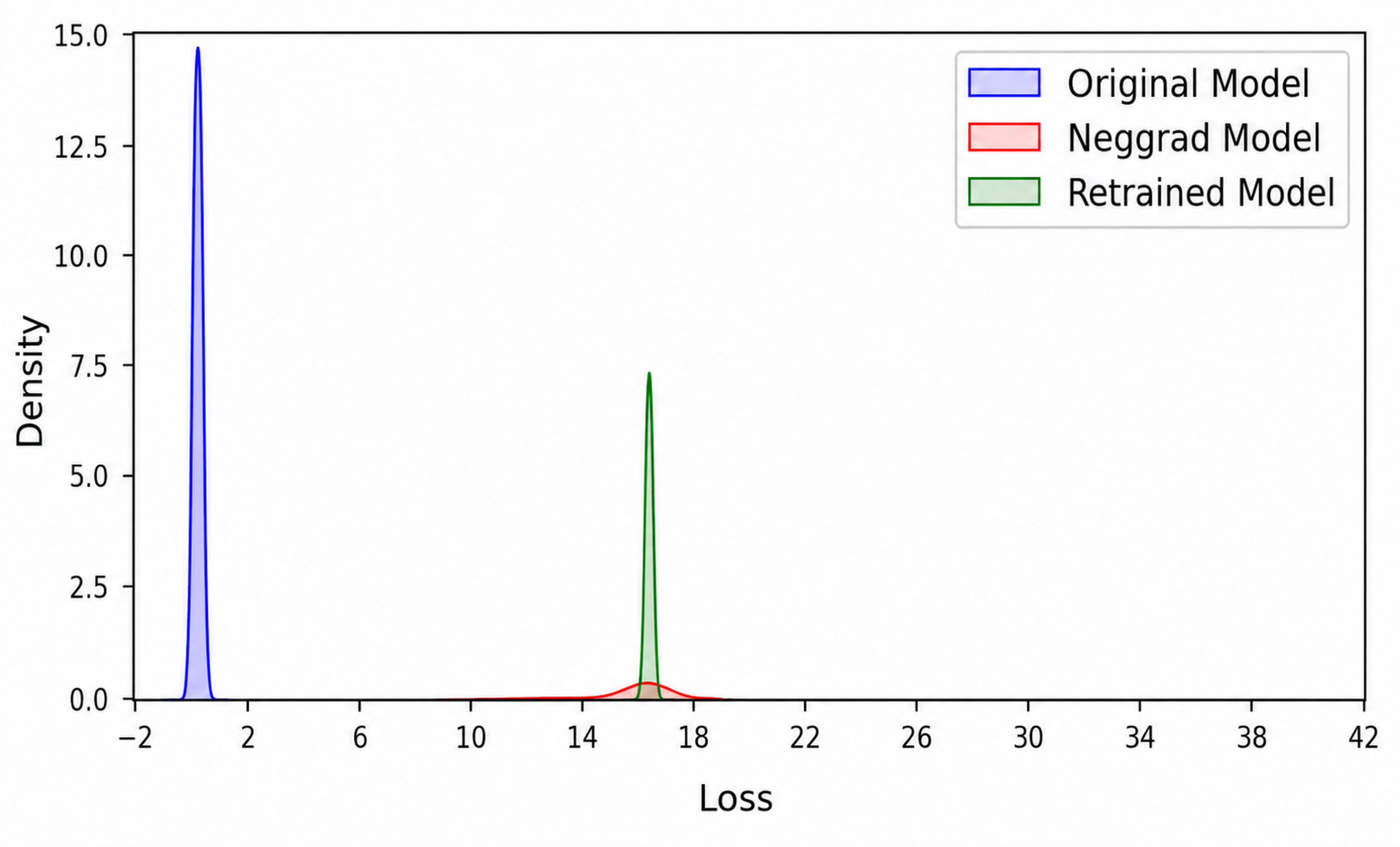}
    \caption{Density distribution of loss values for the original model, NegGrad model, and retrained model on the forget set (1,784 samples from the Lollipop class). The original model exhibits a sharp peak at very low loss values, indicating confident and accurate predictions on the forget samples. In contrast, the NegGrad and retrained models show distributions shifted toward higher loss values, reflecting changes in their predictive behaviour following unlearning. These distributions provide descriptive behavioral diagnostics of forgetting.}
    \label{fig:density_loss_neggrad}
\end{figure}

The density plot of loss values depicted in Figure~\ref{fig:density_loss_neggrad} reveals a clear distinction between the original, NegGrad, and retrained models. The original model exhibits a sharp density peak at a very low loss value, indicating highly confident and accurate predictions before unlearning.

Following unlearning, both the NegGrad and retrained models exhibit distributions shifted toward higher loss values on the forget set ($1,784$ Lollipop samples), indicating a substantial reduction in their predictive confidence and accuracy on the targeted samples. The NegGrad model exhibits a wider spread across the higher-loss region compared with the retrained model, suggesting greater variability in its loss responses. In contrast, the retrained model displays a relatively narrower and more concentrated peak within a similar loss range, indicating more consistent loss behavior across the forget samples.

The relatively close alignment between the loss distributions of the NegGrad and retrained models suggests that NegGrad captures certain behavioral characteristics of full retraining. However, the differences in distributional spread indicate that their responses are not identical. These distributions serve as descriptive behavioral diagnostics of forgetting rather than direct evidence of equivalent parameter updates or complete removal of learned information. Despite this limitation, NegGrad offers a computationally less expensive alternative to full retraining, although its effectiveness should be assessed jointly through forgetting performance and retained-data utility.

\subsubsection{Layerwise weight magnitude}

\begin{figure*}[h]
    \centering
    \includegraphics[width=0.7\linewidth]{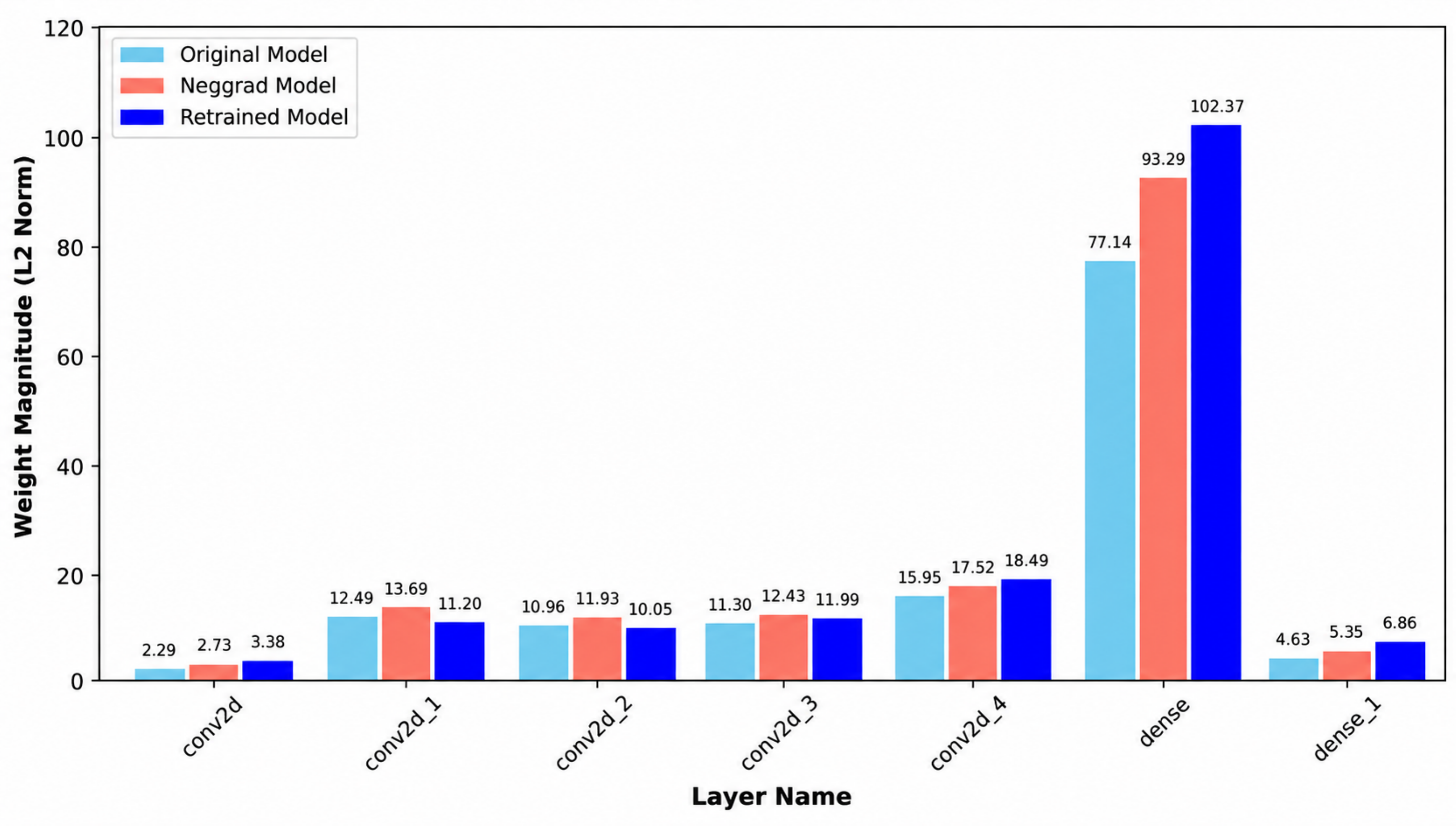}
    \caption{Layer-wise comparison of weight magnitudes (L2 norm) for the original model, NegGrad model, and retrained model. The figure illustrates the impact of unlearning on different network layers by comparing the overall parameter magnitudes after applying NegGrad and full retraining.}
    \label{fig:layer-wise_neggrad}
\end{figure*}

Figure~\ref{fig:layer-wise_neggrad} shows the weight magnitude comparison of the layers after NegGrad and retraining; differences in the parameter distribution after the two steps are apparent. Overall, both NegGrad and retrained models have larger magnitudes for their weights than the original model, which suggests that the unlearning process does alter the learned parameter space.

The largest difference in weight magnitude exists in the dense layer with a weight of 77.14 in the original model, $93.29$ in the NegGrad model, and $102.37$ in the retrained model. This suggests that the higher-level feature representations are most affected during the forgetting process. A similar trend can also be observed in the dense\_1 layer, where both unlearning approaches result in increased weight norms compared to the original model.

For the convolutional layers, the variations are comparatively moderate, indicating that the lower-level feature extraction layers remain relatively stable during unlearning. Interestingly, the overall layer-wise trends of the NegGrad and retrained models are relatively similar across most layers, demonstrating that NegGrad modifies the parameter space in a manner comparable to full retraining. This similarity further supports the effectiveness of NegGrad as an efficient unlearning strategy capable of approximating retraining behavior while avoiding the high computational overhead associated with training the model from scratch.

\subsection{Unlearning a class via NegGrad+ algorithm}

In this experiment, the NegGrad+ algorithm (Algorithm~\ref{alg:neggradplus}) is applied to unlearn the Lollipop malware class, similar to the procedure followed for the NegGrad algorithm in Section~\ref{sec:neggrad}. Following the NegGrad+ strategy, gradient ascent is performed on the forget set by reversing its gradients, while gradient descent is simultaneously applied to the retain set in order to preserve the utility of the model.

As a result, the classifier successfully forgets the target class, reducing the classification accuracy of the Lollipop class to 0\%, while maintaining better overall model performance compared to the standard NegGrad approach. In this experiment, the regularization parameter $\beta$ was set to 0.8 after empirical evaluation over a range of values from 0.5 to 1. The parameter $\beta$ controls the balance between the retain loss and forget loss, where the retain loss is weighted by $\beta$ and the forget loss by $(1-\beta)$. A value greater than 0.5 is preferred because the optimization objective aims not only to suppress the influence of the forget set, but also to preserve the knowledge associated with the retain set, similar to the trade-off observed in min-max optimization problems. Higher values of $\beta$ emphasize retain-set learning, thereby helping to maintain model utility while still achieving effective forgetting.

\begin{figure}
    \centering
    \includegraphics[width=0.7\linewidth]{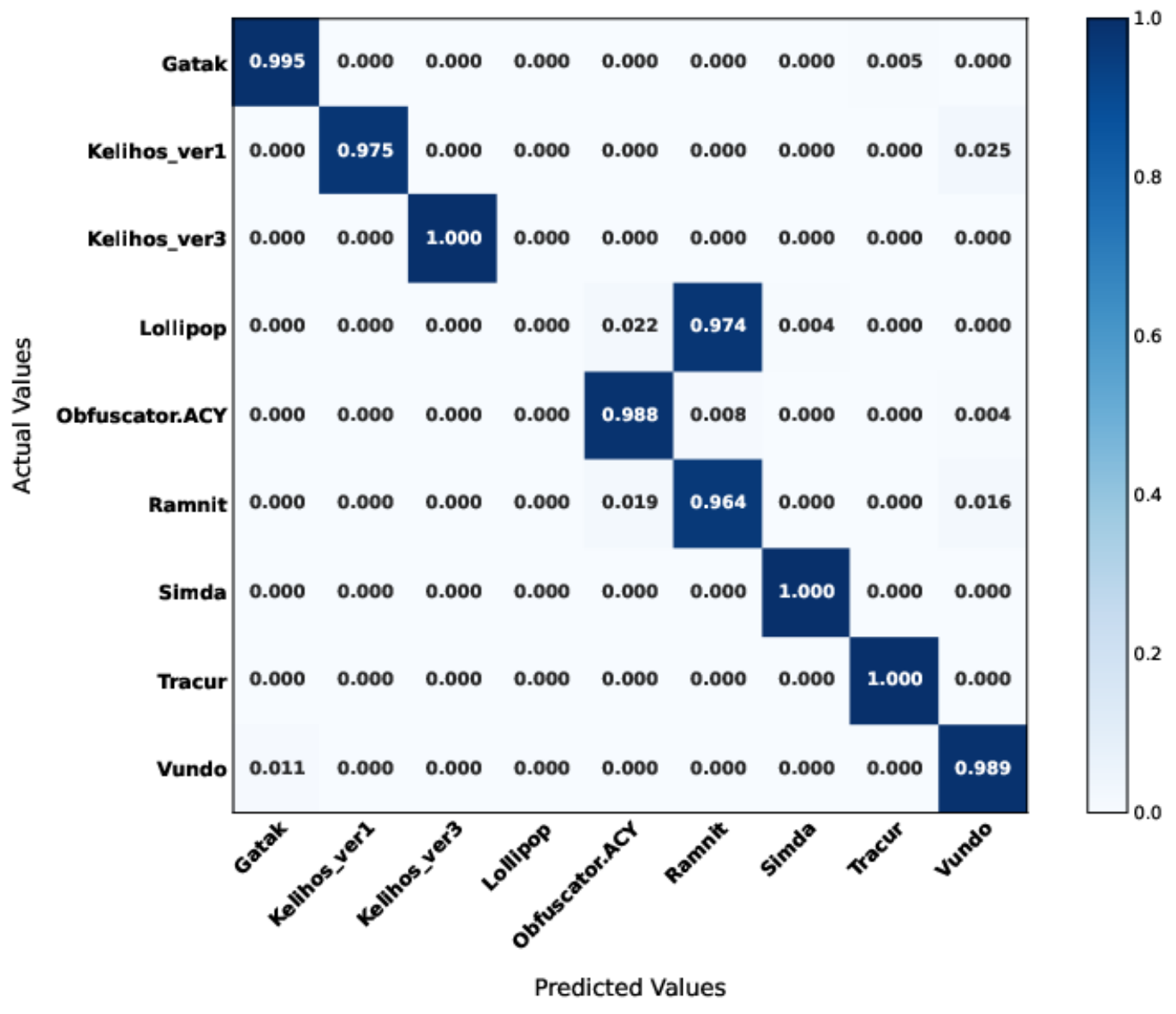}
    \caption{Confusion matrix of the unlearned model obtained using the NegGrad+ algorithm}
    \label{fig:cm_neggradplus}
\end{figure}

The confusion matrix corresponding to the unlearned model obtained using the NegGrad+ algorithm is illustrated in Figure~\ref{fig:cm_neggradplus}. The confusion matrix demonstrates a significant improvement in utility preservation compared to the standard NegGrad approach while still achieving successful forgetting of the Lollipop class. In both methods, the detection accuracy of the forget class is reduced to 0\%, indicating effective unlearning. However, NegGrad+ substantially reduces the unintended degradation in the retain classes. For instance, in the NegGrad confusion matrix (Figure~\ref{fig:cm_unlearned}), the class Simda experienced a severe drop in detection accuracy, whereas NegGrad+ retains the detection accuracy at 1.00. Similarly, classes such as Obfuscator.ACY and Vundo retain higher classification performance under NegGrad+. These observations indicate that the weighted optimization mechanism introduced in NegGrad+ effectively balances forgetting and retention, thereby preserving the overall utility of the model more efficiently than the original NegGrad algorithm.

\subsection{Comparison between NegGrad+ and Retraining}
To better understand the behavior of the NegGrad+ unlearning approach, we compared the density prediction probability distributions (Section~\ref{sec:density_pred_prob_neggrad+}) and loss values (Section~\ref{sec:density_loss_neggrad+}) and layer-wise overall weight comparison of the original model, the NegGrad+ model, and the retrained model (Section~\ref{sec:layer_wise_neggrad+}) as we did for NegGrad approach.

\subsubsection{Density of prediction probability}
\label{sec:density_pred_prob_neggrad+}
The density plot of prediction probabilities shown in Figure~\ref{fig:density_pred_neggrad+} exhibits a sharp peak near 1.0 for the original model, indicating highly confident predictions, similar to the observations in the NegGrad approach.

Following unlearning, both the NegGrad+ and retrained models exhibit broader prediction-probability distributions with comparatively reduced confidence than the original model on the forget set (1,784 Lollipop samples). Compared with standard NegGrad, however, NegGrad+ exhibits a distribution that more closely aligns with the retrained model, indicating greater similarity in their prediction-confidence patterns. This suggests that NegGrad+ produces forgetting behavior more consistent with that of full retraining. However, the observed distributional similarity should be interpreted as a descriptive behavioral diagnostic rather than evidence of equivalent forgetting or parameter updates. The effectiveness of NegGrad+ in balancing forgetting and utility preservation should therefore be assessed alongside its performance on the retain set (6,042 samples). Overall, NegGrad+ demonstrates closer behavioral alignment with retraining than standard NegGrad, while offering a computationally less expensive alternative to retraining from scratch.

\begin{figure}
        \centering
        \includegraphics[width=0.7\linewidth]{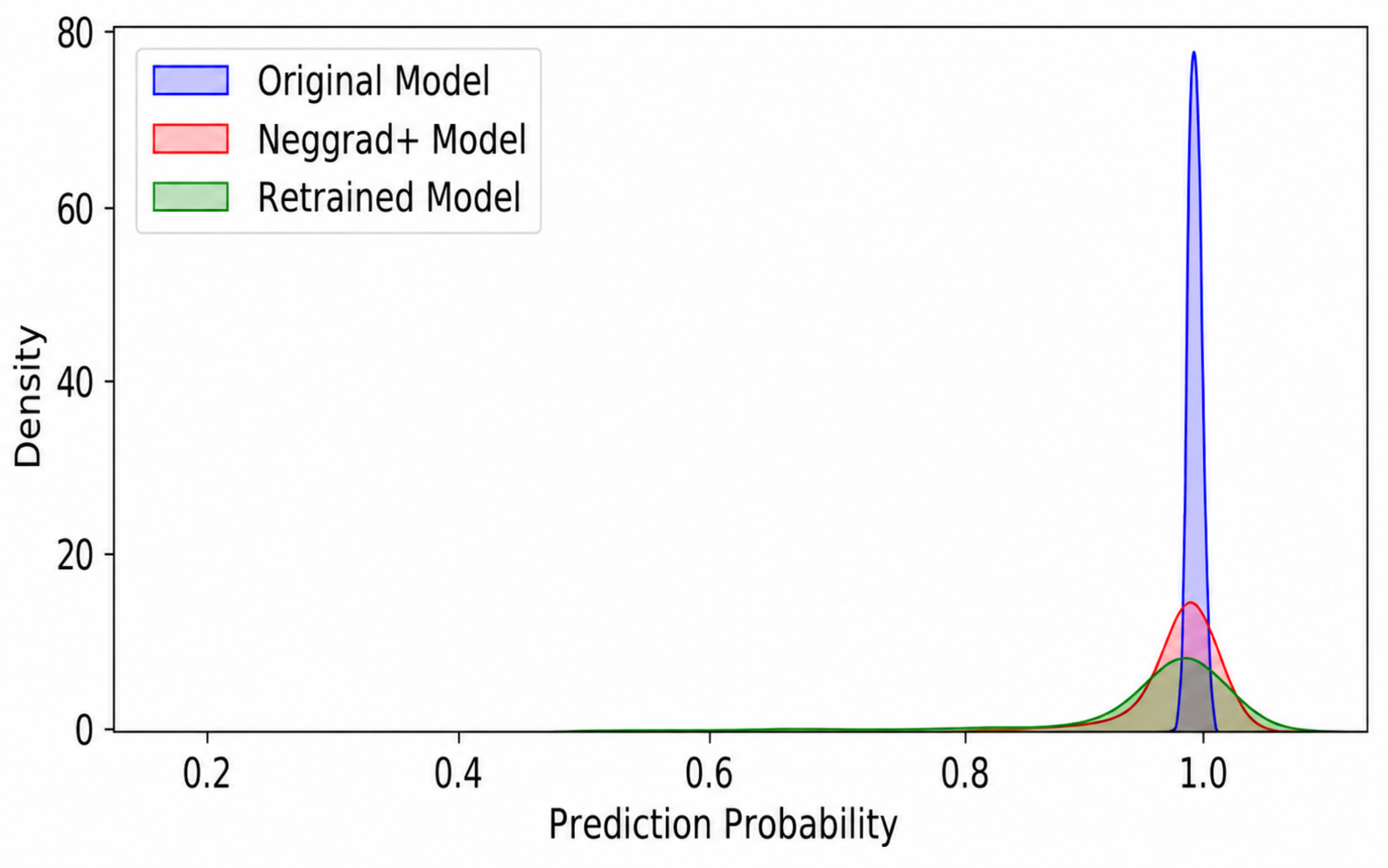}
        \caption{Density distribution of prediction probabilities for the original model, NegGrad+ model, and retrained model on the forget set (1,784 samples from the Lollipop class). The original model exhibits a sharp peak near a prediction probability of 1.0, indicating highly confident predictions on the forget samples. In contrast, the NegGrad+ and retrained models exhibit comparatively similar, broader distributions, suggesting closer alignment in their prediction-confidence patterns following unlearning than observed with NegGrad. These distributions serve as descriptive behavioral diagnostics of forgetting and model behavior, rather than proof of equivalence between NegGrad+ and retraining.}
        \label{fig:density_pred_neggrad+}
    \end{figure}

\subsubsection{Density of loss values}
\label{sec:density_loss_neggrad+}
\begin{figure}
    \centering
    \includegraphics[width=0.7\linewidth]{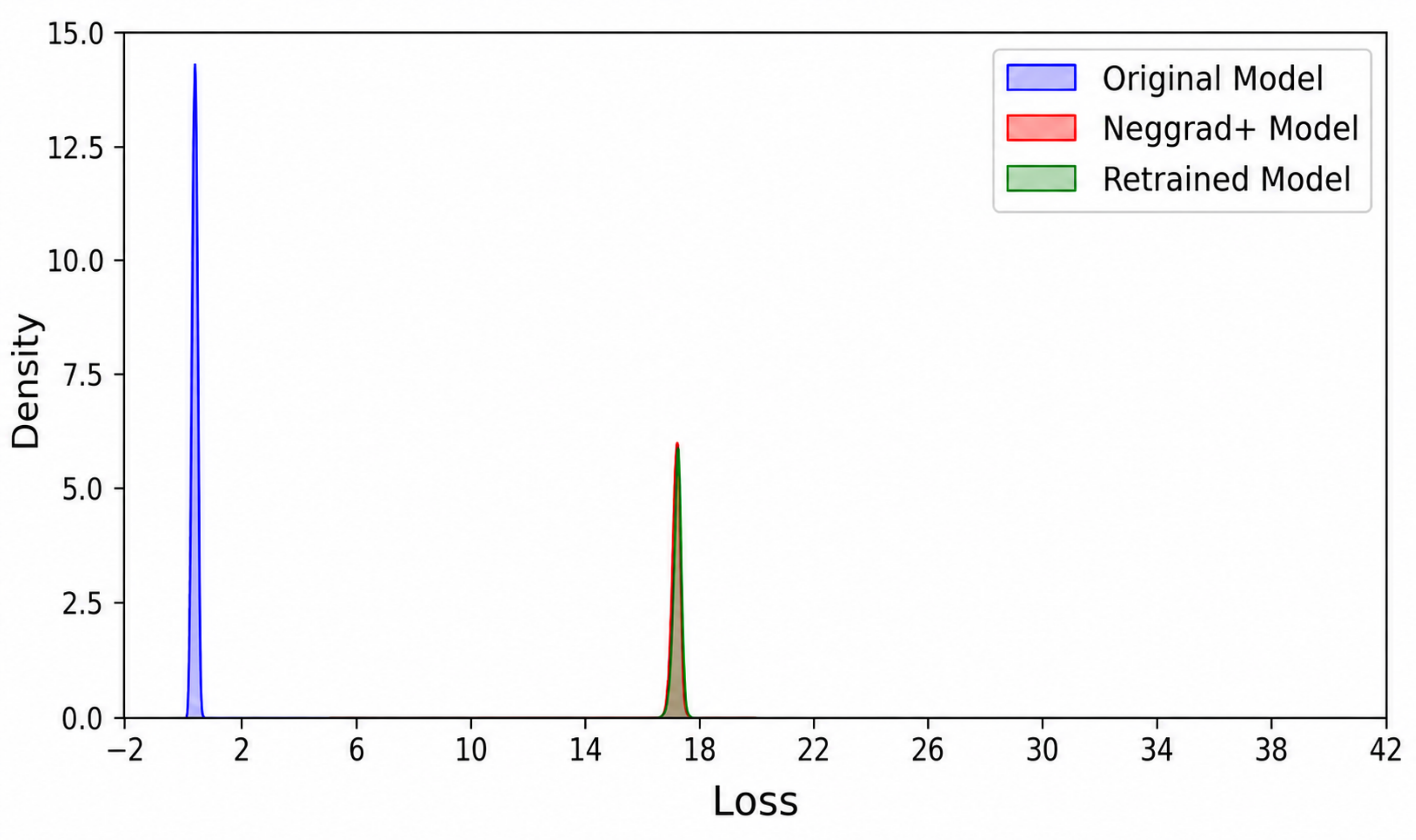}
   \caption{Density distribution of loss values for the original model, NegGrad+ model, and retrained model on the forget set (1,784 samples from the Lollipop class). The original model exhibits a sharp peak at very low loss values, indicating confident and accurate predictions on the forget samples. In contrast, the NegGrad+ and retrained models exhibit closely aligned distributions concentrated around higher loss values, suggesting similar changes in predictive behaviour following unlearning. These distributions provide descriptive behavioral diagnostics of forgetting and indicate closer alignment between NegGrad+ and retraining.}
    \label{fig:density_loss_neggrad+}
\end{figure}

The density plot of loss values depicted in Figure~\ref{fig:density_loss_neggrad+} reveals a clear distinction between the original, NegGrad+, and retrained models. The original model exhibits a sharp density peak at a very low loss value, as in the previous case, indicating highly confident and accurate predictions before unlearning.

The density plot of loss values shows that both the NegGrad+ and retrained models exhibit distributions shifted toward substantially higher loss values compared with the original model on the forget set (1,784 Lollipop samples). This shift indicates a considerable reduction in predictive confidence and accuracy on the targeted samples following unlearning. Unlike the broader loss distribution observed with standard NegGrad, NegGrad+ exhibits a sharper and more concentrated distribution that closely aligns with the retrained model. This suggests that NegGrad+ produces more consistent loss responses and exhibits closer alignment with the predictive behavior of retraining on the forget set.

The similarity between the NegGrad+ and retrained loss distributions provides a descriptive indication that NegGrad+ captures certain behavioral characteristics of full retraining. However, this distributional alignment alone does not establish equivalence or demonstrate identical parameter-space modifications. When considered alongside the forgetting and retention performance, these observations suggest that NegGrad+ offers a more balanced unlearning behavior than standard NegGrad, while avoiding the computational overhead associated with retraining the model from scratch.

\subsubsection{Layerwise overall weight magnitude}

\label{sec:layer_wise_neggrad+}

\begin{figure*}[h]
    \centering
    \includegraphics[width=0.8\linewidth]{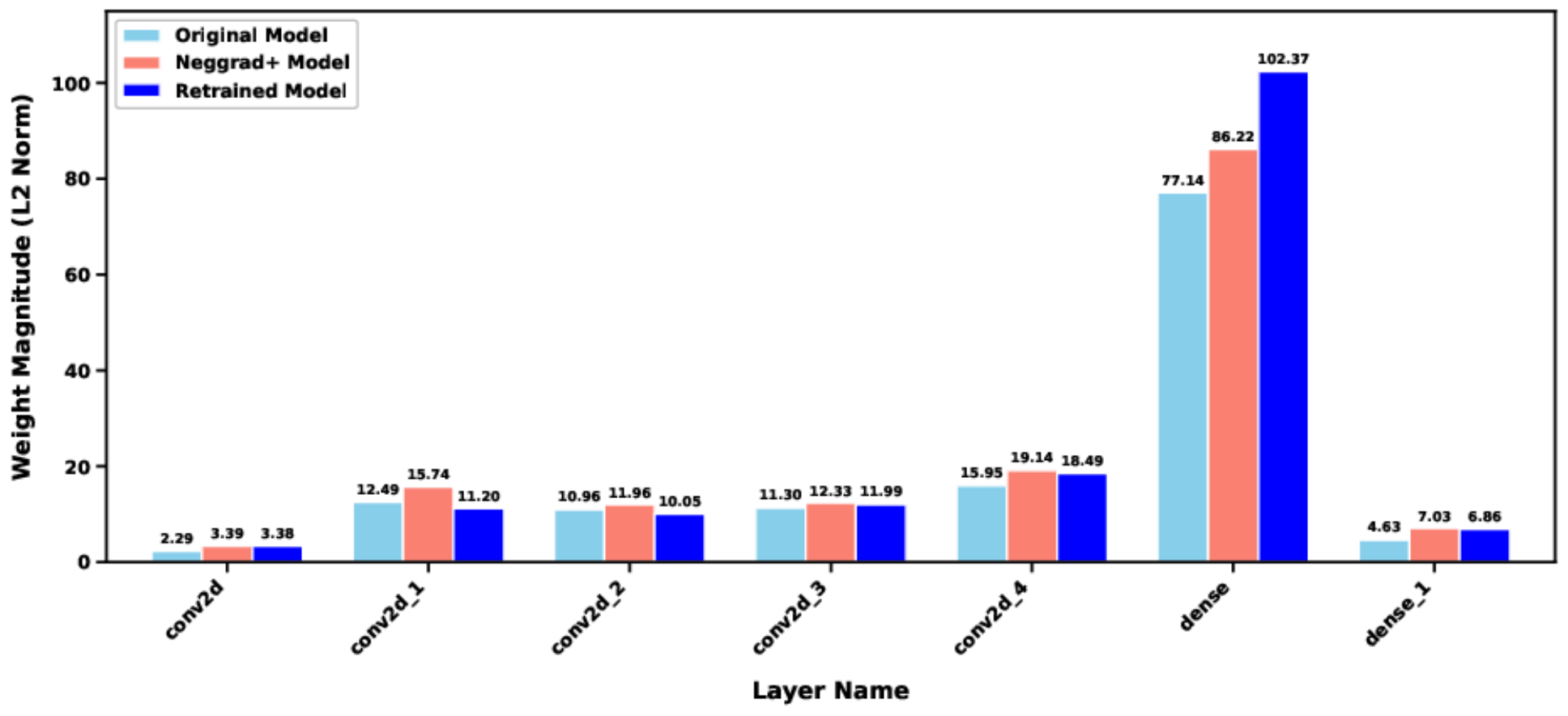}
    \caption{Layer-wise comparison of weight magnitudes (L2 norm) for the original model, NegGrad+ model, and retrained model. The figure illustrates the effect of the NegGrad+ unlearning process on different network layers by comparing the parameter magnitudes after applying NegGrad+ and full retraining.}
    \label{fig:layer-wise_neggrad+}
\end{figure*}

The layer-wise weight magnitude comparison illustrated in Figure~\ref{fig:layer-wise_neggrad+} demonstrates the effect of the NegGrad+ algorithm on the learned parameter distributions in comparison with the original and retrained models. Similar to the observations in the NegGrad approach, both the NegGrad+ and retrained models exhibit increased weight magnitudes across several layers, indicating that the unlearning process substantially modifies the parameter space of the network.

Among all layers, the dense layer exhibits the most prominent variation, with the weight magnitude increasing from 77.14 in the original model to 86.22 in the NegGrad+ model. The retrained model exhibits an even higher magnitude of 102.37, indicating a substantial change in the weight distribution following the retraining process. This suggests that the higher-level feature representations are considerably affected by both the forgetting and retraining processes. 

For the convolutional layers, the variations remain comparatively moderate, indicating that the low-level feature extraction layers preserve relative stability after unlearning. Interestingly, compared to the standard NegGrad approach, the layer-wise trends of the NegGrad+ and retrained models appear more closely aligned across most layers, particularly in the convolutional layers. This observation suggests that NegGrad+ modifies the parameter space in a more controlled and stable manner, enabling it to approximate the behavior of full retraining more effectively while still maintaining significantly lower computational overhead than retraining from scratch.

\subsection{Poisoned Data Removal using Gradient Ascent}
Next, we experimented with the NegGrad and NegGrad+ algorithms on noisy data formed by perturbing the most confident correctly classified training samples from each class, as discussed in section ~\ref{sec:high_conf_samples}. Specifically, samples were first filtered based on correct training predictions and ranked according to their prediction confidence. The top 10\% samples from each class were then selected for noise injection. Since the number of samples in each class is not always divisible by ten, the selection count was rounded upward using the ceiling operation, resulting in 784 selected samples from a total of $7,794$ correctly classified training samples (approximately $10.06\%$). The number of selected noisy samples from each class is presented in Table~\ref{tab:noise_proportion}.

\begin{table}[ht]
\centering
\scriptsize
\caption{Selection of Poisoned Samples from Correctly Classified Training Data}
\label{tab:noise_proportion}
\renewcommand{\arraystretch}{1.2}
\begin{tabular}{lccc}
\toprule
\textbf{Class} & \textbf{Total} &\textbf{Correct Samples} & \textbf{Top 10\% Selected for Poisoning} \\
\midrule
Gatak         & 729 & 727  & 73  \\
Kelihos\_ver1 & 286 & 281  & 29  \\
Kelihos\_ver3 & 2119 & 2116 & 212 \\
Lollipop      &  1784 & 1782 & 179 \\
Obfuscator.ACY & 884 & 871  & 88  \\
Ramnit         & 1110 & 1105 & 111 \\
Simda          & 31 & 30   & 3   \\
Tracur         & 541 & 540  & 54  \\
Vundo          & 342 & 342  & 35  \\
\midrule
\textbf{Total} & \textbf{7826}&\textbf{7794} & \textbf{784} \\
\bottomrule
\end{tabular}
\end{table}

\begin{figure*}
    \includegraphics[width=\linewidth]{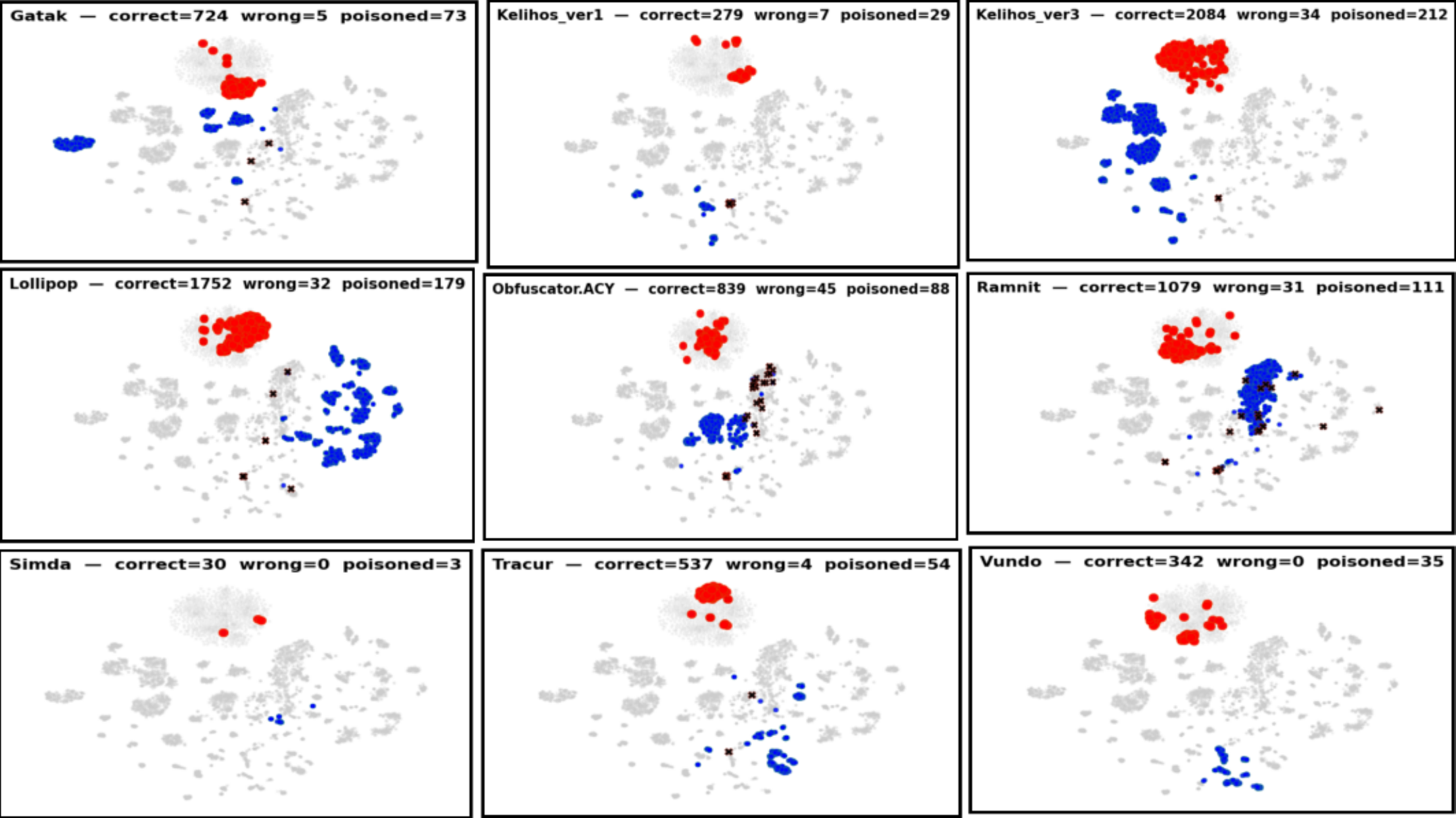}
    \label{fig:tsne_class}
    \caption{Class-wise t-SNE visualization of the learned feature representations. For each malware class, the samples are divided into three classes: correctly classified samples (blue dots), misclassified samples (red crosses), and noisy (poisoned) samples (red dots). The correctly classified samples refer to the samples that the model is able to learn well and hence are expected to create compact and dense clusters in the feature space. The incorrectly classified samples, on the other hand, usually lie on the boundaries or intersection region of different classes, which implies their uncertainty in the representation learned by the model. The poisoned samples are likely to lie away from the data manifold, thus making them dispersed or isolated from other clusters of samples.}
\end{figure*}

\subsubsection{Manifold Visualization}

t-SNE is employed to visualize the distribution of learned feature representations in a two-dimensional manifold. Since the features extracted by the deep learning model exist in a high-dimensional feature space, direct visualization is not feasible. Therefore, t-SNE is used as a dimensionality reduction technique that preserves local neighborhood relationships while projecting the data into two dimensions. For each of the ten malware classes, a separate t-SNE plot is generated to provide a detailed view of the class-specific feature manifold as illustrated in Figure~\ref{fig:tsne_class}. In each visualization, samples are categorized into three groups: correctly classified samples, misclassified samples, and noisy (poisoned) samples. The Samples belonging to the poisoned set were first labeled as noisy (poisoned), irrespective of their prediction outcome. The clean samples, instances with predicted labels matching the ground-truth labels, were categorized as correctly classified, while the remaining samples were categorized as misclassified.

The t-SNE visualizations provide a two-dimensional representation of the learned feature space and reveal differences between correctly classified and poisoned samples. Correctly classified samples tend to form compact and well-separated clusters in the projected feature space, suggesting that the model has learned consistent representations for different malware classes. Poisoned samples are frequently observed in regions separated from the dominant clusters of clean samples or appear as isolated points in the projection. These observations indicate that poisoned samples exhibit feature representations that differ from those learned from clean data. The observed separation between clean and poisoned samples highlights the potential of feature-space visualization for analysing poisoning effects. UMAP visualizations of the corresponding feature representations, presented in Figure~\ref{fig:umap_class} in Section ~\ref{app1}, further provide a complementary visualization of the feature organization.

\subsubsection{Unlearning via NegGrad}
\label{Unlearning via NegGrad}
To evaluate the effectiveness of machine unlearning in removing the influence of poisoned data, the NegGrad unlearning approach was applied to the identified noisy samples. NegGrad performs unlearning by maximizing the loss associated with the forget set, thereby driving the model parameters away from representations learned from the poisoned instances. The objective is to reduce the model's reliance on these samples while preserving its performance on the remaining clean data.

\begin{figure*}
    \centering
    \includegraphics[width=\linewidth]{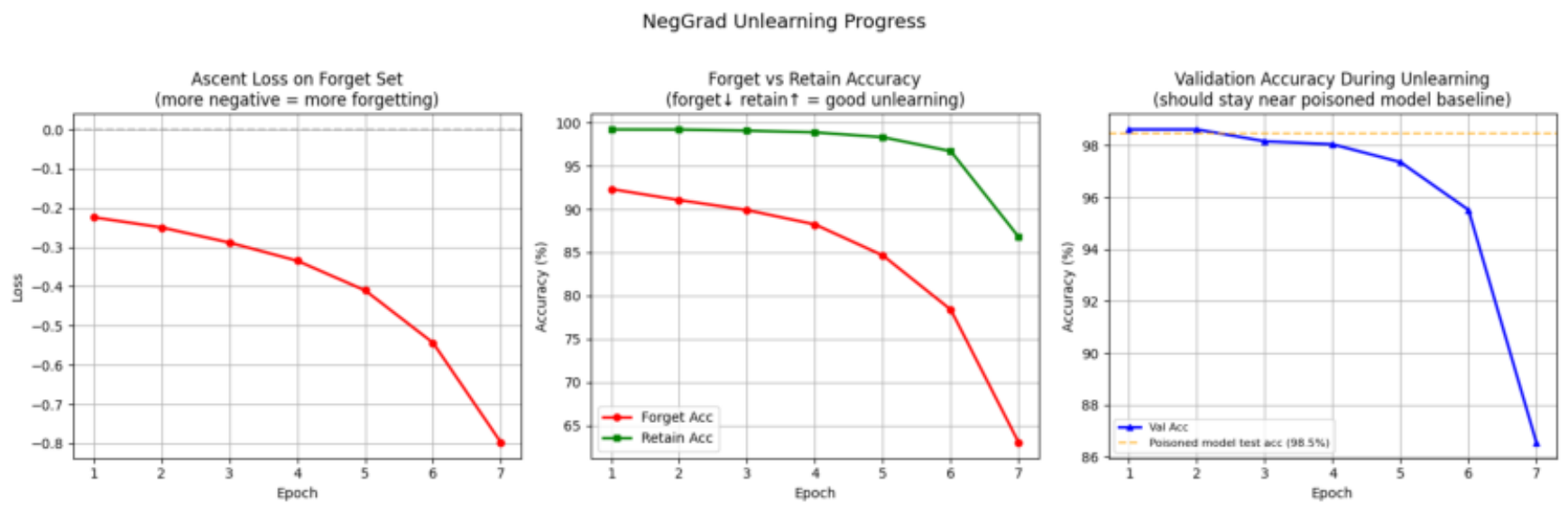}
    \caption{NegGrad unlearning progress over 14 epochs. (Left) Ascent loss of poisoned samples during the unlearning process. (Center) Accuracies on the forget and retain sets during the unlearning process. (Right) Accuracy on the validation set during unlearning, compared to the baseline accuracy of the poisoned model (98.5\% indicated by the dashed horizontal line). In the early stages, the accuracy is very close to the baseline, but as the unlearning process continues, the accuracy drops substantially, finally ending up at around 49\%. Overall, the three figures illustrate the natural forgetting vs retention trade-off of the NegGrad unlearning process.}
    \label{fig:neggrad_metric}
\end{figure*}

The experimental results show that the poisoned samples are well removed from the experimental results of NegGrad. The accuracy of the forget set drops significantly from 97.44\% before unlearning to 10.10\% after unlearning, suggesting that the model's recognition or correct classification ability is reduced significantly. The significant decrease represents a very successful erasure of information from the model. All the three graphs in Figure~\ref{fig:neggrad_metric} describe the trade-off between forgetting effectiveness and the utility of the model during the NegGrad unlearning process. The ascent loss on the forget set continues to get more negative as the training progresses, meaning that the model is indeed converging away from the representations of the poisoned samples. Consequently, the forget accuracy drops significantly between about 97\% and  10\%, indicating successful forget of the targeted information. Nevertheless, there is a significant drop in the accuracy of retention and validation accuracy. The model loses its ability to recognize poisoned data while the accuracy of the retained clean data also noticeably falls, from $98.44\%$ to $68.35\%$. The validation accuracy is similar, but falls far below the baseline of the poisoned model. The results indicate that NegGrad is able to forget well by making aggressive updates to the model parameters, although it comes at the expense of discarding useful information it has acquired from clean samples. Consequently, the method exhibits a pronounced forgetting-retention trade-off, highlighting the need for more selective unlearning approaches that can effectively remove poisoned information while preserving overall model utility. 

Nevertheless, it must be noted that the obtained outcomes point to a considerable decline in the efficiency of the model as well. The retained accuracy decreases from $99.49\%$ to $68.90\%$, implying that the process of unlearning not only influences the specific poisoned samples but also impacts the useful information gained from the clean dataset. This result is to be expected because NegGrad modifies the parameters of the model in a manner contrary to the learned representations.

These findings highlight an important limitation of the NegGrad approach. Although it achieves strong forgetting performance, it does not maintain an effective balance between forgetting and retention. The severe reduction in retain accuracy indicates that the method suffers from substantial collateral damage to the model's general knowledge. Consequently, while NegGrad serves as an effective baseline for machine unlearning, more advanced approaches are required to selectively remove poisoned information while preserving the utility and predictive capability of the model on clean data.
\begin{figure}
\centering
    \includegraphics[width=0.7\linewidth]{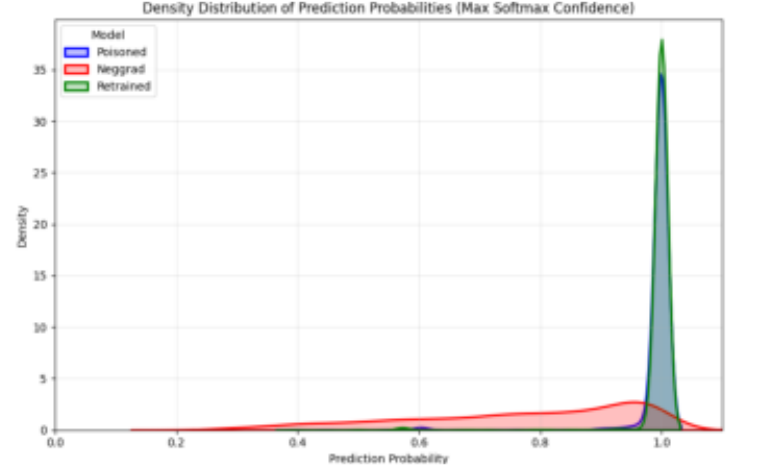}
    \caption{Density distribution of the maximum softmax prediction probabilities for the Poisoned, NegGrad, and Retrained models, evaluated on the clean test set (2,174 samples). All three models exhibit a high concentration of prediction probabilities near 1.0, while the NegGrad model shows a comparatively broader distribution and lower peak density than the Retrained model.}
    \label{fig:density_prob_neggrad}
\end{figure}
\subsubsection{Comparison between NegGrad and Retraining of poisoned model}
\label{sec:density_pred_prob}

In this section, we discuss the effectiveness of the performance of NegGrad by comparing it with that of the retrained model after removing poisoned samples. To ensure a fair assessment of the models' predictive behavior and utility, all evaluations are performed using the same clean test set, which contains no poisoned samples and is excluded from the training and unlearning processes.\\
\textbf{Density of prediction probability:}
The density distribution of the maximum softmax prediction probabilities, shown in Figure~\ref{fig:density_prob_neggrad}, illustrates the confidence behavior of the Poisoned, NegGrad, and Retrained models. The Poisoned model exhibits a sharp density peak close to a prediction probability of 1.0, indicating that most samples are classified with very high confidence. A small secondary spread is observed around lower confidence values, suggesting that a limited number of samples receive comparatively less confident predictions.

In contrast, the NegGrad model demonstrates a substantially broader probability distribution, extending from low confidence values to nearly 1.0. Although a noticeable peak remains near 1.0, the wider spread indicates that prediction confidence becomes more variable after the unlearning process. This suggests that NegGrad reduces the model's certainty for a larger portion of the samples while still maintaining high confidence for many correctly classified instances.

The Retrained model exhibits the narrowest and highest density peak around a prediction probability of 1.0, with minimal dispersion across lower confidence values. This indicates that retraining restores a highly consistent confidence distribution, where the majority of predictions are made with near-maximal certainty.

Overall, the density distributions indicate that while both the Poisoned and Retrained models produce highly confident predictions concentrated near 1.0, the Retrained model achieves the most compact confidence distribution. In comparison, the broader distribution observed for the NegGrad model suggests that approximate unlearning introduces greater variability in prediction confidence. Nevertheless, the presence of a dominant peak near 1.0 demonstrates that NegGrad largely preserves high-confidence predictions while selectively modifying the model to remove the influence of poisoned samples.

\begin{figure}
    \centering
    \includegraphics[width=0.7\linewidth]{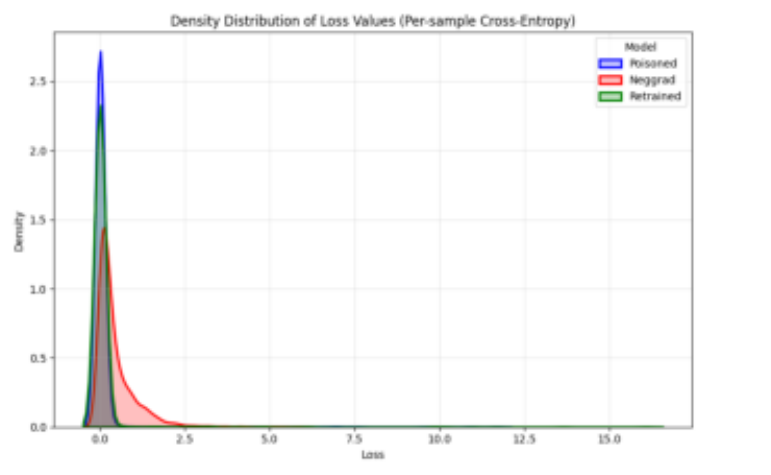}
    \caption{Density distribution of per-sample cross-entropy loss values for the Poisoned, NegGrad, and Retrained models, evaluated on the clean test set (2,174 samples). The Poisoned and Retrained models exhibit sharp peaks with loss values concentrated near zero, whereas the NegGrad model shows a broader loss distribution with an extended right tail, indicating greater variability in per-sample loss values.}
    \label{fig:density_loss_neggrad_poisoned}
\end{figure}

\textbf{Density of loss:}
The density distribution of the per-sample cross-entropy loss values, shown in Figure~\ref{fig:density_loss_neggrad_poisoned}, illustrates the loss characteristics of the Poisoned, NegGrad, and Retrained models. The Poisoned model exhibits a sharp density peak very close to a loss value of 0, indicating that the majority of samples are classified with high confidence and therefore incur very low cross-entropy loss. The Retrained model demonstrates a similar behavior, with a narrow distribution concentrated around the zero-loss region, suggesting that most samples also produce low loss values after retraining.

In contrast, the NegGrad model displays a broader loss distribution. Although the highest density remains concentrated near zero, the distribution extends over a wider range and exhibits a longer right tail toward higher loss values. This indicates that, following the unlearning process, a subset of samples attains larger cross-entropy loss values compared to the Poisoned and Retrained models. The lower and wider peak of the NegGrad distribution also reflects greater variability in the per-sample loss values.

Overall, the density distributions show that the Poisoned and Retrained models have highly concentrated loss values near zero, whereas the NegGrad model exhibits a broader distribution with increased dispersion toward higher loss values. These observations indicate that the loss distribution of the NegGrad model differs from that of the Retrained model, suggesting that the approximate unlearning process alters the distribution of per-sample loss values relative to complete retraining.

\begin{figure*}[h]
    \centering
    \includegraphics[width=0.7\linewidth]{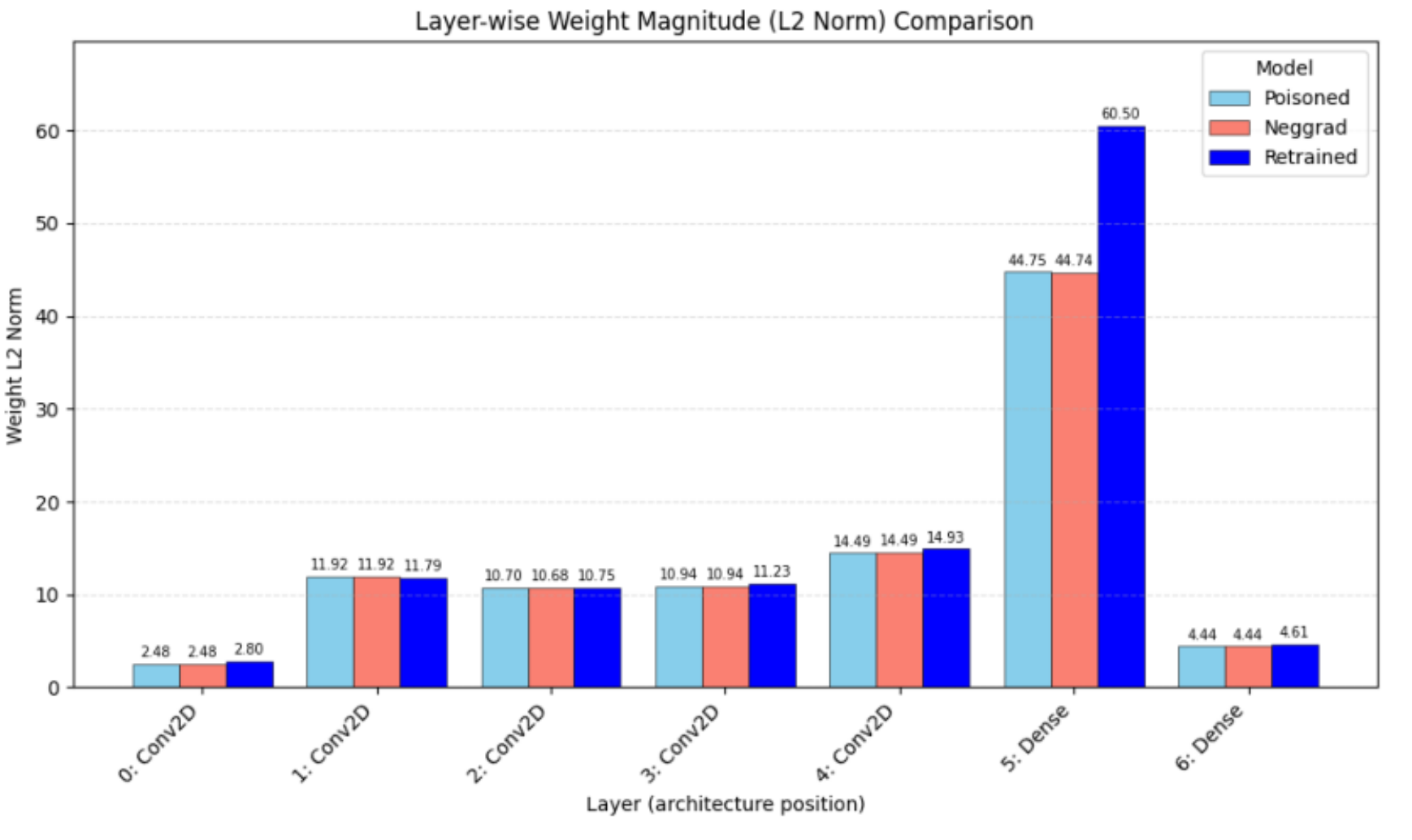}
    \caption{Layer-wise comparison of weight magnitudes (L2 norm) for the Poisoned, NegGrad, and Retrained models. The comparison shows that NegGrad maintains weight magnitudes close to the Poisoned model across most convolutional layers, while the Retrained model exhibits a more noticeable change, particularly in the Dense layer.}
    \label{fig:layer-wise_neggrad_poisoned}
\end{figure*}

\textbf{Layerwise weight magnitude}: The layer-wise weight magnitude comparison illustrated in Figure~\ref{fig:layer-wise_neggrad_poisoned} presents the changes in the overall parameter magnitudes of the Poisoned, NegGrad, and Retrained models. The weight magnitude is measured using the L2 norm of the parameters at each layer. The figure indicates that the convolutional layers exhibit very small differences among the three models, whereas a more noticeable variation is observed in the first Dense layer.

For the initial convolutional layer (0. Conv2D), the L2 norms of the Poisoned, NegGrad, and Retrained models are 2.48, 2.48, and 2.80, respectively. The second convolutional layer (1. Conv2D) exhibits values of 11.92, 11.92, and 11.79. Similarly, the third convolutional layer (2. Conv2D) shows values of 10.70, 10.68, and 10.75, while the fourth convolutional layer (3. Conv2D) has values of 10.94, 10.94, and 11.23. These closely aligned values indicate that the convolutional-layer weight magnitudes remain largely stable across all three models, with NegGrad preserving values almost identical to those of the Poisoned model.

A similar pattern is observed in the fifth convolutional layer (4. Conv2D), where the Poisoned and NegGrad models both exhibit an L2 norm of 14.49, while the Retrained model shows a slightly higher value of 14.93. This further demonstrates that the unlearning operation does not introduce substantial changes in the overall magnitude of the convolutional-layer parameters.

A more significant difference is observed in the first Dense layer (5. Dense). The Poisoned and NegGrad models exhibit almost identical weight magnitudes of 44.75 and 44.74, respectively. In contrast, the Retrained model has a considerably higher L2 norm of 60.50. This represents the most prominent variation among the layers, suggesting that full retraining results in more substantial changes to the parameter magnitudes of the higher-level representation layer compared with NegGrad. The final Dense layer (6. Dense), however, exhibits relatively similar values of 4.44, 4.44, and 4.61 for the Poisoned, NegGrad, and Retrained models, respectively.

Overall, the layer-wise comparison demonstrates that the NegGrad model maintains weight magnitudes almost identical to those of the Poisoned model across all layers, whereas the Retrained model exhibits a more noticeable increase in the first Dense layer. This suggests that NegGrad performs the unlearning operation without substantially altering the overall magnitude of the model parameters, while full retraining leads to more pronounced changes in certain layers. However, the similarity in L2 norms between the Poisoned and NegGrad models does not necessarily imply that their parameters or learned representations are identical, as changes in model behaviour can occur without significant variations in overall parameter magnitudes.
\subsubsection{Explainability analysis of NegGrad}
\label{explainability of NegGrad}
\begin{figure}
    \centering
    \includegraphics[width=0.8\linewidth]{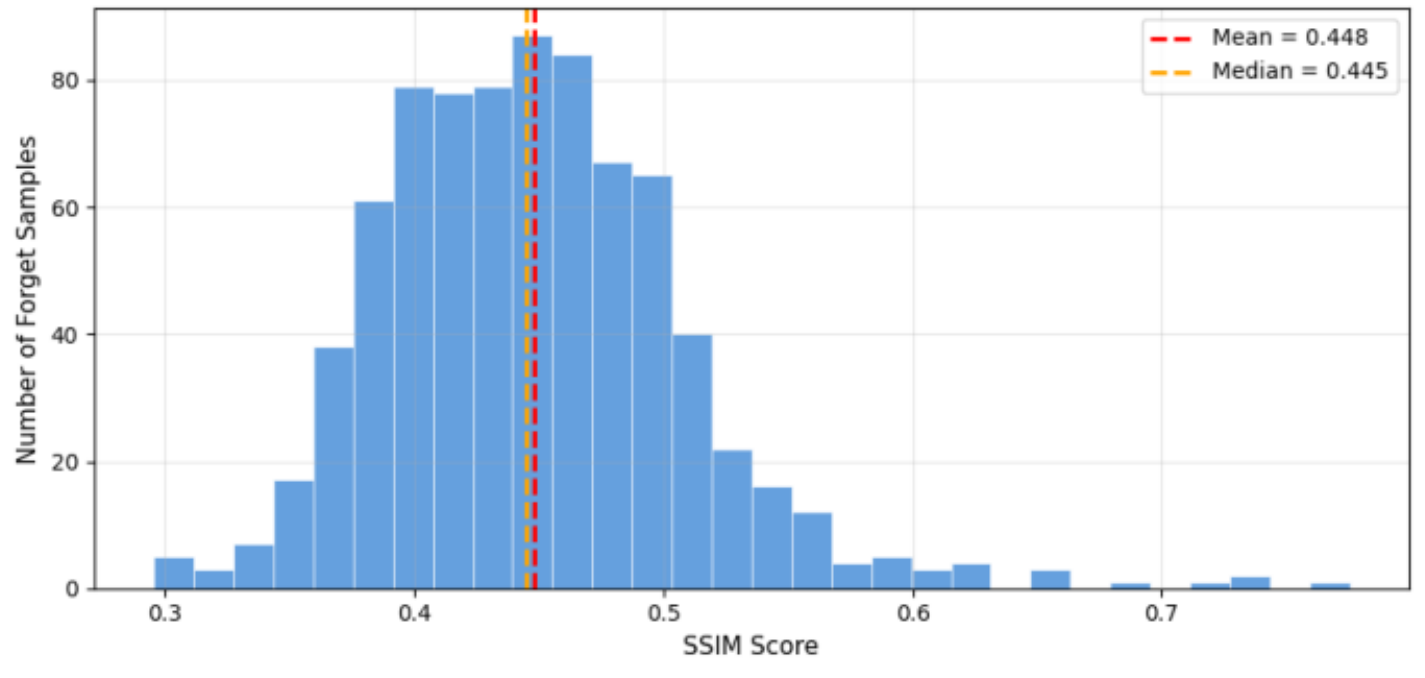}
    \caption{Distribution of Structural Similarity Index (SSIM) scores between the CAMs before and after NegGrad unlearning. Lower SSIM values indicate greater changes in the model's attention patterns.}
    \label{fig:ssim_neggrad}
\end{figure}

To explore the explainability of the NegGrad method, we analysed the Class Activation Maps (CAMs) before and after unlearning. CAM was employed by extracting the activation maps from the last convolutional layer of the model. For each forget-set sample, the same poisoned malware image was provided as input to both the poisoned and unlearned models. The activation maps were generated with respect to the predicted class of each model by projecting the predicted-class weights through the fully connected layers to obtain the contribution of the convolutional feature maps. The resulting CAMs were resized to the original input image resolution and normalized to the range [0,1] after ReLU activation. Structural similarity between the CAMs before and after unlearning was quantified using the Structural Similarity Index Measure (SSIM). We further quantified the structural similarity using the Structural Similarity Index Measure (SSIM). The SSIM distribution shown in Figure~\ref{fig:ssim_neggrad} indicates that most forget samples have relatively low similarity scores, with a mean SSIM of 0.448 and a median of 0.445. The majority of samples are concentrated between approximately 0.38 and 0.50, while only a few exhibit higher similarity values. These results suggest that the internal attention patterns of the model undergo substantial changes following unlearning.

\begin{figure*}[t]
    \centering
        \includegraphics[width=0.85\linewidth]{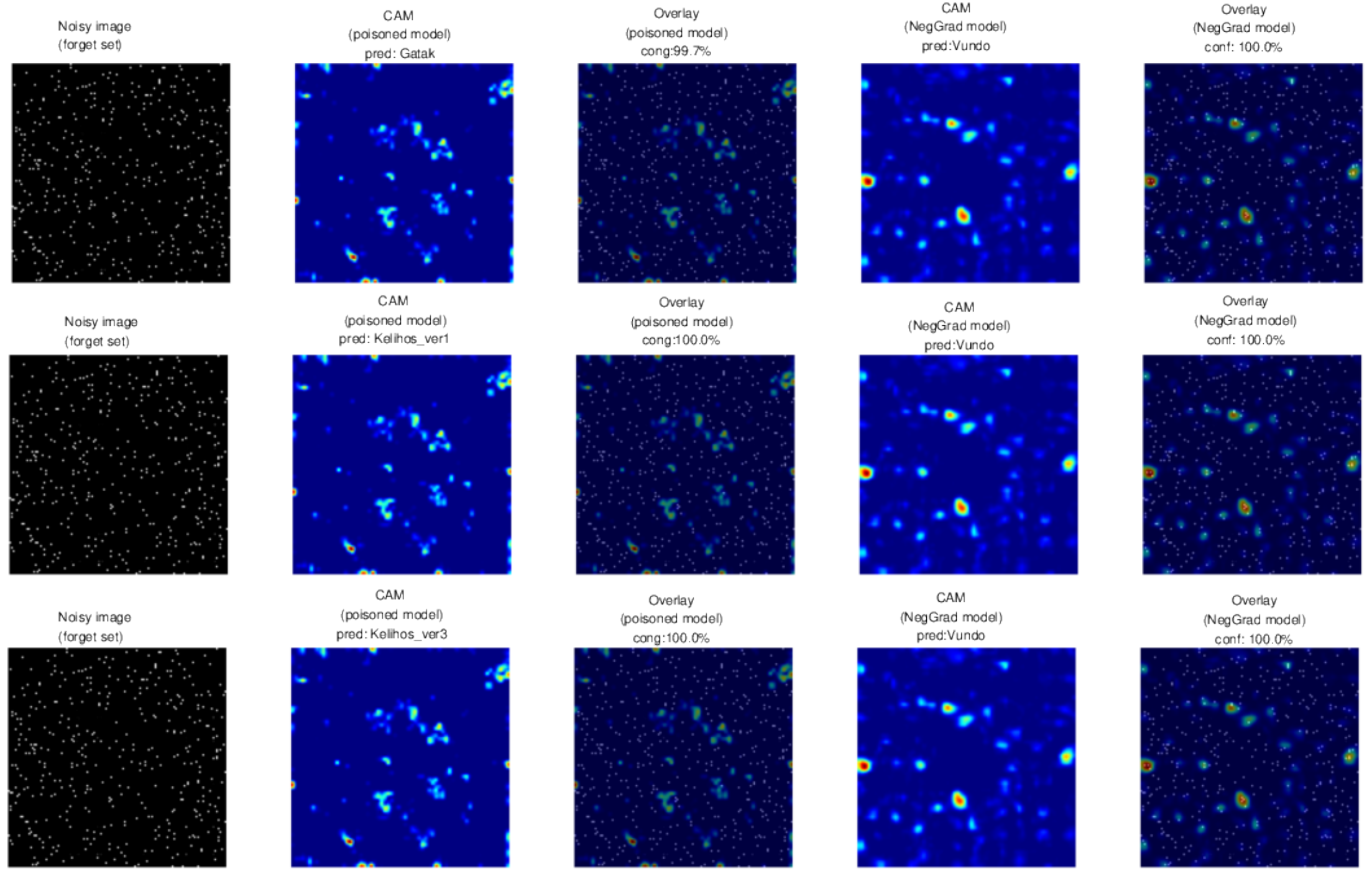} \\
    \caption{Class Activation Maps (CAM) before and after applying the NegGrad. Before unlearning, the activations are concentrated over discriminative regions associated with the poisoned samples. After unlearning, this focus is disrupted, with activations becoming more diffuse and shifting away from these regions, indicating that the model no longer relies on the patterns previously associated with the forgotten class. This is evidence that unlearning changes the internal representations in the model and not just the output predictions.}
    \label{fig:cam_neggrad}
\end{figure*}

The CAM visualizations of samples belonging to three classes (Gatak, Kelihos\_ver1 and Kelihos\_ver3) presented in Figure~\ref{fig:cam_neggrad} further illustrate the effect of unlearning. In the poisoned model, the activation maps exhibit well-defined and localized high-response regions corresponding to the learned representations of the forget samples. After applying NegGrad unlearning, these activation patterns change considerably, with many of the previously highlighted regions becoming weaker, disappearing entirely, or shifting to different locations within the image. Consequently, the overlap between the attention maps before and after unlearning is significantly reduced. Since the CAMs were generated for the predicted class of each model, some samples exhibit different prediction labels before and after unlearning. The CAM visualizations of samples belonging to the remaining classes are included in Appendix (Section~\ref{app1}) in Figure~\ref{fig:cam_balance_neggrad}. 

The consistency between the qualitative CAM analysis and the quantitative SSIM measurements suggests that NegGrad effectively alters the model representations associated with the forget samples. Rather than merely reducing the prediction confidence, NegGrad modifies the regions that contribute to the model's predictions. Although some changes in the CAMs may also be influenced by changes in the predicted class after unlearning, the consistently low SSIM values across the forget set indicate substantial changes in the model's activation patterns. These observations provide qualitative evidence that the information associated with the forgotten samples is significantly reduced, thereby supporting the effectiveness of the proposed unlearning approach.

\subsubsection{Unlearning via NegGrad+}
\label{Unlearning via NegGrad+}
To address the limitations observed in NegGrad, the NegGrad+ unlearning approach was applied to the identified poisoned samples. NegGrad+ extends the original NegGrad framework by incorporating mechanisms that improve knowledge retention while maintaining effective forgetting. The objective is to selectively remove the influence of poisoned data from the model while minimizing disruption to the representations learned from clean samples.

The experimental results demonstrate that NegGrad+ successfully removes the influence of the poisoned samples. Similar to NegGrad, the forget accuracy decreases sharply from 97.44\% before unlearning to 7.93\% after unlearning, indicating that the model effectively loses its ability to recognize samples belonging to the forget set. Furthermore, the forget macro F1-score decreases from 0.9865 to 0.0652, confirming that the targeted poisoned information has been substantially erased from the model's learned representations.

Unlike NegGrad, however, NegGrad+ preserves a significantly larger portion of the useful knowledge learned from the retain set. The retain accuracy after unlearning reaches 87.65\%, compared to only 68.90\% achieved by NegGrad. A similar trend is observed in the overall test performance, where the test accuracy improves from 68.35\% under NegGrad to 87.99\% with NegGrad+. The corresponding macro and weighted F1-scores also increase considerably, reaching 0.6314 and 0.7960, respectively. These improvements indicate that NegGrad+ is more effective at maintaining discriminative features associated with clean samples while still removing the influence of poisoned data.

\begin{figure*}
    \centering
    \includegraphics[width=\linewidth]{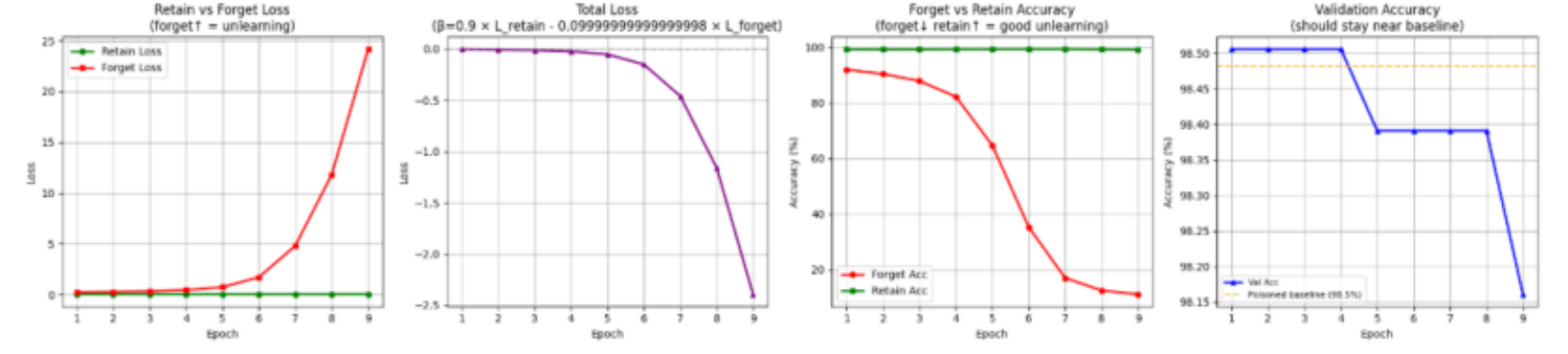}
    \caption{NegGrad+ unlearning progress over 9 epochs. (Left) Retain loss and forget loss during the unlearning process, showing a progressive increase in forget loss while retain loss remains nearly constant. (Center-left) Total loss, calculated as a weighted combination of retain and forget losses, showing a gradual decrease as unlearning progresses. (Center-right) Forget and retain accuracies during unlearning, where forget-set accuracy decreases to approximately 11\%, while retain-set accuracy remains stable at around 99\%. (Right) Validation accuracy during unlearning compared with the poisoned model baseline accuracy of 98.5\% (orange dashed line), showing that validation accuracy remains close to the baseline with only a slight decline, reaching approximately 98.16\% in the final epoch.}
    \label{fig:neggradplus_metric}
\end{figure*}

The training dynamics shown in Figure~\ref{fig:neggradplus_metric} further demonstrate the improved forgetting-retention balance achieved by NegGrad+. During the initial epochs, both retain accuracy and validation accuracy remain close to their poisoned-model baselines, indicating minimal disruption to the model's learned knowledge. As unlearning progresses, the forget loss increases rapidly while the retain loss remains relatively stable, suggesting that the optimization process increasingly focuses on removing information associated with the poisoned samples. Correspondingly, the forget accuracy exhibits a sharp decline from approximately 97.44\% to 7.93\%, confirming successful forgetting of the targeted samples. In contrast, the retain accuracy decreases more gradually, stabilizing at approximately 87.65\%, which is substantially higher than the value observed with NegGrad. The validation accuracy follows a similar trend, remaining near the baseline for the first several epochs before gradually decreasing and ultimately converging to approximately 88.59\%. These observations indicate that NegGrad+ is able to selectively suppress the influence of poisoned samples while preserving a significant portion of the useful knowledge learned from clean data. Although some reduction in model utility is inevitable as unlearning intensifies, the degradation is considerably less severe than that observed with NegGrad, demonstrating the improved selectivity and robustness of the NegGrad+ optimization strategy.

Overall, the results demonstrate that NegGrad+ achieves an improved trade-off between forgetting effectiveness and model utility. While maintaining the same level of forgetting as NegGrad, it preserves significantly higher retain accuracy and overall predictive performance. These findings indicate that NegGrad+ provides a more robust and practical machine unlearning strategy for visual malware analysis, particularly in adversarial settings where poisoned samples must be removed without severely compromising the model's ability to classify clean malware instances.

\begin{figure*}
        \includegraphics[width=0.85\linewidth]{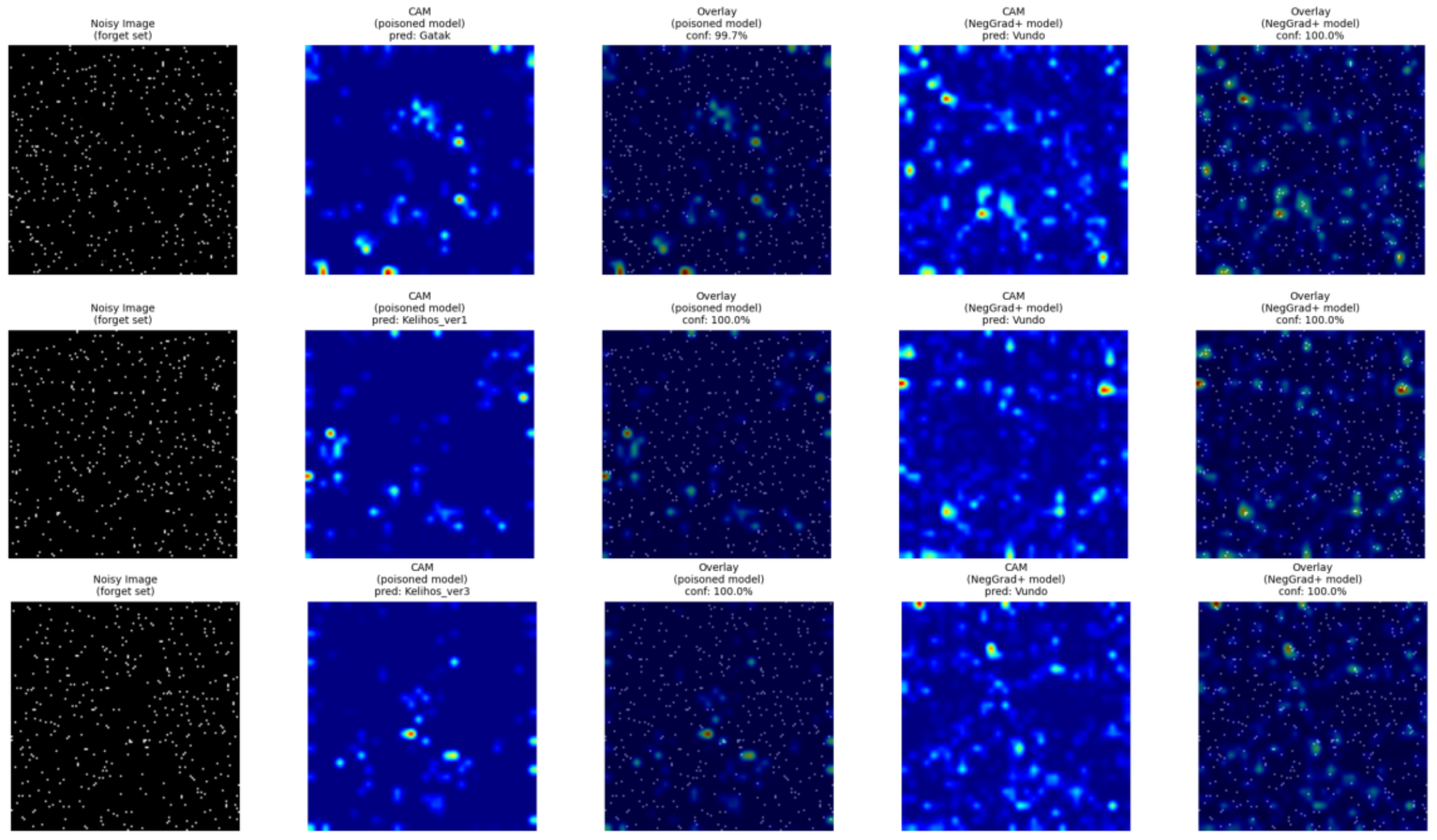} 
    \caption{Class Activation Maps (CAM) before and after applying the NegGrad+. Prior to unlearning, the activations are concentrated over discriminative regions associated with the poisoned samples. After unlearning, this focus is disrupted, with activations becoming more diffuse and shifting away from these regions, indicating that the model no longer relies on the patterns previously associated with the corrupted forget samples. This shift confirms that unlearning alters the model's internal representations, not just its output predictions.}
    \label{fig:cam_neggrad_plus}
\end{figure*}

\subsubsection{Comparison between NegGrad+ and Retraining of poisoned model}
In this section, we compare the performance of the NegGrad+ approach with the retrained model after removing the poisoned samples. To ensure a fair assessment of the models' predictive behavior and utility, all evaluations are performed using the same clean test set, which contains no poisoned samples and is excluded from the training and unlearning processes. \\
\textbf{Density of prediction probability: }The density distribution of the maximum softmax prediction probabilities shown in Figure~\ref{fig:density_pred_neggrad+} illustrates the confidence distribution of the Poisoned, NegGrad+, and Retrained models. All three models exhibit a strong concentration of prediction probabilities close to 1.0, indicating that they generally produce high-confidence predictions. Among them, the Retrained model exhibits the sharpest peak, with the highest density of approximately 38, followed by the Poisoned model with a peak density of approximately 35.

\begin{figure}
    \centering
    \includegraphics[width=0.8\linewidth]{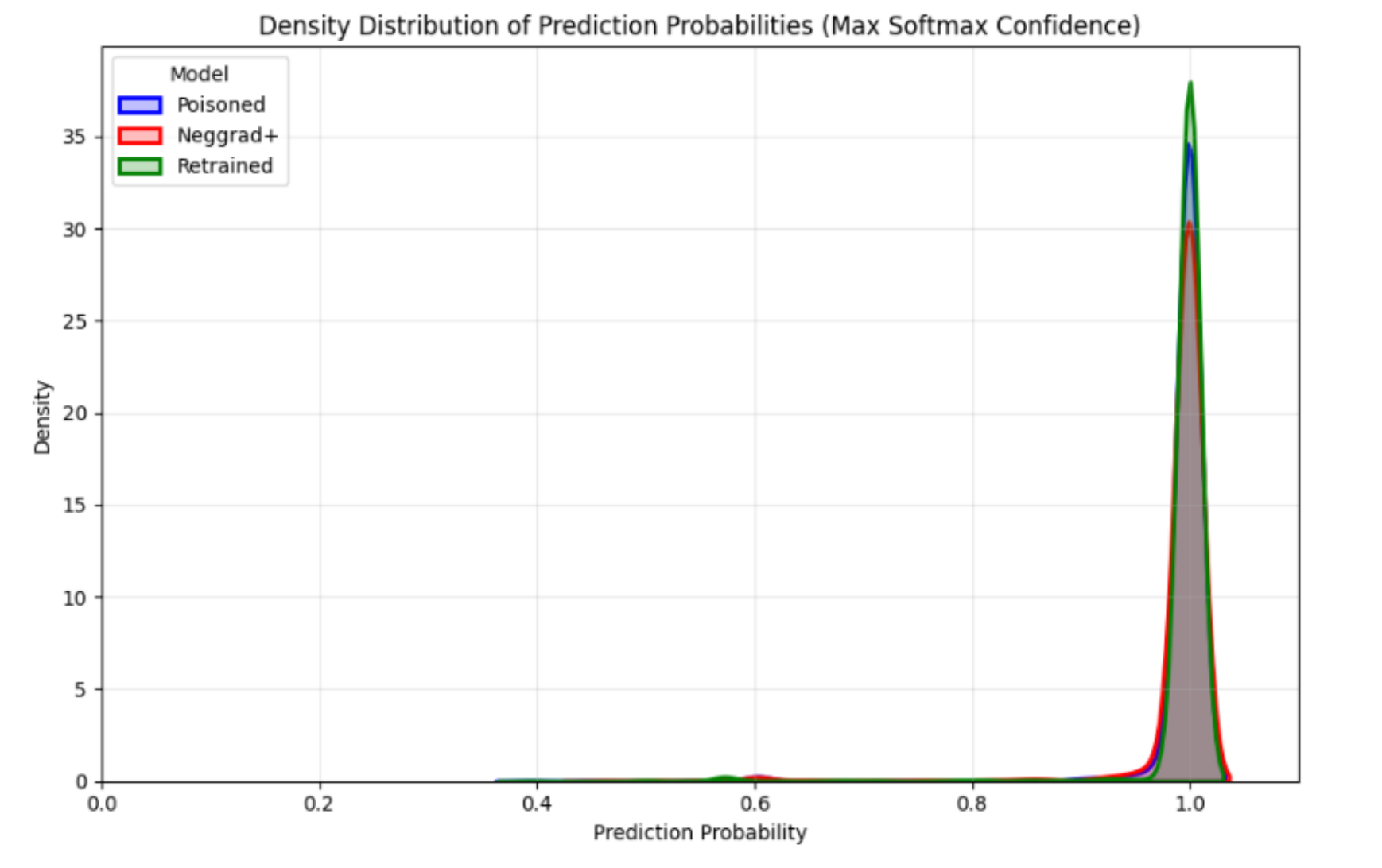}
    \caption{Density distribution of the maximum softmax prediction probabilities for the Poisoned, NegGrad+, and Retrained models, evaluated on the clean test set (2,174 samples). All three models exhibit a high concentration of prediction probabilities near 1.0, with the Retrained model showing the sharpest peak, followed by the Poisoned model. The NegGrad+ model exhibits a comparatively broader distribution and a lower peak density, indicating some variation in prediction confidence after unlearning.}
    \label{fig:density_pred_neggrad+}
\end{figure}

The NegGrad+ model also exhibits a prominent concentration around a prediction probability of 1.0; however, its peak is comparatively lower, at approximately 30. Its distribution is slightly broader than those of the Poisoned and Retrained models, with a more noticeable spread towards lower prediction probabilities. Small variations are also visible in the lower-probability regions, particularly around 0.6 and 0.85, although the majority of predictions remain concentrated near 1.0.

The Retrained model demonstrates the most concentrated confidence distribution, suggesting greater consistency in its prediction probabilities. The Poisoned model also maintains a highly concentrated distribution, with a slightly lower peak than the Retrained model. In comparison, the broader distribution of NegGrad+ indicates some variation in prediction confidence following the unlearning process.

Overall, the density distributions demonstrate that NegGrad+ retains a substantial concentration of high-confidence predictions, although its confidence distribution does not completely match that of the Retrained model. The differences in peak density and distribution spread suggest that the unlearning operation introduces some changes in prediction confidence while maintaining the overall tendency towards high-confidence predictions.

\begin{figure}
    \centering
    \includegraphics[width=0.8\linewidth]{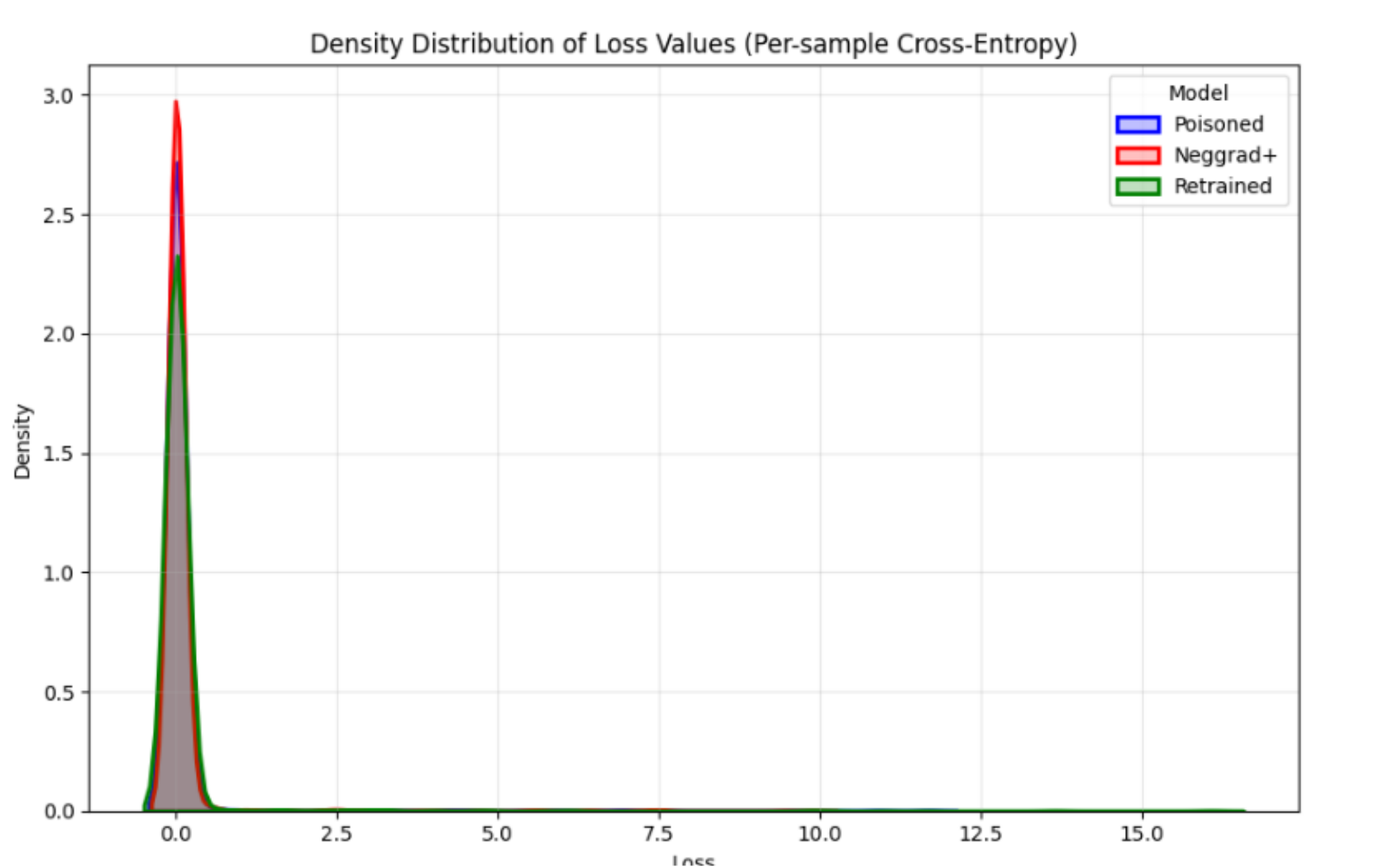}
    \caption{ Density distribution of per-sample cross-entropy loss values for the Poisoned, NegGrad+, and Retrained models, evaluated on the clean test set (2,174 samples). All three models exhibit a sharp concentration of loss values around zero, followed by a long tail towards higher loss values. NegGrad+ shows the highest peak density, while the Retrained model exhibits a comparatively broader distribution.}
    \label{fig:density_loss_neggrad+_poisoned}
\end{figure}

 The quantitative performance comparison presented in Table~\ref{tab:performance_comparison_neggrad} includes test accuracy, test macro F1-score, forget-set accuracy, and forget-set macro F1-score for the Poisoned, NegGrad, and NegGrad+ models, along with the test performance of the Retrained model. The results provide a comparison of the predictive performance and forgetting effectiveness of the unlearning approaches against the original poisoned and fully retrained models. Although the Retrained model achieves higher test performance, it requires complete model retraining, which involves additional computational time and resources. In contrast, NegGrad+ performs unlearning through updates to the existing model, offering a potentially more computationally efficient alternative to full retraining.
\begin{table*}[t]
    \centering
    \caption{Performance comparison of the Poisoned, NegGrad, NegGrad+, and Retrained models on the test and forget sets.}
    \label{tab:performance_comparison_neggrad}
    \renewcommand{\arraystretch}{1.2}
    \setlength{\tabcolsep}{8pt}
    \begin{tabular}{lcccc}
        \hline
        \textbf{Model} & \textbf{Test Accuracy (\%)} & \textbf{Test Macro F1 } & \textbf{Forget Accuracy (\%)} & \textbf{Forget Macro F1 } \\
        \hline
        Poisoned  & 98.44\% & 0.9755 & 97.44\% & 0.9865 \\
        NegGrad   & 68.35\% & 0.6314 & 10.10\% & 0.0868 \\
        NegGrad+  & 87.99\% & 0.7960 & 7.93\% & 0.652 \\
        Retrained & 98.44\% & 0.9750 & -- & -- \\
        \hline
    \end{tabular}
\end{table*}
\textbf{Density of loss: }The density distribution of the per-sample cross-entropy loss values shown in Figure~\ref{fig:density_loss_neggrad+_poisoned} illustrates the loss behavior of the Poisoned, NegGrad+, and Retrained models. All three models exhibit a sharp concentration of loss values around zero, indicating that a large proportion of the samples are associated with relatively low cross-entropy loss. Among the three models, NegGrad+ exhibits the highest and sharpest peak, with a density of approximately 3.0, followed by the Poisoned model with a peak density of approximately 2.7. The Retrained model exhibits a comparatively lower and broader peak, with a maximum density of approximately 2.3.

Although the distributions are highly concentrated around zero, all three models exhibit a long tail extending towards higher loss values. This indicates that a relatively small proportion of samples are associated with considerably higher cross-entropy losses. The distributions overlap substantially in the low-loss region, suggesting that the overall loss behavior of the three models remains broadly similar for the majority of samples.

Compared with the Poisoned and Retrained models, NegGrad+ exhibits a more sharply concentrated distribution around zero, indicating a higher density of samples within the low-loss region. However, the presence of the extended tail suggests that some samples continue to exhibit higher loss values following the unlearning operation.

Overall, the loss distributions demonstrate that NegGrad+ maintains a strong concentration of low-loss samples while exhibiting some variation in the loss behavior across individual samples. Although its distribution differs slightly from those of the Poisoned and Retrained models in terms of peak density and spread, the substantial overlap indicates similarities in their overall per-sample loss distributions

\begin{figure*}[h]
    \centering
    \includegraphics[width=\linewidth]{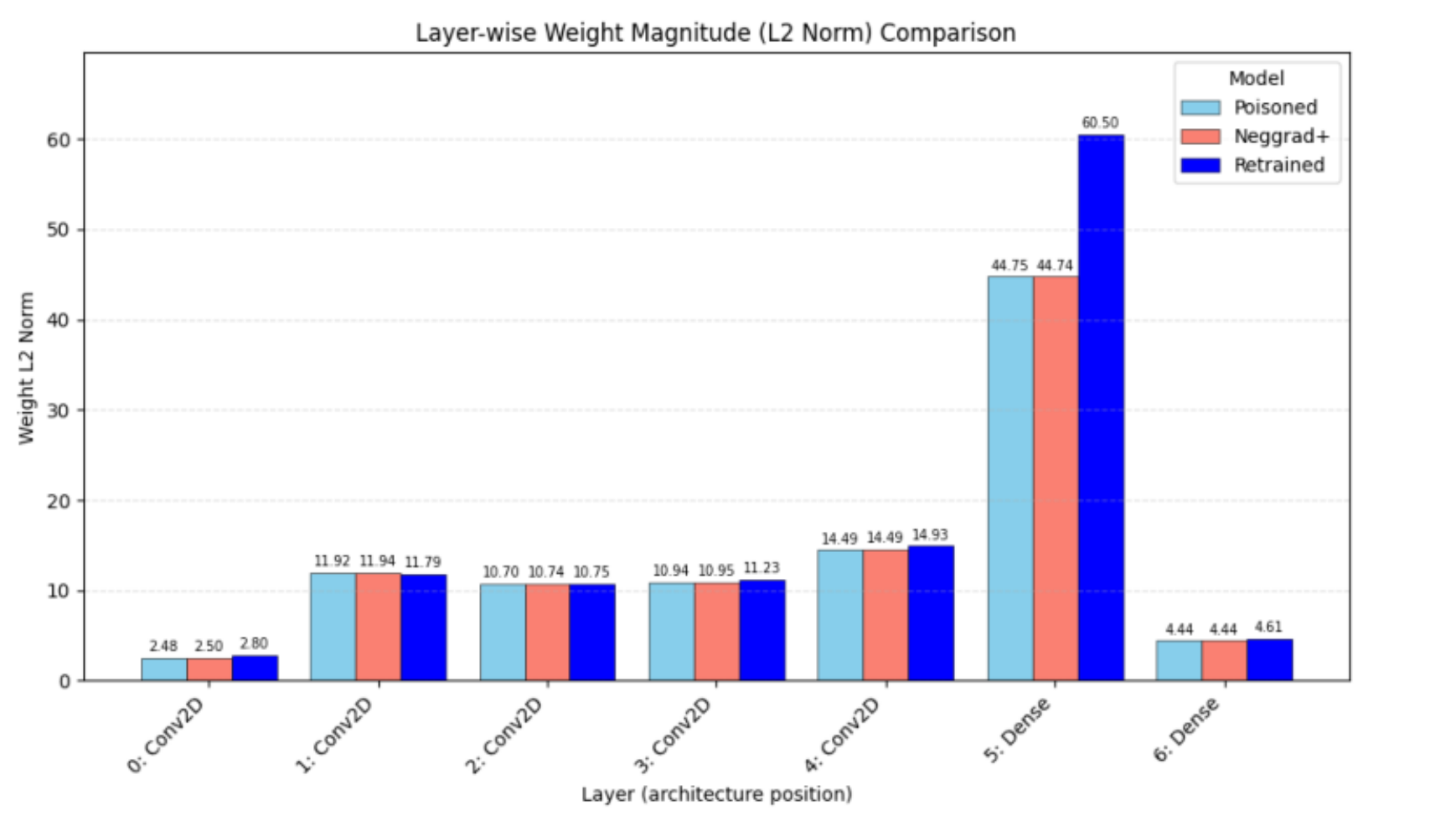}
    \caption{Layer-wise comparison of weight magnitudes (L2 norm) for the Poisoned, NegGrad+, and Retrained models. NegGrad+ maintains weight magnitudes close to those of the Poisoned model across all layers, whereas the Retrained model exhibits a more substantial increase in the first Dense layer.}
    \label{fig:layer-wise_neggrad+_poisoned}
\end{figure*}

\textbf{Layerwise weight magnitude: }The layer-wise weight magnitude comparison shown in Figure~\ref{fig:layer-wise_neggrad+_poisoned} illustrates the effect of the NegGrad+ unlearning approach on the overall parameter magnitudes of the network. The L2 norm of the weights is compared across the convolutional and fully connected layers of the Poisoned, NegGrad+, and Retrained models. Overall, the convolutional layers exhibit only minor variations among the three models, whereas a more noticeable difference is observed in the first Dense layer.

For the initial convolutional layer (0: Conv2D), the L2 norms of the Poisoned, NegGrad+, and Retrained models are 2.48, 2.50, and 2.80, respectively. The second convolutional layer (1: Conv2D) exhibits values of 11.92, 11.94, and 11.79. Similarly, the third convolutional layer (2: Conv2D) shows values of 10.70, 10.74, and 10.75, while the fourth convolutional layer (3: Conv2D) has values of 10.94, 10.95, and 11.23. These relatively small differences indicate that the convolutional-layer weight magnitudes remain largely stable following the NegGrad+ unlearning process.

A similar pattern is observed in the fifth convolutional layer (4: Conv2D), where the Poisoned and NegGrad+ models both exhibit an L2 norm of 14.49, while the Retrained model shows a slightly higher value of 14.93. These observations further demonstrate that NegGrad+ preserves the overall magnitude of the convolutional-layer parameters very close to those of the Poisoned model.

The most noticeable difference occurs in the first Dense layer (5: Dense). The Poisoned and NegGrad+ models exhibit almost identical weight magnitudes of 44.75 and 44.74, respectively, whereas the Retrained model shows a considerably higher value of 60.50. This represents the largest variation among all the layers and indicates that full retraining produces a more substantial change in the parameter magnitudes of the higher-level feature representation layer compared with NegGrad+. In contrast, NegGrad+ maintains a weight magnitude almost identical to that of the Poisoned model.

The final Dense layer (6: Dense) also exhibits relatively small differences, with L2 norms of 4.44, 4.44, and 4.61 for the Poisoned, NegGrad+, and Retrained models, respectively. This indicates that the overall magnitude of the output-layer parameters remains largely unchanged following the NegGrad+ unlearning process.

Overall, the layer-wise comparison demonstrates that NegGrad+ preserves weight magnitudes remarkably close to those of the Poisoned model across all layers. In contrast, the Retrained model exhibits a more pronounced increase in the first Dense layer while maintaining relatively similar magnitudes in the remaining layers. These observations suggest that NegGrad+ performs the unlearning operation without introducing substantial changes in the overall magnitude of the model parameters. However, the similarity in L2 norms between the Poisoned and NegGrad+ models does not necessarily imply that their parameters or learned representations are identical, as changes in model behaviour can occur without significant variations in overall parameter magnitudes. Therefore, layer-wise weight magnitude should be considered alongside prediction probability, loss distribution, and other evaluation metrics when assessing the effectiveness of the unlearning process.

\subsubsection{Explainability analysis of NegGrad+}
\label{explainabitlity of neggrad+}
\begin{figure}
    \centering
    \includegraphics[width=0.9\linewidth]{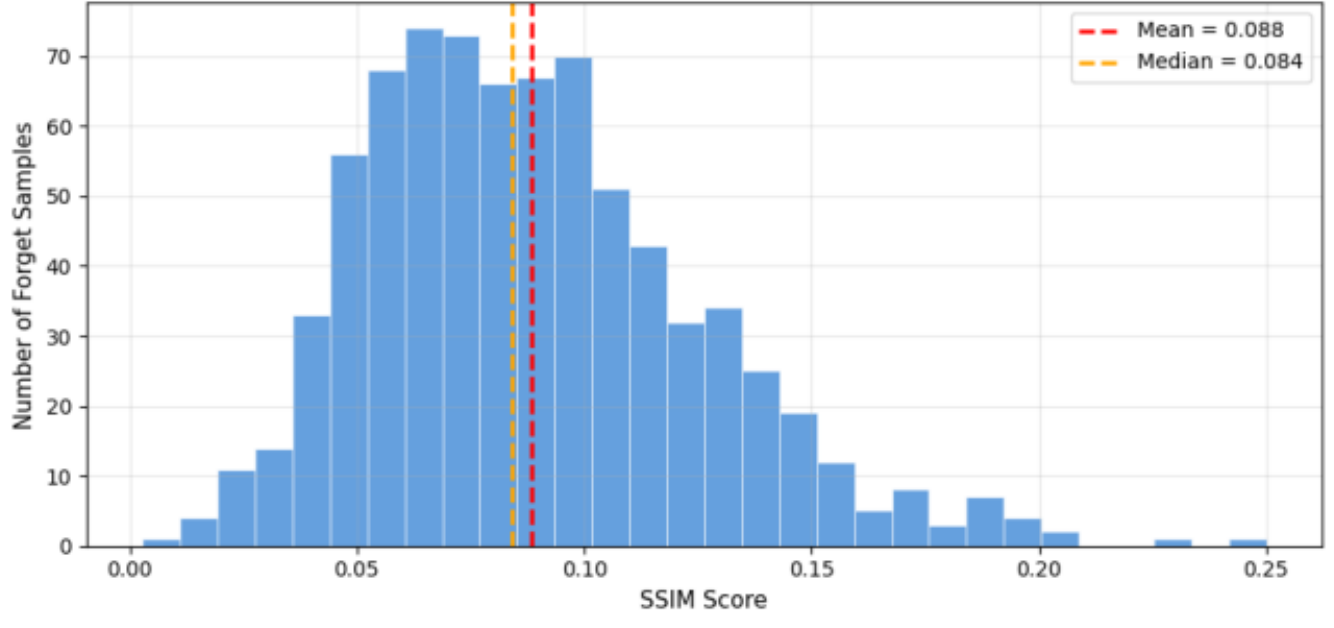}
    \caption{Structural Similarity Index (SSIM) distribution between the pre- and post-unlearning CAM representations. The low SSIM values (mean = $0.088$, median = $0.084$) indicate substantial changes in the model's internal representations after NegGrad+ unlearning. Combined with the CAM visualizations, these results suggest that NegGrad+ effectively removes the influence of poisoned samples by significantly reshaping the learned feature space.
    \label{fig:ssim_neggrad+}}
\end{figure}

To investigate the explainability of the NegGrad+ unlearning method, we examined the Class Activation Maps (CAMs) generated before and after the unlearning process. In addition, we quantitatively assessed the changes in the spatial structure of the activation maps using the SSIM measure as we did in the case of the NegGrad approach. The Figure \ref{fig:ssim_neggrad+} illustrates the distribution of SSIM scores computed between the CAMs before and after NegGrad+ unlearning for the forget samples. The SSIM values are concentrated at the lower end of the scale, with a mean of 0.088 and a median of 0.084, indicating a substantial reduction in structural similarity following unlearning. Most samples fall within the range of 0.04–0.12, while only a few exhibit comparatively higher SSIM values, resulting in a slightly right-skewed distribution.

The corresponding CAM visualizations of samples belonging to three classes (Gatak, Kelihos\_ver1 and Kelihos\_ver3) in Figure~\ref{fig:cam_neggrad_plus} further confirm these quantitative findings. Compared with the poisoned model, the CAMs obtained after NegGrad+ unlearning display a pronounced redistribution of the highlighted regions, with many of the original discriminative areas becoming significantly weaker or disappearing altogether. In several cases, new activation regions emerge, demonstrating that the model no longer relies on the same visual evidence for its predictions. The limited overlap between the pre- and post-unlearning attention maps indicates that the learned representations associated with the forget samples have been effectively altered. CAM visualizations of samples belonging to the remaining classes are depicted in Figure~\ref{fig:cam_balance_neggrad+} in Section~\ref{app1}.

Overall, NegGrad+ produces substantially lower SSIM values than NegGrad ($0.088$ versus $0.448$), indicating larger changes in the CAMs associated with the forget samples after unlearning. These results demonstrate that NegGrad+ modifies the activation patterns of the forget samples more extensively than NegGrad. However, the magnitude of CAM changes alone does not establish the effectiveness of selective forgetting. Therefore, CAM analysis should be interpreted alongside the quantitative forgetting and retained utility results presented in Sections ~\ref{Unlearning via NegGrad} and ~\ref{Unlearning via NegGrad+}, which together provide additional information on the unlearning performance.

\section{Conclusion}

This work investigates deep learning-based malware classification and machine unlearning through two complementary research phases. The first phase focuses on malware classification and class-level unlearning, in which PE files are transformed into image representations and classified using CNNs. Following classifier training, class-level machine unlearning is performed using NegGrad and NegGrad+ to eliminate the influence of a selected malware class while preserving the model's knowledge of the remaining classes. The second phase examines adversarial dataset poisoning and sample-wise machine unlearning. By introducing noise into selected high-confidence, correctly classified samples, a poisoning scenario is simulated, and the resulting poisoned classifier is subjected to NegGrad and NegGrad+ based unlearning to investigate the removal of the influence of poisoned samples. Together, these phases provide a framework for studying selective forgetting in distinct scenarios, namely class-level knowledge removal and sample-level removal following dataset poisoning.

Beyond evaluating classification and unlearning performance, this work incorporates manifold analysis and explainability techniques to investigate changes in the model's learned representations and decision-making behavior. Feature-space visualization using t-SNE facilitates the examination of representation distributions before and after poisoning and unlearning. SSIM and CAM provide complementary perspectives on changes in image similarity and class-discriminative regions, respectively. In addition, prediction-probability distributions, loss distributions, and layer-wise weight magnitudes are analyzed to characterize the effects of unlearning on model outputs and internal parameters. Combining these analyses is intended to provide a more comprehensive assessment of machine unlearning than classification accuracy alone, particularly in examining the relationship between forgetting the target information and retaining useful knowledge. The effectiveness of the proposed approaches must ultimately be established through empirical evaluation of forgetting quality, retained-class performance, and computational cost.

The findings of this study provide empirical answers to the four research questions. Regarding RQ1, the experiments demonstrate that NegGrad and NegGrad+ can be applied to class-wise unlearning in visual malware classification to reduce the influence of a targeted malware class while evaluating the preservation of knowledge associated with the remaining classes. For RQ2, the comparative results indicate that NegGrad+ achieves a more favourable trade-off between forgetting effectiveness and model utility, preserving substantially higher classification performance on retained data than standard NegGrad. Regarding RQ3, both algorithms demonstrate the ability to reduce the influence of known, synthetically corrupted training samples by decreasing forget accuracy in the poisoning scenario. However, this finding is limited to the specific corruption strategy and experimental configuration considered. Finally, for RQ4, the analyses of prediction-confidence distributions, layer-wise weight variations, and class activation maps reveal changes in model behaviour and internal characteristics following unlearning. These observations provide complementary evidence for understanding the effects of unlearning, although they do not independently establish complete removal of the targeted knowledge.

Despite the encouraging findings, this study has certain limitations. First, the evaluation is conducted using a limited set of malware image datasets and CNN architectures, which may restrict the generalizability of the findings to other malware families, datasets, and deep learning models. Second, the poisoning experiments consider specific synthetic noise configurations and selected training samples, rather than a comprehensive range of realistic poisoning attacks. Therefore, the effectiveness of the evaluated unlearning algorithms under different poisoning strategies and attack intensities remains to be investigated. Third, the assessment of forgetting primarily relies on empirical measures, such as classification accuracy, prediction confidence, loss distributions, and changes in model parameters. Although these measures provide insights into the extent of forgetting, they do not formally guarantee the complete removal of information associated with the targeted samples or classes. Finally, the computational overhead, scalability, and practical applicability of the evaluated approaches in real-world malware detection environments have not been extensively investigated.

Future work can extend this framework in several directions. First, it is possible to explore other machine unlearning algorithms and optimization techniques in order to make comparisons of their effectiveness, stability, and computational efficiency in relation to the NegGrad and NegGrad+ approaches. Second, it is necessary to conduct the experiments on larger and more diverse sets of malware, with various CNN architectures and types of malware, in order to understand the applicability of the proposed approach with different data distributions. Third, it is possible to consider poisoning experiments under different types of noise, rates of poisoning, and attack strategies, in order to assess the robustness of the unlearning mechanism under the variety of attack conditions. Moreover, it is possible to apply explainability methods in order to clarify whether there are any significant changes in feature importance in relation to the changes in prediction accuracy after unlearning. Finally, further research can investigate the formal or empirical verification of forgetting, resistance to privacy-related attacks, and the feasibility of deploying unlearning mechanisms in resource-constrained or continuously updated malware detection systems. These directions may help establish more reliable, interpretable, and computationally efficient machine unlearning methods for evolving cybersecurity applications.

\bibliographystyle{plain}
\bibliography{biblio}

\section{Appendix}
\begin{figure*}
\centering
    \includegraphics[width=\linewidth, height=15cm]{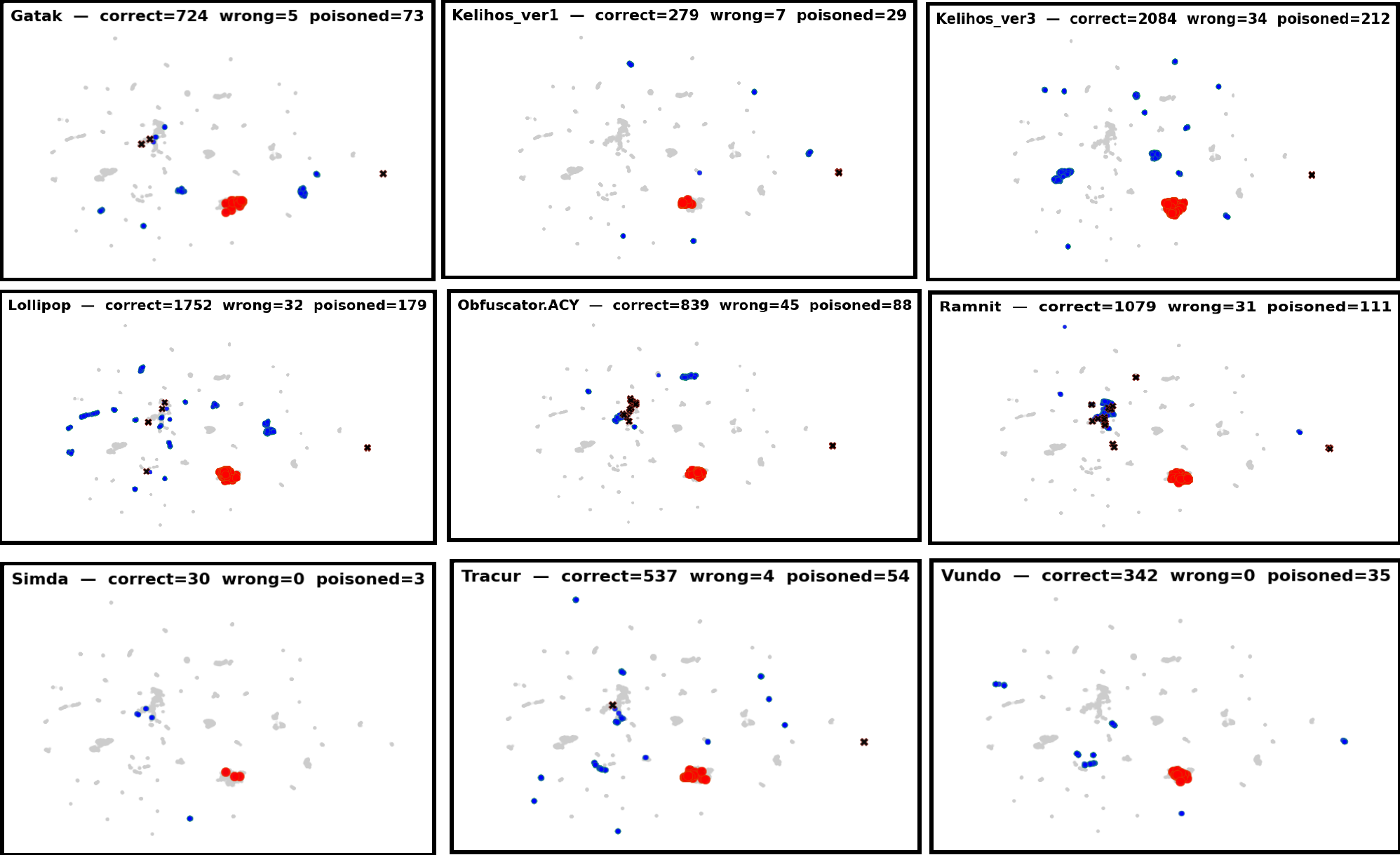}
    \caption{Class-wise UMAP visualization of the learned feature representations. For each malware class, samples are categorized into three groups: correctly classified samples (blue dots), misclassified samples (red crosses), and noisy (poisoned) samples (red dots).}
    \label{fig:umap_class}
\end{figure*}

\appendix
\label{app1}
In this section, additional experimental results and analyses are provided to validate the findings in the previous sections. The Uniform Manifold Approximation and Projection (UMAP) is a nonlinear method of dimensionality reduction whereby high-dimensional data are mapped into low-dimensional space with an aim of retaining the local neighborhood structure of the data \cite{McInnes2018UMAP}. Apart from preserving the local structure of the data, UMAP is capable of preserving some of the global structure of the data. \cite{healy2024uniform}. Figure~\ref{fig:umap_class} illustrates the class-wise UMAP visualization of the learned feature representations of the classifier. The resulting distribution of samples in the reduced feature space provides a qualitative assessment of the degree of class separation and the similarity among samples learned by the classifier.

\begin{figure*}
    \includegraphics[scale=0.55]{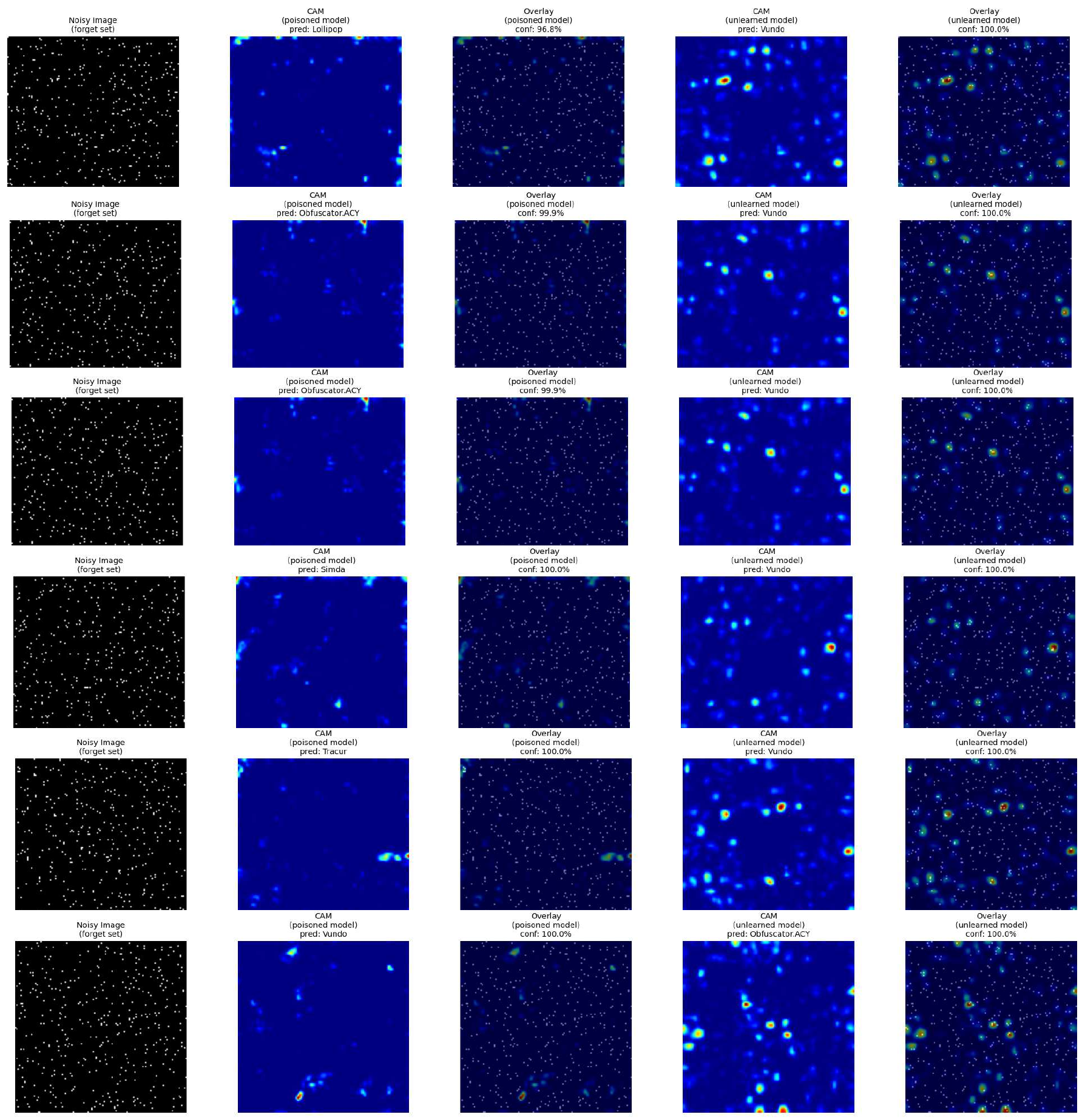}
    \caption{Class Activation Maps (CAM) before and after applying the NegGrad. Before unlearning, the activations are concentrated over discriminative regions associated with the poisoned samples. After unlearning, this focus is disrupted, with activations becoming more diffuse and shifting away from these regions, indicating that the model no longer relies on the patterns previously associated with the forgotten class. This shift confirms that unlearning alters the model's internal representations, not just its output predictions.}
    \label{fig:cam_balance_neggrad}
\end{figure*}

\begin{figure*}
    \includegraphics[scale=0.55]{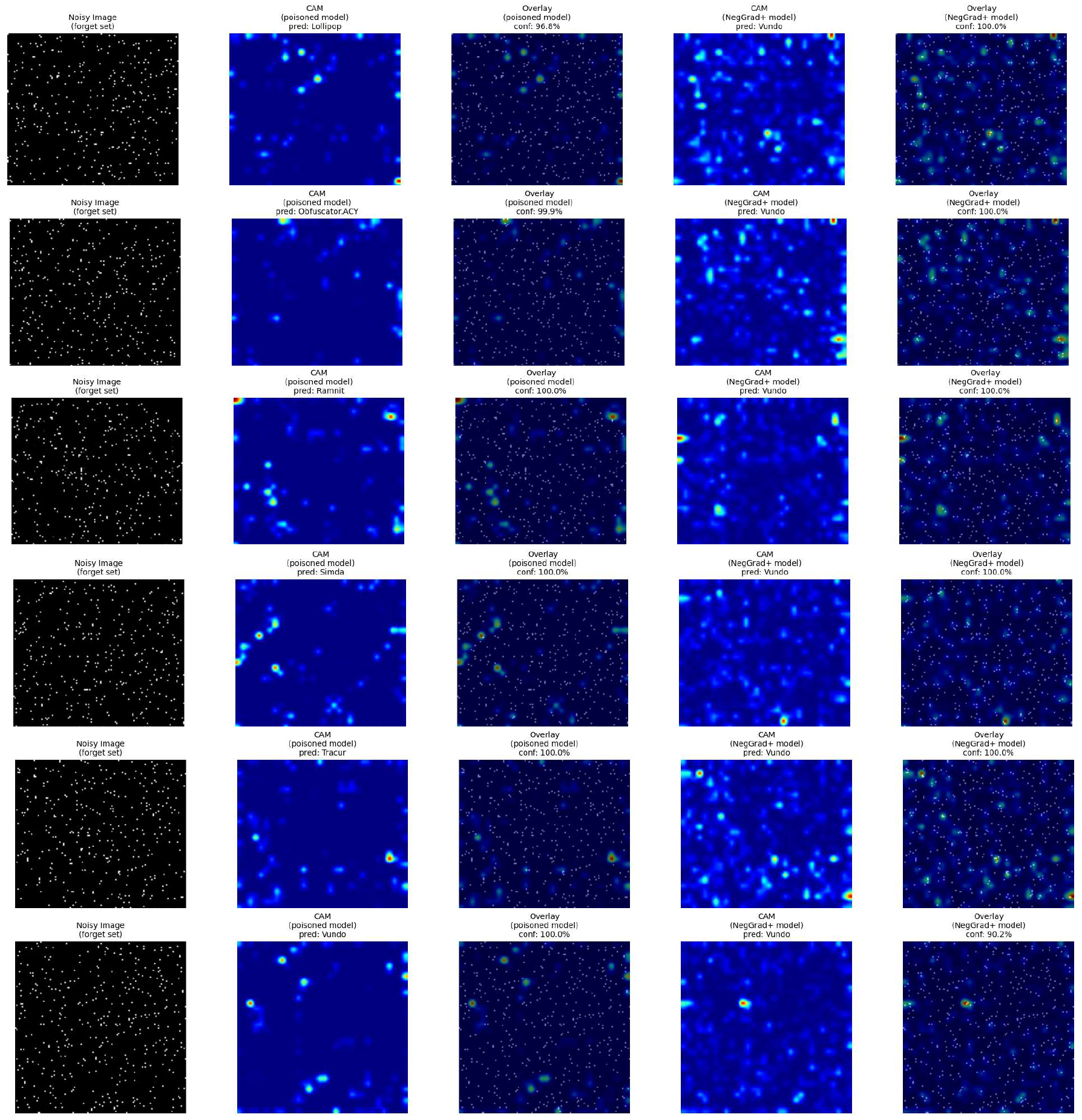}
    \caption{Class Activation Maps (CAM) before and after applying the NegGrad+. Before unlearning, the activations are concentrated over discriminative regions associated with the poisoned samples. After unlearning, this focus is disrupted, with activations becoming more diffuse and shifting away from these regions, indicating that the model no longer relies on the patterns previously associated with the forgotten class. This shift confirms that unlearning alters the model's internal representations, not just its output predictions.}
    \label{fig:cam_balance_neggrad+}
\end{figure*}

For comparison, we also examined the same representations using t-SNE (Figure~\ref{fig:tsne_class}), which was reported earlier in the main text. Similar qualitative separation of poisoned samples is visible with both reported projection configurations, where the poisoned samples form a compact cluster that is clearly separated from the clean samples of each malware class. However, the two methods differ in how clearly they reveal the class structure. In the t-SNE embedding, the correctly classified samples of each class group into dense and coherent clusters, and the misclassified samples can be seen near or between these clusters. In the UMAP embedding, the same samples are spread across many small, scattered groups, which makes the class-wise structure harder to interpret. We therefore use t-SNE as the primary visualization for our qualitative analysis, and include the UMAP results here as supporting evidence.\\
Additional CAM visualizations for NegGrad (Section~\ref{explainability of NegGrad}) and NegGrad+ (Section~\ref{explainabitlity of neggrad+}) are provided in Figure~\ref{fig:cam_balance_neggrad} and Figure~\ref{fig:cam_balance_neggrad+}, respectively.


\end{document}